\documentclass[11pt,twoside]{article}
\usepackage{authblk}
\usepackage{amsmath}
\usepackage{graphicx}
\usepackage{booktabs}
\usepackage{csquotes}
\usepackage{array}
\usepackage{multirow}
\usepackage{fancyhdr}
\usepackage{geometry}
\usepackage[hang,ragged,bottomfloats,belowfloats]{footmisc} % [hang,ragged,bottom]
\usepackage{hyperref}
\usepackage{url}
\usepackage[style=authoryear,maxbibnames=10,uniquename=false,uniquelist=false]{biblatex}
\usepackage{tabulary}
\usepackage{tabularx}
\usepackage{caption}
\usepackage{tcolorbox}
\usepackage[nobottomtitles*]{titlesec}
\usepackage[protrusion=true,expansion=false,tracking=true,nopatch=footnote]{microtype}
\usepackage[oldstyle,proportional]{libertinus}
\usepackage[ttdefault]{sourcecodepro}
\usepackage[semibold]{FiraSans}
\usepackage{rhtextmath}
\usepackage{wrapfig}

\newlength{\gridunit}
\normalsize
\newcount\gridlines
\gridlines=\dimexpr\textheight-\topskip+0.5\gridunit\relax
\divide\gridlines by \gridunit
\titleformat*{\section}{\sffamily\bfseries\large\raggedright\lineskiplimit=-0.5\gridunit\setlength{\baselineskip}{\gridunit}}
\titleformat*{\subsection}{\sffamily\bfseries\normalsize\raggedright\lineskiplimit=-0.5\gridunit\setlength{\baselineskip}{\gridunit}}
\titlelabel{\thetitle.\enspace}
\apptocmd{\appendix}{\titleformat{\section}{\sffamily\bfseries\large\raggedright\lineskiplimit=-0.5\gridunit\setlength{\baselineskip}{\gridunit}}{\appendixname~\thesection.}{.5em}{}}{}{\errmessage{could not patch \string\appendix}}

\titlespacing*{\section}{0pt}{\gridunit}{\gridunit}
\titlespacing*{\subsection}{0pt}{\gridunit}{\gridunit}

\apptocmd{\normalsize}{%
  \abovedisplayskip=0.75\gridunit plus 0.25\gridunit minus 0.1\gridunit\relax
  \belowdisplayskip=0.75\gridunit plus 0.25\gridunit minus 0.1\gridunit\relax
  \abovedisplayshortskip=0.25\gridunit plus 0.25\gridunit\relax
  \belowdisplayshortskip=0.5\gridunit plus 0.25\gridunit minus 0.1\gridunit\relax
}{}{\PackageError{paper}{could not patch \string\normalsize}{}}

\newcommand{\corpus}[1]{\emph{#1}}
\newcommand{\tabterm}[1]{\emph{#1}}

\fancypagestyle{firststyle}{
  \fancyhf{}
  \fancyfoot[C]{\sffamily\scriptsize \thepage}
}

\DeclareCaptionFormat{base}{\scriptsize\sffamily\ \textbf{#1#2}{#3}}
\newlength{\floatgutter}
\newlength{\floatcolumn}
\makeatletter
\newcommand{\WF@pendingtofloat}{%
  \ifvoid\WF@box\else
  \def\@tempa{wraptable }%
  \ifx\WF@wfname\@tempa\def\WF@type{table}\else\def\WF@type{figure}\fi
  \begingroup\@float{\WF@type}[tbp]\centering\noindent\box\WF@box\par\end@float\endgroup % as \begin{table} would,
  \global\setbox\WF@box\box\voidb@x
  \global\c@WF@wrappedlines\z@
\fi}
\pretocmd{\ttl@straight@i}{\WF@pendingtofloat}{}{\PackageError{paper}{could not patch \string\ttl@straight@i}{}}
\newcommand{\WF@headingskips}{%
  \ifx\parshape\WF@fudgeparshape\ifnum\c@WF@wrappedlines>\@ne
  \global\advance\c@WF@wrappedlines-\tw@
\fi\fi}
\pretocmd{\ttl@straight@i}{\WF@headingskips}{}{\PackageError{paper}{could not patch \string\ttl@straight@i}{}}
\patchcmd{\WF@putfigmaybe}{\setbox\WF@box\hbox{\lower\intextsep\box\WF@box}}{\global\advance\WF@size-\intextsep}{}%
{\PackageError{paper}{could not patch \string\WF@putfigmaybe}{}}
\newlength{\wrapdrop}
\patchcmd{\WF@putfigmaybe}{\dp\WF@box\z@\box\WF@box}%
{\setbox\WF@box\hbox{\lower\wrapdrop\box\WF@box}\global\advance\WF@size\wrapdrop\dp\WF@box\z@\box\WF@box}{}%
{\PackageError{paper}{could not patch \string\WF@putfigmaybe}{}}
\makeatother
\makeatletter
\newif\ifplate@first
\newcommand{\plate@next}{\par\ifplate@first\global\plate@firstfalse\else\vfill\fi}
\newcommand{\pairleft}[1]{\noindent
  \begin{minipage}[t]{\floatcolumn}#1
\end{minipage}\hfill}
\newcommand{\pairright}[1]{
  \begin{minipage}[t]{\floatcolumn}#1
\end{minipage}}
\makeatother

\AtBeginBibliography{\small}
\DefineBibliographyStrings{english}{page={},pages={}}
\appto{\bibsetup}{\emergencystretch=2em}
\ExplSyntaxOn
\tl_new:N \l__pinpoint_postnote_tl
\cs_new_protected:Npn \__pinpoint_if_page_first:TF #1#2
{
  \savefield{postnote}{\l__pinpoint_postnote_tl}
  \exp_args:NnV \regex_match:nnTF { \A \d } \l__pinpoint_postnote_tl {#1} {#2}
}
\renewcommand{\postnotedelim}{\iffieldpages{postnote}{\addcolon}{\__pinpoint_if_page_first:TF{\addcolon}{\addcomma\space}}}
\ExplSyntaxOff
\DeclareFieldFormat{postnote}{#1}

\newcommand{\ponep}[3][]{{\ifblank{#1}{\autocite[#3]{pizzornoQualityStabilitySelection2026}}%
{\renewcommand{\postnotedelim}{\addcolon}\autocite[#1, #3]{pizzornoQualityStabilitySelection2026}}}}
\newcommand{\ponet}[3][]{{\ifblank{#1}{\textcite[#3]{pizzornoQualityStabilitySelection2026}}%
{\renewcommand{\postnotedelim}{\addcolon}\textcite[#1, #3]{pizzornoQualityStabilitySelection2026}}}}

\DeclareBibliographyCategory{needsurl}

\renewbibmacro*{url+urldate}{%
  \ifcategory{needsurl}
  {\printfield{url}%
    \iffieldundef{urlyear}
    {}
    {\setunit*{\addspace}%
  \printurldate}}
{}}

\hypersetup{
  colorlinks=true,
  linkcolor=black,
  filecolor=black,
  urlcolor=black,
  citecolor=black,
}
\title{Covers and Partitions: \\Overlapping Community Detection \\on Directed Graphs\vspace{20pt}}
\author{Gabriel H. Pizzorno\textsuperscript{*}}
\affil{Harvard University\vspace{-20pt}}
\date{}

\begin{document}

\maketitle
\thispagestyle{firststyle}

\vspace{10pt}

\begin{abstract}
  \itshape
  Overlapping community detection allows a node to belong to several communities, and the additional memberships are expected to convey information that a partition cannot. Whether they do has seldom been tested, since overlapping methods have mostly been compared with one another. This paper compares seven overlapping methods with a partition baseline, Leiden, on the same directed graphs under one protocol for selecting settings, with accuracy measured chiefly by the Omega index. On planted graphs of 1,000 nodes and about 14 arcs per node, only OSLOM outscored the baseline on average over the graphs with planted overlap at low to moderate mixing. Once collapsed to one membership per node, its covers scored below the baseline on the LFR benchmark, so its advantage came entirely from the memberships it added. Yet OSLOM recovered fewer than half of the planted second memberships, and what set its covers apart from the others' was the precision of the overlap they reported, not its amount. The advantage persisted under a second generator but disappeared as overlapping nodes were given four and five memberships. With a third as many arcs per node, the baseline outscored all seven methods. At 50,000 nodes, ego-splitting overtook OSLOM, which was also the slowest method there. On two real directed networks scored against node metadata, the baseline again led under the Omega index. Edge weights lowered the mean accuracy of every method run with and without them, and OSLOM detected less overlap when it read them, even when every edge was given unit weight. An overlapping method should therefore be compared with a partition baseline under the same protocol, and preferred on grounds of accuracy only where it outscores that baseline.
  \vspace{10pt}
\end{abstract}

\vspace{10pt}

\renewcommand{\thefootnote}{*}
\footnotetext{Department of History | Robinson Hall, Office 210 | 35 Quincy Street, Cambridge, MA 02138 | \href{mailto:pizzorno@fas.harvard.edu}{pizzorno@fas.harvard.edu}}
\renewcommand{\thefootnote}{\arabic{footnote}}

\section{Introduction}
\label{sec:introduction}

Overlapping community detection rests on the premise that a node may belong to several communities at once. An overlapping method accordingly returns a \emph{cover}, a set of communities that may share members, rather than a \emph{partition}, in which each node belongs to exactly one community. The memberships that a cover adds are expected to convey information that a partition cannot. Whether they do has rarely been tested, because overlapping methods have mostly been compared with one another. \citeauthor{xieOverlappingCommunityDetection2013} ranked 14 of them and left open whether any \enquote{captures any additional information that a disjoint algorithm would necessarily miss} (\citeyear[14, 31]{xieOverlappingCommunityDetection2013}). Overlapping and non-overlapping descriptions of a network have been compared by another route: model selection. \citeauthor{peixotoModelSelectionHypothesis2015} applied it to many real networks, found overlapping groups preferred \enquote{only for a minority of them}, and proposed that the overlap other methods report may be \enquote{an artifact of using methods with more degrees of freedom} (\citeyear[1--2]{peixotoModelSelectionHypothesis2015}). This paper tests that expectation by scoring seven overlapping methods and a partition baseline, Leiden, on the same directed graphs.

The choice between a cover and a partition has practical consequences. In graph-based retrieval-augmented generation as \citeauthor{edgeLocalGlobalGraph2024} described it, a knowledge graph of the entities and relations extracted from a text corpus is divided into communities, and summaries of those communities are used to answer queries (\citeyear[2]{edgeLocalGlobalGraph2024}). The communities are found with Leiden, so each entity belongs to exactly one community at each level of the community hierarchy \autocite[5--6]{edgeLocalGlobalGraph2024}. This paper was motivated by knowledge graphs of this kind built from historical archives. A network of correspondence drawn from such an archive has four properties that bear on the choice of a method. Its edges are directed and weighted, since a letter has a sender and a recipient and some pairs correspond far more often than others. Overlap is expected, since a person may belong to several circles at once. The number of communities is unknown, and there is no reference cover against which the output of a method could be scored.

These properties set the scope of the comparison. The seven overlapping methods, each from a different family, are OSLOM, SLPA, ego-splitting, CD-DAWN, CPMd, LinkCommunities, and CoDA. Each returns a cover of a directed graph, and none requires the number of communities as input (Section~\ref{sec:methods}). Appendix~\ref{app:implementations} documents the code that was run for each method and the validation of the code written for this paper. Because measuring accuracy requires a reference cover, the methods were compared on datasets of two kinds (Section~\ref{sec:families}). On planted graphs, the cover is known by construction. They were generated by the Lancichinetti--Fortunato--Radicchi (LFR) benchmark and by an overlapping stochastic block model. Both generators supplied a suite of 1,000-node graphs with about 14 arcs, or directed edges, per node, in which each overlapping node belongs to two communities. Each of these suites spans a grid of two quantities: the share of nodes planted in more than one community, and the mixing parameter, which sets the fraction of edges that join nodes with no community in common. Further LFR suites give overlapping nodes up to five memberships, have a third as many arcs per node, or enlarge the graphs to as many as 50,000 nodes. On two real networks, node metadata provide the reference: the departments of the members of an email network and the editorial categories of the articles of a hyperlink network. The effect of edge weights was measured separately, on weighted planted suites and on weighted real networks that have no reference cover (Section~\ref{sec:weights}).

Each method was run at many settings, and the stochastic ones at several random seeds for each. One \emph{selection protocol}, the rule that reduces those runs to a single score per graph, was applied to all eight methods, and results that might depend on it were also evaluated under three others (Section~\ref{sec:protocol}). Accuracy is measured chiefly by the Omega index, a chance-corrected measure of how far a detected cover and its reference agree on the number of communities that each pair of nodes shares (Section~\ref{sec:indices}). Two other indices are used to check results against the choice of index, and two further partitioning methods were run as controls on the choice of baseline (Section~\ref{sec:infomap}).

This paper is a companion to \emph{Quality, Stability, and Selection} \autocite{pizzornoQualityStabilitySelection2026}, which tests the criteria used to evaluate overlapping community detection. The definitions, the selection protocol, and the rule for reporting stability are taken from it, and Section~\ref{sec:prelim} states all three with citations to their derivations there. The companion paper in turn uses part of the comparison, four of the seven overlapping methods against the baseline, as evidence in its own tests. This paper reports the comparison in full, but it is not a survey, and its rankings do not extend beyond the methods compared.

On the suites of 1,000 nodes and two memberships per overlapping node, OSLOM was the only one of the seven overlapping methods to outscore the partition baseline on average over the graphs with planted overlap at low to moderate mixing (Section~\ref{sec:comparison}). It did so under both generators and under every selection protocol. To measure how much of this advantage came from the additional memberships, OSLOM's covers were collapsed to one membership per node and scored again. On the LFR graphs, the collapsed covers scored below the baseline, so the advantage came entirely from the memberships that OSLOM added (Section~\ref{sec:where}). OSLOM nevertheless recovered fewer than half of the planted second memberships. Its covers differed from those of the other six methods in the precision of the overlap they reported, not in its amount (Section~\ref{sec:recovery}).

That advantage did not hold under every condition tested. It diminished as overlapping nodes were given more memberships (Section~\ref{sec:generalisation}). On the suite with a third as many arcs per node, the baseline outscored all seven overlapping methods (Section~\ref{sec:comparison-sparse}). At 50,000 nodes, ego-splitting overtook OSLOM on the graphs with planted overlap at low to moderate mixing (Section~\ref{sec:comparison-scale}). Over the whole main suite, which includes graphs at high mixing, OSLOM's lead depended on settings added beyond its original grid, and it was not significant when each graph was scored at a setting selected on other graphs (Sections~\ref{sec:inert} and~\ref{sec:comparison-results}). Nor did either real network reproduce the advantage (Section~\ref{sec:transfer}). On the directed form of both, the partition baseline scored highest under the Omega index, as on the sparser planted suite. Two qualifications apply. On each network, at least one overlapping method outscored the baseline under another index. On the hyperlink network, which was scored over 25 subsamples, OSLOM had the higher mean under the Omega index once edge directions were discarded, by a margin that depended on the subsamples read.

The remaining results concern edge weights and runtime. Edge weights lowered the mean accuracy of every method that was run both with and without them, and OSLOM detected less overlap when it read edge weights, even when every edge was given unit weight (Sections~\ref{sec:weights} and~\ref{sec:weights-source}). A published gain from weighting the edges before detection neither replicated under the original conditions nor transferred to the directed graphs studied in this paper (Section~\ref{sec:preweighting}). OSLOM, the most accurate overlapping method at 1,000 nodes, was the slowest of the eight methods at 50,000 nodes, and its runtime grew fastest with graph size (Section~\ref{sec:cost}). The results therefore give no single answer to the choice of a method, but they support a rule for evaluating one. An overlapping method should be compared with a partition baseline on the same graphs under the same selection protocol, and preferred on grounds of accuracy only where it outscores that baseline (Section~\ref{sec:discussion-practice}).

\section{Related Work}
\label{sec:related}

Each of the methods selected for this paper represents one of seven families: significance testing (OSLOM), label propagation (SLPA), ego-network decomposition (ego-splitting), seed expansion (CD-DAWN), clique percolation (CPMd), link partitioning (LinkCommunities), and affiliation graph models (CoDA). Section~\ref{sec:roster} describes the mechanism of each and what was left out. This section reviews earlier studies that scored members of these families on graphs with a planted cover, and then the use of node metadata as a reference on real networks.

On graphs with planted overlap, covers have seldom been scored beside partitions. \citeauthor{lancichinettiCommunityDetectionAlgorithms2009} found three partitioning methods to be the most accurate on the undirected, unweighted LFR benchmark (Section~\ref{sec:families}) and evaluated two methods on directed graphs (\citeyear[{7, 10}]{lancichinettiCommunityDetectionAlgorithms2009}). Where the benchmark planted overlap, however, they tested clique percolation alone, because nothing else in their set was \enquote{able to find overlapping communities} \autocite[{8}]{lancichinettiCommunityDetectionAlgorithms2009}. Those they recommended, they concluded, \enquote{are not able to account for overlapping communities} \autocite[{10}]{lancichinettiCommunityDetectionAlgorithms2009}. \textcite[8]{lancichinettiFindingStatisticallySignificant2011} likewise set OSLOM against Infomap, which returns a partition, on graphs without planted overlap. On their overlapping benchmark, they left Infomap out, because it \enquote{delivers \enquote{hard} partitions, without overlaps between clusters} \autocite[9]{lancichinettiFindingStatisticallySignificant2011}, and scored OSLOM beside two other overlapping methods. In both studies, therefore, partitions were scored only where no overlap had been planted. \citeauthor{viamontesesquivelCompressionFlowCan2011} in turn ran an overlapping extension of Infomap beside OSLOM, clique percolation, and LinkCommunities on undirected LFR graphs of 1,000 nodes (\citeyear[6--7]{viamontesesquivelCompressionFlowCan2011}). They reported module counts, overlaps, and code lengths, but no accuracy against the planted cover, and again included no partitioning method.

\citeauthor{xieOverlappingCommunityDetection2013} ranked 14 overlapping methods, each at its best setting, on LFR graphs whose overlapping nodes belonged to between two and eight communities (\citeyear[14--15]{xieOverlappingCommunityDetection2013}). They found SLPA and OSLOM amongst the most accurate when overlap was sparse \autocite[1]{xieOverlappingCommunityDetection2013}, but they too scored no partition against the planted covers. Infomap was run only as a reference on real networks without ground truth, where it typically achieved a higher overlapping modularity than the overlapping covers \autocite[28]{xieOverlappingCommunityDetection2013}. They left open whether an overlapping method captures information that a partition must miss (Section~\ref{sec:introduction}), and noted that measures such as normalized mutual information and the Omega index \enquote{do not offer a satisfying answer} \autocite[31]{xieOverlappingCommunityDetection2013}. Without a reference cover, that question becomes whether overlap is present at all, which can be tested by model selection, as \textcite[1--2]{peixotoModelSelectionHypothesis2015} did in choosing between block models with and without overlapping groups by their description length. On planted graphs the overlap is known to exist, so the question there is whether a method recovers it better than a partition does. Section~\ref{sec:comparison} takes up that question for each of the seven, and the collapse test of Section~\ref{sec:where} then asks whether an advantage comes from the memberships a cover adds.

On real networks, where no cover is planted, node metadata are usually the reference. Where a network has none, methods may instead be judged by the objective they optimize, as \citeauthor{leskovecEmpiricalComparisonAlgorithms2010} did across community sizes (\citeyear[631]{leskovecEmpiricalComparisonAlgorithms2010}). Scores against metadata measure transfer more than accuracy, since the labels need not coincide with the communities of the graph \ponep[5]{sec:related-benchmarks}{Section~2.4}. \citeauthor{hricCommunityDetectionNetworks2014} scored partitioning and overlapping methods, including Louvain, Infomap, OSLOM, and SLPA, against the metadata groups of many networks (\citeyear[{3--4}]{hricCommunityDetectionNetworks2014}). They found that \enquote{traditional community detection methods fail to find the metadata groups in many large networks} \autocite[{1}]{hricCommunityDetectionNetworks2014}. Accordingly, the real graphs of this paper test whether the ranking observed on planted graphs transfers to them, not whether a detected cover is accurate (Section~\ref{sec:wikitopcats}).

\section{Preliminaries}
\label{sec:prelim}

This section defines the notation and the accuracy indices, describes the datasets, and states how each method's runs are reduced to one score per graph and how two methods are then compared. The definitions, the selection protocol, and the rule for reporting stability are taken from the companion paper. Only what the argument of this paper turns on is stated in full, and the rest is described briefly and cited to its equation there.

\subsection{Notation, Accuracy Indices, and Stability}
\label{sec:indices}

A directed graph \(G = (V, E)\) has \(n = |V|\) nodes and \(m = |E|\) edges. When the edges are weighted, a node's strength is the sum of the weights on its edges. A \emph{cover} \(\mathcal{K}\) is a set of subsets of \(V\), called \emph{communities}, and a \emph{partition} is a cover whose communities are disjoint and together contain every node. A method that returns a partition is called a \emph{partitioning method}. The set of communities of \(\mathcal{K}\) that contain node \(v\) is written \(m_v\). A node that belongs to more than one community is an \emph{overlapping node}, and one that belongs to none, as may happen in a detected cover, is \emph{unplaced}.

A detected cover \(\mathcal{K}\) is scored against a reference cover \(\mathcal{K}'\), which is either the planted cover of a benchmark graph or the metadata groups of a real graph, and in which the membership set of \(v\) is written \(m'_v\). Every comparison with a reference cover uses all of \(V\), and a node that a cover leaves unplaced counts as belonging to none of its communities \ponep[8--9]{sec:accuracy}{Section~3.3}. Three indices measure the agreement between the two covers: the Omega index, an overlapping form of normalized mutual information, and the average best-match \(F_1\). The first is the primary index, used throughout this paper to select settings and to compare methods, and the other two serve to check results against the choice of index.

The \emph{Omega index}, \(\Omega\), works on pairs of nodes \autocite[238--239]{collinsOmegaGeneralFormulation1988}. Two covers agree on a pair when each places its two nodes together in the same number of communities, zero included. The index is the share of pairs on which the covers agree, corrected for the share on which they would agree by chance. Let \(j_{\mathcal{K}}(u,v)\) denote the number of communities in \(\mathcal{K}\) containing both \(u\) and \(v\), and let \(t_j(\mathcal{K})\) count the pairs that share \(j\) communities, out of \(P = n(n-1)/2\) pairs in all. The observed agreement, the expected agreement, and the index are then

\vspace{-2pt}
\begin{equation}\label{eq:omega}
  \omega_{\text{obs}} = \frac{1}{P} \bigl|\{\{u,v\} : j_{\mathcal{K}}(u,v) = j_{\mathcal{K}'}(u,v)\}\bigr|, \qquad \omega_{\text{exp}} = \frac{1}{P^{2}} \sum_{j \ge 0} t_j(\mathcal{K})\, t_j(\mathcal{K}'), \qquad \Omega = \frac{\omega_{\text{obs}} - \omega_{\text{exp}}}{1 - \omega_{\text{exp}}}.
\end{equation}
\vspace{1pt}

\noindent The index equals one for identical covers, is close to zero for unrelated covers, and is negative when the covers agree less often than chance would predict. One case leaves the correction undefined. If every pair shares the same number of communities within each cover, and that number is equal across the covers, then \(\omega_{\text{obs}} = \omega_{\text{exp}} = 1\). In this case, the index is set to one \ponep[9]{sec:accuracy}{Section~3.3}.

The overlapping normalized mutual information, \(\text{NMI}_{\max}\), measures how much of the information in each cover is also carried by the other. Each community is treated as a binary variable that records which nodes belong to it. The information that one cover carries about the other is summed over communities, averaged over the two directions, and divided by the larger of the two covers' entropies \ponep[10]{eq:nmi-max}{Equation~12}. The conditional entropy behind it is that of \textcite[14--16]{lancichinettiDetectingOverlappingHierarchical2009}, and the normalization that of \textcite[2--3]{mcdaidNormalizedMutualInformation2013}, which, unlike the one first proposed, reaches zero for unrelated covers \ponep[10]{sec:accuracy}{Section~3.3}.

The average best-match \(F_1\) scores every community of one cover by its best match in the other \autocite[594]{yangOverlappingCommunityDetection2013}. The match between two communities is the harmonic mean of two shares, that of the first community's members found in the second and that of the second's found in the first. The scores are averaged within each cover and then over the two directions \ponep[10]{eq:f1}{Equation~14}. This index has no chance correction, and it responds more directly than the other two to whether communities have the right size.

The two secondary indices are applied differently on planted and on real graphs. When results on the planted suites are checked against the choice of index, \(\text{NMI}_{\max}\) and \(F_1\) are computed on the same covers as \(\Omega\), at the setting selected by \(\Omega\) (Section~\ref{sec:protocol}). On the two real graphs with a reference cover, each index selects its own setting (Section~\ref{sec:inversion-real}). The indices do not share a scale, so a difference between two methods may be compared across indices by its sign but not by its magnitude.

Three of the real graphs have no reference cover (Section~\ref{sec:families}). On such a graph, a stochastic method can still be assessed for its \emph{stability}, the agreement amongst the covers it returns from repeated runs. Stability is the mean of \(\Omega\) over all unordered pairs of the covers returned at one setting from different random seeds \ponep[22]{eq:stability}{Equation~17}, computed over the nodes that at least one of those covers places \ponep[10]{sec:accuracy}{Section~3.3}. High stability does not establish accuracy, since a method may return nearly identical degenerate covers at every seed. A stability figure is therefore reported only alongside four diagnostics of the shape of the covers \ponep[28]{eq:shape}{Equation~19}.

The four are the number of communities above the size floor, the share of very small communities, the fraction of covered nodes with more than one membership, and the share of nodes that the cover places. The third of these is the detected overlap reported in Sections~\ref{sec:weights} and~\ref{sec:weights-source}. Throughout, communities of five or fewer members are called \emph{very small}, and communities of 20 or more count as above the \emph{size floor}. A floor keeps the communities of its own size, so a floor of five still keeps the five-member communities that count as very small.

\begin{table}[tbp]
 \sffamily\footnotesize%
 \begin{tabularx}{\textwidth}{@{}lccccccl>{\raggedright\arraybackslash}X@{}}
  \toprule
  \scriptsize\textbf{Dataset} & \scriptsize\textbf{Memb.} & \scriptsize\textbf{Graphs} & \scriptsize\textbf{Nodes} & \scriptsize\textbf{Edges} & \scriptsize\textbf{Dir.} & \scriptsize\textbf{Wgt.} & \scriptsize\textbf{Reference} & \scriptsize\textbf{Use} \\
  \midrule
  \corpus{wiki-topcats} &  & 25 & 5,300 & 20,173 & yes & no & categories & \S\ref{sec:transfer} \\
  \corpus{email-Eu-core} &  & 1 & 986 & 24,929 & yes & no & departments & \S\ref{sec:transfer} \\
  \corpus{Advogato} &  & 1 & 5,155 & 47,135 & yes & yes & none & \S\ref{sec:configuration} \\
  \corpus{Enron}, internal &  & 1 & 21,510 & 233,276 & yes & yes & none & \S\ref{sec:fragmentation}, \S\ref{sec:configuration} \\
  \corpus{Enron}, unrestricted &  & 1 & 85,741 & 360,121 & yes & yes & none & \S\ref{sec:fragmentation} \\
  Block-model suite & 2 & 36 × 10 & 1,000 & 14,303 & yes & no & planted & \S\ref{sec:generalisation}, \S\ref{sec:recovery}, \S\ref{sec:competence} \\
  Main suite & 2 & 36 × 10 & 1,000 & 13,996 & yes & no & planted & \S\ref{sec:comparison} \\
  10,000-node suite & 2 & 36 × 5 & 10,000 & 139,296 & yes & no & planted & \S\ref{sec:comparison-scale} \\
  50,000-node suite & 2 & 24 × 3 & 50,000 & 681,162 & yes & no & planted & \S\ref{sec:comparison-scale} \\
  Three-membership suite & 3 & 36 × 10 & 1,000 & 13,798 & yes & no & planted & \S\ref{sec:where}, \S\ref{sec:generalisation}, \S\ref{sec:recovery}, \S\ref{sec:limits-comp} \\
  Four-membership suite & 4 & 36 × 10 & 1,000 & 13,542 & yes & no & planted & \S\ref{sec:where}, \S\ref{sec:generalisation}, \S\ref{sec:recovery} \\
  Five-membership suite & 5 & 36 × 10 & 1,000 & 13,312 & yes & no & planted & \S\ref{sec:where}, \S\ref{sec:generalisation}, \S\ref{sec:recovery} \\
  Sparse suite & 2 & 36 × 10 & 1,000 & 4,730 & yes & no & planted & \S\ref{sec:comparison}, \S\ref{sec:discussion-reversal} \\
  Weighted suite & 2 & 16 × 10 & 1,000 & 13,790 & yes & yes & planted & \S\ref{sec:configuration} \\
  Contrast suite & 2 & 140 × 10 & 1,000 & 13,996 & yes & yes & planted & \S\ref{sec:configuration} \\
  Weights-only suite & 2 & 128 × 5 & 1,000 & 13,829 & yes & yes & planted & \S\ref{sec:configuration} \\
  Real-weight suite & 2 & 128 × 10 & 1,000 & 13,790 & yes & yes & planted & \S\ref{sec:configuration} \\
  \bottomrule
  \end{tabularx}
  \caption{Datasets used in this paper. The planted suites were generated by LFR, except the block-model suite, and \tabterm{Memb.} is the number of memberships of each overlapping node. \tabterm{Graphs} is the number of graphs, which for a planted suite is the number in one realization times the number of realizations, each a fresh draw from the same parameters. Node and edge counts are medians for datasets with more than one graph. \tabterm{Dir.} and \tabterm{Wgt.} mark directed and weighted graphs, and \tabterm{Use} gives the sections in which each dataset is mainly used.}
  \label{tab:corpora}  % chktex 24
\end{table}

\subsection{Planted Families and Real Graphs}
\label{sec:families}

Accuracy can be measured only where a reference cover exists, and the datasets supply one in two ways. Table~\ref{tab:corpora} lists every dataset used in this paper: three planted families, whose covers are known by construction, and five real directed graphs, two of which take a reference from their node metadata. Each planted suite is given a name below, and the tables use the same names.

The first planted family follows the LFR benchmark \autocite[{2}]{lancichinettiBenchmarkGraphsTesting2008} in its extension to directed graphs with overlapping communities \autocite[{1}]{lancichinettiBenchmarksTestingCommunity2009}. Its \emph{mixing parameter} \(\mu\) is the fraction of a node's edges whose other endpoint lies in none of the node's communities \autocite[{2}]{lancichinettiBenchmarksTestingCommunity2009}, with the same value for outgoing and incoming edges. The value requested is not exactly the value obtained. The generator is a reimplementation that wires edges by matching configuration-model stubs and omits the rewiring step of the reference implementation \ponep[11]{sec:data}{Section~3.4}. The realized mixing parameter, the fraction of a graph's edges that join two nodes with no planted community in common, \(|\{(u,v) \in E : m'_u \cap m'_v = \emptyset\}|/m\), therefore departs from the requested one. The graphs are labelled by the requested value \ponep[11]{sec:data}{Section~3.4}.

The graphs of a family are generated in suites, each over one grid of parameters, and most of the comparison is made on the \emph{main suite} of the LFR family. The suite combines nine mixing parameters, from \(\mu = 0.1\) to \(0.7\) in steps of \(0.1\) and then \(0.75\) and \(0.8\), with four planted-overlap levels: none, ten, 30, and 50 percent of nodes. This gives 36 \emph{parameter sets}, each represented by ten realizations of a 1,000-node graph. Each overlapping node of the main suite belongs to exactly two communities, and this number is the suite's \emph{membership cap}.

Further suites change one feature of the main suite at a time. The \emph{three-membership}, \emph{four-membership}, and \emph{five-membership suites} keep its grid and raise the cap, to test whether the results depend on it (Section~\ref{sec:generalisation}). The \emph{10,000-node suite} has five realizations over the whole grid, and the \emph{50,000-node suite} three realizations up to \(\mu = 0.6\) (Section~\ref{sec:comparison-scale}). In both, community sizes and density are held constant, so that the number of communities grows with the graph \ponep[12]{sec:data}{Section~3.4}. The \emph{sparse suite} is built at 1,000 nodes with a requested mean degree of five instead of 15, in ten realizations, to test the ranking on sparser graphs (Section~\ref{sec:comparison-sparse}).

The second family replaces the LFR generator with a directed, overlapping, degree-corrected stochastic block model. Its degree correction follows \textcite[3--4]{karrerStochasticBlockmodelsCommunity2011} and its treatment of overlap \textcite[2--3]{ballEfficientPrincipledMethod2011}. Both were defined for undirected graphs, and extended to directed ones \ponep[12]{sec:data}{Section~3.4}. In this model, the mixing parameter is not set node by node but is a single target for the whole graph, the expected fraction of edges between nodes with no community in common. Its one suite, the \emph{block-model suite}, uses the same grid and ten realizations per parameter set, so each set has a counterpart in the main suite. The two families are nevertheless not calibrated to be equally hard. The planted cover, collapsed to a partition, scores differently in each, and its score falls as planted overlap rises (Sections~\ref{sec:where} and~\ref{sec:generalisation}). Raw accuracies are therefore compared only between methods on the same graphs.

The third family applies the LFR construction with higher average weights on internal than on external edges (Section~\ref{sec:configuration}). It has four suites: the \emph{weighted suite}, on which the effect of the weights is measured; the \emph{contrast suite}, which varies the contrast between internal and external weights; the \emph{weights-only suite}, which places the planted communities in the weights alone; and the \emph{real-weight suite}, whose weights are drawn from those of two real graphs described below, \corpus{Enron} and \corpus{Advogato}.

Two of the five real graphs have reference covers and are used to test whether the ranking found on planted graphs transfers to real networks. The \corpus{wiki-topcats} hyperlink network takes the editorial categories of its articles as its reference, and the \corpus{email-Eu-core} network the departments of its members, which form a partition (Section~\ref{sec:wikitopcats}). The other three are weighted and have no reference cover: the \corpus{Enron} email network \autocite{Klimt2004IntroducingTE}, as the internal graph of correspondents within the organization and as the unrestricted graph \ponep[13]{sec:data}{Section~3.4}, and the \corpus{Advogato} trust network \autocite[658]{massaBowlingAloneTrust2009}. They are assessed only with diagnostics that do not require one (Sections~\ref{sec:fragmentation} and~\ref{sec:weights-source}).

\subsection{Selection Protocol, Margins, and Tests}
\label{sec:protocol}

An index scores one cover against its reference. A method, however, returns many covers of each graph, one for every setting of its grid, and a stochastic method one for every random seed at each setting. A comparison must therefore first reduce these runs to one score per graph, and the rule by which it does so is its \emph{selection protocol}. Four are used in this paper: the \emph{matched protocol}, \emph{held-out selection}, the \emph{default}, and the \emph{median setting} \ponep[34]{sec:matched}{Section~6.1}. Results are reported under the first unless another is named, and the other three test the results that could depend on it. The matched protocol averages scores across seeds within each setting and then selects the setting with the highest mean \ponep[34]{eq:protocols}{Equation~21}. Let \(\Omega_{s,r}\) denote the accuracy of the cover returned at setting \(s\) and seed \(r\), for the settings \(S\) of its grid and \(R\) seeds at each setting. The method's score on a graph is

\vspace{-5pt}
\begin{equation}\label{eq:matched}
  \max_{s \in S} \frac{1}{R} \sum_{r = 1}^{R} \Omega_{s,r}.
\end{equation}
\vspace{5pt}

\noindent Each setting therefore contributes one candidate score, however many seeds were run for it, whereas the best single run would favour a method run at more seeds \ponep[34]{tab:selection-protocol}{Table~15}.

The matched score has two limitations. First, it is a maximum over a grid, so it understates a method whose best setting lies beyond the grid's edge, and Section~\ref{sec:settings} reports how often an edge limited each method. Second, each graph's setting is chosen with that graph's own reference cover, so the matched score is an oracle score, that is, one that could not be obtained without a reference \ponep[35]{sec:matched}{Section~6.1}. The three other protocols reduce the runs without the scored graph's reference cover. Held-out selection uses the setting with the highest average score across graphs at the suite's other parameter sets. The default reads each method at its documented default setting, which for four methods had to be defined for this paper (Section~\ref{sec:settings}). The median setting takes the median score over a method's settings. The tables head the four protocols Matched, Held out, Default, and Median.

Methods are compared in pairs, graph by graph. Let \(s_A(g)\) be the score of method \(A\) on graph \(g\) under the index and the selection protocol in use, which Equation~\eqref{eq:matched} gives for the matched protocol. The \emph{margin} of \(A\) over another method \(B\) on a set of graphs \(\mathcal{G}\) is the mean of the paired differences,

\vspace{3pt}
\begin{equation}\label{eq:margin}
  \Delta_{A,B} = \frac{1}{|\mathcal{G}|} \sum_{g \in \mathcal{G}} \bigl(s_A(g) - s_B(g)\bigr),
\end{equation}
\vspace{3pt}

\noindent and \(B\) is the partition baseline unless another method is named. The pairing matters because each suite ranges from easy graphs to impossible ones, so the variation across graphs is much larger than any gap between methods \ponep[35--36]{sec:matched}{Section~6.1}. Because raw accuracies cannot be compared across overlap levels or families (Section~\ref{sec:families}), such comparisons also use margins.

When a margin is tested, the Wilcoxon signed-rank test is applied to the paired scores \autocite[7, 27]{demsarStatisticalComparisonsClassifiers2006}, and a difference is called significant where \(p < 0.05\). Because many such tests are made, each \(p\)-value is corrected by Holm's step-down procedure \autocites[66--67]{holmSimpleSequentiallyRejective1979}[13]{demsarStatisticalComparisonsClassifiers2006} within its family of tests, and every \(p\)-value reported is the corrected one. A family is one comparison under one selection protocol on one subset of graphs, taken across the seven overlapping methods and across the suites of one size, or across the mixing values of one suite. No correction is made across families.

On a planted suite, the Wilcoxon test has one limitation. The graphs of such a suite are the realizations of its parameter sets, and the test pools them, so its \(p\)-value concerns a margin over the mixture of parameter sets amongst the graphs tested. The main margins are therefore also given 95 percent bootstrap intervals, from 10,000 resamples that each redraw, with replacement, the realizations of every parameter set. At 50,000 nodes, with three realizations of each parameter set, the intervals understate the uncertainty. Section~\ref{sec:comparison} also reports at how many parameter sets each margin, averaged over the realizations, was positive.

\section{Detection Methods}
\label{sec:methods}

Having defined the indices, the datasets, and the selection protocol, the paper now turns to the methods themselves. This section introduces them, states how each was implemented, and gives the settings at which each was run.

\subsection{The Methods Compared}
\label{sec:roster}

The seven overlapping methods were selected under two constraints, both set by the networks that motivate this paper (Section~\ref{sec:introduction}). Their edges are directed, and their number of communities is unknown. Each method, as run, therefore returns an overlapping cover of a directed graph, and none, as published, requires the number of communities as input. The direction of the edges could have been discarded, a common way of applying methods designed for undirected graphs, but that would ignore the information it carries \autocite[106]{malliarosClusteringCommunityDetection2013}.

Within these constraints, one method was taken from each of the seven families of Section~\ref{sec:related}, which differ in the mechanism by which a cover is built. OSLOM, the Order Statistics Local Optimization Method \autocite{lancichinettiFindingStatisticallySignificant2011}, tests each community for statistical significance against a configuration-model null. SLPA, the Speaker--listener Label Propagation Algorithm \autocite{xieSLPAUncoveringOverlapping2011}, accumulates labels through repeated exchange between neighbouring nodes. Ego-splitting \autocite{epastoEgoSplittingFrameworkNonOverlapping2017} resolves each node's ego-network into personas and partitions the result. CD-DAWN, for Community Detection in Directed And Weighted Networks \autocite{kumarOverlappingCommunityDetection2025}, expands communities from seeds. CPMd, the directed version of the clique percolation method \autocite{pallaDirectedNetworkModules2007}, joins directed cliques that share all but one node. LinkCommunities \autocite{ahnLinkCommunitiesReveal2010,kalinkaLinkcomm2011} clusters edges, and each node belongs to the communities of its edges.\footnote{The name is that under which \textcite[{3}]{hricCommunityDetectionNetworks2014} compared the method.} CoDA, for Communities through Directed Affiliations \autocite{yangDetectingCohesive2mode2014}, fits a model in which each node sends and receives edges through its outgoing and incoming affiliations with each community. It alone of the seven has a parameter for the number of communities, which it selects by the likelihood of held-out node pairs \autocite[327]{yangDetectingCohesive2mode2014}. In this paper, that number was nevertheless varied as a setting (Section~\ref{sec:settings}).

The constraints, and the choice of one method per family, left other methods out. Both constraints excluded NOCD, which assumes an undirected, unweighted graph \autocite[1]{shchurOverlappingCommunityDetection2019} and requires the number of communities, given to every method in its authors' comparison \autocite[3]{shchurOverlappingCommunityDetection2019}. BigCLAM, by contrast, selects its number of communities by held-out likelihood \autocite[592]{yangOverlappingCommunityDetection2013}, but it is stated for undirected networks \autocite[591]{yangOverlappingCommunityDetection2013}. Its counterpart for directed networks, CoDA \autocite[326]{yangDetectingCohesive2mode2014}, is the one compared in this paper.

Other methods belong to a family that is already represented. Like SLPA, COPRA propagates labels according to the rule of \textcite[{1}]{raghavanLinearTimeAlgorithm2007}, under which each node adopts the label held by most of its neighbours, and it also caps the number of communities a node may join \autocite[5]{gregoryFindingOverlappingCommunities2010}. DEMON runs label propagation inside each node's ego-network \autocite[2]{cosciaDEMONLocalFirstDiscovery2012} and is stated to handle directed graphs \autocite[3]{cosciaDEMONLocalFirstDiscovery2012}. In the link-partitioning family, neither aLSEC \autocite[90]{phamAutomatedDetectionEdge2024} nor its weighted extension \autocite[6]{liModelbasedEdgeClustering2025} entered the main comparison.

That extension, WECAN, for Weighted Edge Clustering Adjusting for Noise, meets both constraints, since it clusters weighted, directed edges and selects its own number of clusters \autocite[4]{liModelbasedEdgeClustering2025}. It was nevertheless excluded from the main comparison for two reasons: LinkCommunities already represents its family, and WECAN cannot run on unweighted graphs.\footnote{Including WECAN in the main comparison would have required running that comparison on the weighted suite. That suite spans \(\mu \in [0.3, 0.6]\), compared with \([0.1, 0.8]\) for the main suite, and would therefore not show where detection fails (Sections~\ref{sec:comparison-results} and~\ref{sec:competence}).} The method fits a distribution to the edge weights to separate a noise component, and the main suite, which is unweighted, provides no weights from which to estimate that component. WECAN was measured instead on the weighted suite (Section~\ref{sec:weights}), and Appendix~\ref{app:wecan} describes how it was run.

Three partitioning methods complete the comparison, a baseline and two controls. Leiden \autocite{traagLouvainLeidenGuaranteeing2019} serves as the baseline, and comparing the overlapping methods with it tests whether their additional memberships improve accuracy. As run, it maximizes the directed modularity of \textcite[2]{leichtCommunityStructureDirected2008} with the null term scaled by a resolution parameter.

The first control, Infomap \autocite{rosvallMapsRandomWalks2008}, was run to test the choice of baseline. It seeks the partition of a graph that minimizes the expected description length of a random walk on it, and on a directed graph the walk follows the directions of the edges \autocite[1120--1121]{rosvallMapsRandomWalks2008}. This objective differs from Leiden's, so a result that held against both methods would not be specific to modularity maximization. Infomap also meets the two constraints under which the overlapping methods were selected, since it accepts a directed graph and chooses its own number of modules. Its published record was a further reason for choosing it. In a comparison that included directed and weighted benchmark graphs, \citeauthor{lancichinettiCommunityDetectionAlgorithms2009} found it \enquote{the best performing on the set of benchmarks we have examined here} (\citeyear[10]{lancichinettiCommunityDetectionAlgorithms2009}). Its results are reported in Sections~\ref{sec:infomap} and~\ref{sec:inversion-real}, and its implementation is documented in Appendix~\ref{app:infomap}. Leiden remains the partition baseline of every other comparison.

The second control is the degree-corrected stochastic block model (DC-SBM) of \textcite[3--4]{karrerStochasticBlockmodelsCommunity2011}, a partitioning method of another kind. Leiden and Infomap are descriptive methods, which return the partition that a criterion of their own prefers, whereas an inferential method such as the DC-SBM starts from \enquote{an explicit definition of what constitutes community structure, via a generative model for the network} \autocite[2]{peixotoDescriptiveVsInferential2023}. A stochastic block model \enquote{groups nodes in blocks with arbitrary probabilities of connections between them}, and its degree-corrected variant also takes each node's degree as a parameter, \enquote{incorporating degree variability inside each block} \autocite[2]{peixotoHierarchicalBlockStructures2014}. As fitted, the model selects its number of blocks by minimizing the description length of the graph and of its own parameters \autocite[2, 4]{peixotoHierarchicalBlockStructures2014}, on directed as on undirected graphs \autocite[3]{peixotoHierarchicalBlockStructures2014}. The DC-SBM therefore meets the same two constraints as Infomap. Its results are reported beside Infomap's, and its implementation is documented in Appendix~\ref{app:dcsbm}.\footnote{Each control has an overlapping counterpart that also handles directed graphs and chooses the number of communities itself. An extension of Infomap to overlapping modules compresses the flow of a random walker guided by the directed links \autocite[1--3]{viamontesesquivelCompressionFlowCan2011}, and block models whose groups may overlap select their number of groups by description length \autocite[1--2, 16]{peixotoModelSelectionHypothesis2015}. Neither was run. For the block model, a pilot on planted graphs of 1,000 nodes found that the fitted covers depended on the release of the \emph{graph-tool} library \autocite{peixotoGraphtoolPythonLibrary2014} and on how the fit was started and refined, so its result would have rested on a fitting protocol designed for this paper. The two families therefore enter the comparison only through the controls, which return partitions (Section~\ref{sec:limits-methods}).}

\subsection{Implementations}
\label{sec:implementation}

The code for the seven overlapping methods has three origins. OSLOM and CoDA were run from their authors' code. CD-DAWN and LinkCommunities are \emph{reimplementations}, written for this paper to reproduce an existing binary or package and validated against its output. SLPA, ego-splitting, and CPMd are \emph{implementations}, also written for this paper but validated by other means. The baseline and the two controls were run from published libraries: \emph{leidenalg}, \emph{infomap}, and \emph{graph-tool} \autocite{peixotoGraphtoolPythonLibrary2014}. For each method, Appendix~\ref{app:implementations} gives the version, the code that was run, any departures from the published description, and any validation.

Five of the seven overlapping methods depart from their published descriptions. SLPA and ego-splitting were extended to directed and weighted graphs, which their descriptions do not treat. CD-DAWN follows its authors' code where that differs from their pseudocode. LinkCommunities, described by its authors for undirected networks, was run in the directed form of the \emph{linkcomm} package, which keeps one edge of each reciprocated pair. CoDA's membership thresholds follow its authors' code. Its model gives each node an outgoing and an incoming membership in a community, and a node was assigned to a community only where it holds both, since the authors do not say which of the two they scored. Of the remaining two methods, OSLOM was run unmodified, and CPMd follows its published definition.

SLPA's implementation also adds a stage that is not part of the published algorithm. This size-shaping stage merges communities below a lower size threshold and splits those above an upper threshold. No other method shapes communities to a size range given in advance, so the stage gives SLPA an advantage that the others lack. The name SLPA therefore refers to two configurations in this paper. The shaped configuration is scored against the planted covers, and Section~\ref{sec:comparison-results} reports what the stage contributed there. The unshaped configuration is used where no reference cover exists and covers are read for their shape \ponep[14]{sec:methods}{Section~3.5}. Neither SLPA nor OSLOM, which has no such stage, is then shaped, and any size floor is applied to the two methods alike, after detection. The two real graphs with a reference cover use both configurations. Where all the methods are compared on them, SLPA is unshaped (Section~\ref{sec:inversion-real}), and the shaped configuration is scored there only in a separate comparison with OSLOM (Section~\ref{sec:size-shaping}).

\subsection{Settings}
\label{sec:settings}

Each method was run over a grid of settings, which the selection protocol reduces to one score for each graph (Section~\ref{sec:protocol}). Table~\ref{tab:grids} lists the grids used on the planted suites of 1,000 nodes, with each method's default and its number of settings. Each stochastic method was run at five seeds per setting, and the two deterministic ones, CPMd and LinkCommunities, once. Together, these grids amount to 1,454 detection runs on each graph, and to 3,140,640 over the 2,160 graphs of the six unweighted suites of that size. The grids used at larger sizes and on the real graphs differ and are described with those comparisons (Sections~\ref{sec:comparison-scale} and~\ref{sec:inversion-real}). For four methods, SLPA, CPMd, CoDA, and the DC-SBM, the default had to be defined for this paper. The rest of this subsection takes the methods in the order of the table, then reports how often the edge of a grid limited a method, and ends with the use of edge weights.

\begin{table}[b!]
 \sffamily\footnotesize%
 \begin{tabularx}{\textwidth}{ll>{\raggedright\arraybackslash}X>{\raggedright\arraybackslash}Xcc}
  \toprule
  \scriptsize\textbf{Method} & \scriptsize\textbf{Parameter} & \scriptsize\textbf{Values} & \scriptsize\textbf{Default} & \scriptsize\textbf{Settings} & \scriptsize\textbf{Seeds} \\
  \midrule
  \multirow{2}{*}{OSLOM} & Significance threshold & 0.025 to 0.999 (13) & 0.1 & \multirow{2}{*}{104} & \multirow{2}{*}{5} \\
   & Coverage & 0.05 to 1 (8) & 0.5 &  &  \\
  \cmidrule(lr){1-6}
  \multirow{3}{*}{SLPA} & Threshold \textit{r} & 0.05 to 0.5 (9) & 0.1 & \multirow{3}{*}{36} & \multirow{3}{*}{5} \\
   & Lower size threshold \textit{s}\tmsubx{\textup{min}} & 10, 20 & 10 &  &  \\
   & Direction-aware weights & no, yes & no &  &  \\
  \cmidrule(lr){1-6}
  \multirow{3}{*}{ego-splitting} & Local step & components, Leiden & components & \multirow{3}{*}{32} & \multirow{3}{*}{5} \\
   & Resolution & 0.5 to 6 (8) & 1 &  &  \\
   & Smallest community kept & 3, 10 & 3 &  &  \\
  \cmidrule(lr){1-6}
  \multirow{2}{*}{CD-DAWN} & Proximity threshold \textit{ρ}\tmsub{0} & 0.1 to 0.5 (5) & 0.3 & \multirow{2}{*}{25} & \multirow{2}{*}{5} \\
   & Overlap threshold \textit{θ}\tmsub{0} & 0.1 to 0.5 (5) & 0.4 &  &  \\
  \cmidrule(lr){1-6}
  CPMd & Clique size \textit{k} & 3 to 20 (18) & rule of \S\ref{sec:settings} & 19 & 1 \\
  \cmidrule(lr){1-6}
  LinkCommunities & Cut factor \textit{f} & 0.5 to 5 (25) & 1 & 25 & 1 \\
  \cmidrule(lr){1-6}
  CoDA & Communities \textit{K} & \textit{n}/10 to \textit{n}/200 (15) & 100 & 16 & 5 \\
  \cmidrule(lr){1-6}
  Leiden (baseline) & Resolution & 0.5 to 8 (9) & 1 & 9 & 5 \\
  \cmidrule(lr){1-6}
  \multirow{2}{*}{Infomap} & Markov time & 0.3 to 1.5 (29) & 1 & \multirow{2}{*}{58} & \multirow{2}{*}{5} \\
   & Trials & 1, 10 & 1 &  &  \\
  \cmidrule(lr){1-6}
  DC-SBM & Form & flat, nested & shorter description & 2 & 5 \\
  \bottomrule
  \end{tabularx}
  \caption{Each method's grid on the six planted suites of 1,000 nodes: the parameters varied, the values each took, and the documented default, with the number of settings in the grid and of random seeds run at each setting. A parameter with more than three values is given as its range, with the number of its values in parentheses, and \textit{n} is the number of nodes. CPMd's default and CoDA's fixed default are each a further setting of their grids, and the default of the DC-SBM is, on each graph, the form with the shorter description length. CPMd and LinkCommunities are deterministic, and each of their settings was run once.}
  \label{tab:grids}  % chktex 24
\end{table}

OSLOM's grid varies two parameters, its significance threshold and its coverage, and extends past both ends of the range that each had in its original grid. Section~\ref{sec:inert} gives that grid and measures how much the extension mattered. A third parameter, the search depth, was set outside the grid. The depth is the number of optimization runs at each level of OSLOM's hierarchy, and it is a free parameter that affects results \ponep[45]{sec:discussion-shared}{Section~8.2}. The default depths, ten runs at the first level and 50 at higher levels (10/50), were used on the planted suites, the \corpus{wiki-topcats} subsamples, and \corpus{email-Eu-core}. On those two real graphs, OSLOM was also run at 3/3 and 20/50 in the comparison of all the methods, which measures how much the depth mattered there (Section~\ref{sec:inversion-real}). A depth of 3/3 was used for the covers read for shape without a reference cover, where the defaults were computationally too costly (Section~\ref{sec:fragmentation}). In each case, every configuration compared was run at the same depth.

SLPA's three parameters are defined with its implementation (Appendix~\ref{app:slpa}). Because its size-shaping stage is an addition of this paper's implementation and has no published setting (Section~\ref{sec:implementation}), its default is a setting chosen for this paper, a threshold of 0.1 and a lower size threshold of ten. The remaining settings lie outside the grid. On the planted suites, its iteration budget was \(T = 20\), and its size-shaping stage ran with a ceiling of \(s_{\max} = 150\) and a split size of \(s_{\text{split}} = 100\) (Appendix~\ref{app:slpa}). The lower threshold, the ceiling, and the split size were set from the suites' planted community sizes, so the stage used the planted scale on those graphs. A budget of \(T = 20\) lies at the lower edge of the range beyond which the authors reported relatively stable output \autocite[345]{xieSLPAUncoveringOverlapping2011}. On the two datasets where both 20 and 50 were swept, the longer budget had no consistent effect on accuracy, helping slightly on one and costing slightly on the other. For the reference-free shape diagnostics \ponep{sec:battery}{Section~7.2}, SLPA was run at \(r = 0.15\) and \(T = 50\) with its size-shaping stage disabled (Section~\ref{sec:implementation}).

Ego-splitting has three parameters. The first is the local step that clusters each node's ego-network, by connected components as published or by Leiden. The second is the resolution of the Leiden step that partitions the persona graph, and the third is the size below which a community is dropped. CD-DAWN has two thresholds. It admits a node to a seed's community when their proximity exceeds \(\rho_0\), and it merges two communities when their overlap exceeds \(\theta_0\) \autocite[13--14]{kumarOverlappingCommunityDetection2025}. Its default is the pair of values its authors found best, \(\rho_0 = 0.3\) and \(\theta_0 = 0.4\) \autocite[16]{kumarOverlappingCommunityDetection2025}.

CPMd's only parameter is the clique size \(k\). Its grid includes every \(k\) from three to 20, beyond the range of three to six typically selected for the undirected method \autocite[816]{pallaUncoveringOverlappingCommunity2005}. On a graph whose largest directed clique has fewer than \(k\) nodes, no module exists, and the empty cover scores zero on all three indices. Such a setting cannot raise CPMd's maximum over the grid, but it can lower its median.

CPMd has no documented default, so one was defined for this paper from the practice of its authors. For a whole network, they set \(k\) just below the critical point of the percolation transition, to find as many modules as possible without a giant one \autocite[9]{pallaDirectedNetworkModules2007}. For an unweighted graph, the authors of the undirected method selected \enquote{the smallest value of \(k\) for which no giant community appears} \autocite[817]{pallaUncoveringOverlappingCommunity2005}. On weighted graphs, they lowered the weight threshold until the largest community was twice as large as the second largest \autocite[816]{pallaUncoveringOverlappingCommunity2005}. That ratio is taken in this paper as the mark of a giant module, so CPMd's default is \(k^{*} = \min\{k : |C_1(k)| \le 2\,|C_2(k)|\}\), where \(C_1(k)\) and \(C_2(k)\) are the largest and second-largest modules at \(k\). A value of \(k\) that produces a single module counts as producing a giant one. If no \(k\) qualifies, the \(k\) with the smallest ratio \(|C_1(k)|/|C_2(k)|\) is selected, and the smaller \(k\) on a tie. This rule uses no reference cover. The default rule is a further setting of the grid, which therefore has 19 settings.

LinkCommunities varies the height at which its dendrogram of edges is cut. Its default is the density cut, the height \(h_D\) at which partition density is greatest (Appendix~\ref{app:linkcommunities}), and the method's authors noted that \enquote{meaningful structure exists above and below that threshold} \autocite[761]{ahnLinkCommunitiesReveal2010}. The other settings are defined relative to it. A factor \(f\) multiplies the similarity at the density cut, \(1 - h_D\), which places the new cut at height \(h_f = 1 - f\,(1 - h_D)\). The factors are spaced most closely around \(f = 1\), the density cut itself. Because every cut is placed relative to its own graph, the same factors are used at every graph size. On some graphs, the larger factors leave no cluster with more than two edges and so yield an empty cover, which, as for CPMd, cannot raise the maximum over the grid but can lower the median. The \emph{linkcomm} package's weight \(\delta\), applied to shared neighbours linked in the opposite orientation, was fixed at its default of 0.5.

CoDA's parameter is its number of communities, set to \(K = n/d\) for divisors \(d\) spaced evenly on a logarithmic scale. The number therefore grows with graph size, from five to 100 communities at 1,000 nodes and from 250 to 5,000 at 50,000. Its authors selected \(K\) by the likelihood of held-out node pairs \autocite[327]{yangDetectingCohesive2mode2014}. The authors' binary, whose selection departs from the published description (Appendix~\ref{app:coda}), chose \(K = 100\), the largest of its candidates from five to 100, on every seed of all 1,800 graphs in the five 1,000-node suites of Sections~\ref{sec:comparison-results} and~\ref{sec:generalisation}. The binary's fixed default, also \(K = 100\), was therefore taken as CoDA's documented default, and \(K\) was varied like the resolution parameters of the other methods. The fixed default is a further setting, so the grid has 16 settings.

Of the three partitioning methods, the baseline has one parameter, a resolution that scales the null term of its modularity (Section~\ref{sec:roster}). Infomap's counterpart is its Markov time, which scales the flow along the edges, and with it the cost of moving between modules. It acts as the method's resolution parameter, with values below one favouring more and smaller modules and values above one fewer and larger ones \autocite[5]{schaubEncodingDynamicsMultiscale2012}. The map equation encodes one-step transitions of the walk, which corresponds to a Markov time of one \autocite[2--3]{schaubMarkovDynamicsZooming2012}. Infomap's trials are independent optimizations, of which the partition with the shortest description length is kept. The grid of Table~\ref{tab:grids} runs from 0.3 to 1.5, spacing its Markov times at 0.025 between 0.8 and 1.2 and more widely outside, and includes the package's documented default of a Markov time of one and a single trial.

The DC-SBM infers its number of blocks, so its grid has no resolution parameter. Its two settings are the flat and the nested form of the model. In the flat form, the number of detectable blocks grows only as the square root of the number of nodes. The nested form, a hierarchy of block models, lowers the smallest detectable block to a size that grows only logarithmically \autocite[2]{peixotoHierarchicalBlockStructures2014}. Both forms were fitted, and the default defined for this paper takes whichever form has the shorter description length on each graph.

OSLOM's grid was not the only one extended. Because the matched score is a maximum over a grid (Section~\ref{sec:protocol}), every method's grid was extended beyond its original range, and the added runs were pooled into the comparison. On the main suite, an edge of the grid still limited two methods. On 76 of the suite's 360 graphs, CD-DAWN's best setting lay at an edge of its grid, mostly at the lowest overlap threshold, and the last step of the grid still added more than 0.01, by up to 0.1832. The same held for OSLOM on eight graphs, by up to 0.0191, and on six of them the edge was a coverage of 1.0, the largest value the parameter accepts. CD-DAWN's scores on those graphs, and OSLOM's on its other two, are therefore lower bounds. For every other method, the last step added more than 0.01 on at most one graph. On the other five 1,000-node suites, CD-DAWN was limited in the same way on 60 to 103 graphs and OSLOM on ten to 33. Of the other methods, SLPA was limited on up to 21 graphs, with five memberships; ego-splitting on eight, under the block model; and none of the rest on more than two.

The last matter is edge weights. The planted suites of the main comparison are unweighted, and CPMd, LinkCommunities, and CoDA were run without weights on every graph, CoDA because its model does not use them. OSLOM reads a graph's edge weights only with its option \texttt{-w}, and with \texttt{-uw} it treats the graph as unweighted. In the tables, these options label every method's weighted and unweighted configurations.

\section{Comparison on Planted Graphs}
\label{sec:comparison}

This section compares the seven overlapping methods with the partition baseline on the planted suites of Section~\ref{sec:families}. It first ranks the methods on the main suite and shows how far OSLOM's place in that ranking depended on the extent of its grid. It then traces OSLOM's margin to its additional memberships, tests the margin under a second generator and higher membership caps, and measures how much of the planted overlap each method recovered. Four further comparisons test the ranking on sparser graphs, against other partitioning methods, on undirected graphs, and on larger graphs. The last subsection describes how the methods failed at high mixing. Unless otherwise noted, methods are scored against the planted covers under \(\Omega\), at settings selected by the matched protocol of Section~\ref{sec:protocol}.

\subsection{Ranking of the Methods}
\label{sec:comparison-results}

The comparison begins on the main suite (Section~\ref{sec:families}). Table~\ref{tab:methods} gives each method's mean accuracy over three sets of its graphs: all of them, those at \(\mu \le 0.5\), and those at \(\mu \le 0.5\) with planted overlap.

\begin{wraptable}{R}{0pt}
 \sffamily\footnotesize%
 \begin{tabular}{lccc}
  \toprule
   &  & \multicolumn{2}{c}{\scriptsize\textbf{\textit{μ}\tmthick{}≤\tmthick{}0.5}} \\
  \cmidrule(lr){3-4}
  \scriptsize\textbf{Method} & \scriptsize\textbf{all (\textit{n}\tmthick{}=\tmthick{}360)} & \scriptsize\textbf{all (\textit{n}\tmthick{}=\tmthick{}200)} & \scriptsize\textbf{ov. (\textit{n}\tmthick{}=\tmthick{}150)} \\
  \midrule
  OSLOM & 0.5922 & 0.8522 & 0.8030 \\
  Leiden (baseline) & 0.5714 & 0.7910 & 0.7213 \\
  CoDA & 0.4440 & 0.7258 & 0.6844 \\
  DC-SBM (control) & 0.4579 & 0.7220 & 0.6296 \\
  SLPA & 0.4878 & 0.6899 & 0.6234 \\
  Infomap (control) & 0.4107 & 0.7120 & 0.6203 \\
  ego-splitting & 0.4180 & 0.6252 & 0.6035 \\
  CPMd & 0.3163 & 0.5260 & 0.4516 \\
  CD-DAWN & 0.2834 & 0.4928 & 0.4126 \\
  LinkCommunities & 0.3088 & 0.4988 & 0.3925 \\
  \bottomrule
  \end{tabular}
  \caption{Mean accuracy against the planted cover (Ω) on the main suite under the matched selection protocol, in which the mean over seeds is taken first and the maximum over settings second. The columns are all graphs, the graphs at \textit{μ}\tmthick{}≤\tmthick{}0.5, and those of them with planted overlap (\tabterm{ov.}). Each of the suite's 36 graphs is drawn in ten realizations, each scored as a graph of its own, and every method is scored on the same graphs. Methods, the partition baseline and the two controls amongst them, are ordered by the last column.}
  \label{tab:methods}  % chktex 24
\end{wraptable}

Across the whole suite, SLPA, ego-splitting, CD-DAWN, CPMd, LinkCommunities, and CoDA scored significantly below the partition baseline, by margins from 0.0835 to 0.2879. OSLOM's margin was 0.0209, significant and positive in all ten realizations. Under held-out selection (Section~\ref{sec:protocol}), the margin fell to 0.0134 and was not significant. On the 270 graphs with planted overlap, OSLOM's margin increased to 0.0357 and was positive in all ten realizations, while the other six remained below the baseline. No other overlapping method scored above it anywhere in Table~\ref{tab:methods}, and OSLOM's lead narrowed as memberships per node were added (Section~\ref{sec:generalisation}).

\begin{wrapfigure}{R}{0pt}
  \includegraphics[width=\floatcolumn,alt={Line plot of accuracy against the planted cover as the mixing parameter increases, one line per method with a shaded band for the spread between realizations, and the partition baseline drawn as a dashed reference. OSLOM is above the reference up to a mixing parameter of 0.5 and below it at 0.6, and all eight methods are below 0.1 by 0.75.}]{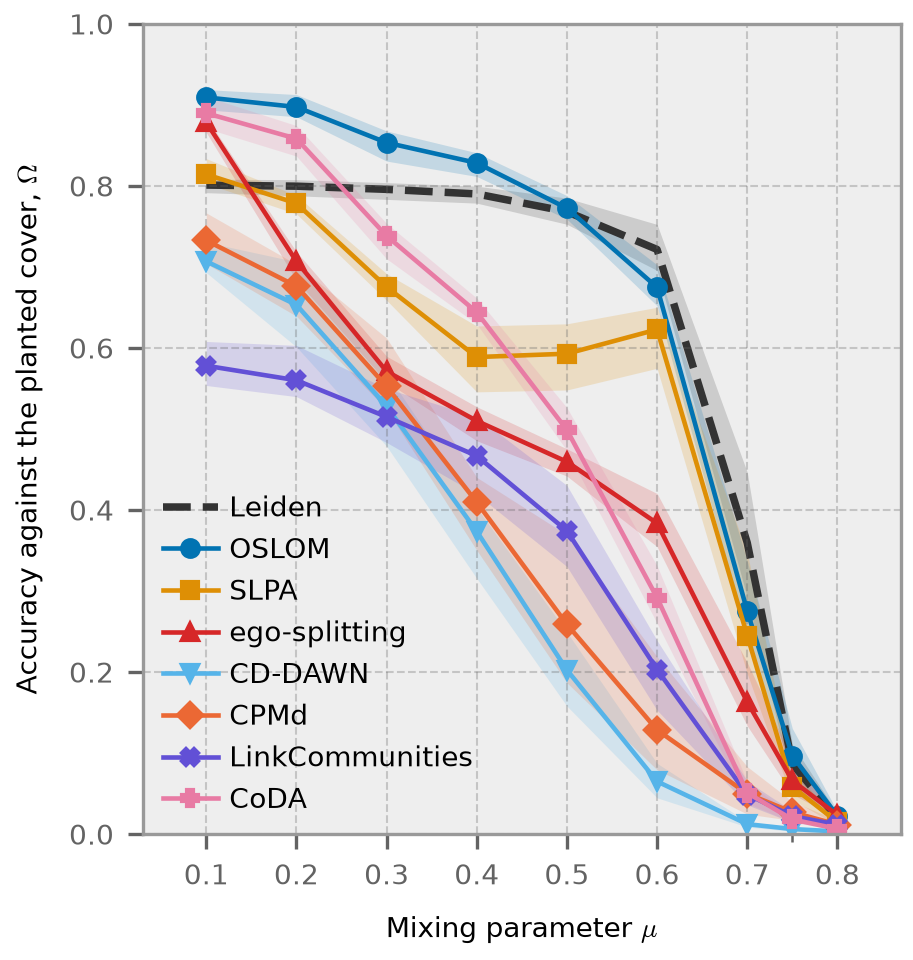}
  \caption{Accuracy against the planted cover (Ω) as the mixing parameter increases, under the matched protocol. Lines show means over the 40 graph realizations at each mixing value (four planted-overlap levels, each with ten realizations). The dashed curve marks the partition baseline. Each band spans the lowest and highest realization means.}
  \label{fig:methods-vs-mu}
\end{wrapfigure}

Figure~\ref{fig:methods-vs-mu} separates the whole-suite average by mixing parameter. Up to \(\mu = 0.4\), OSLOM scored higher than the partition baseline on all 120 graphs that were not tied, consistent with its design for detecting overlap. At \(\mu = 0.5\), the difference was not significant, and at \(\mu = 0.6\) and \(0.7\) the baseline was ahead. From \(\mu = 0.75\), all eight methods scored near zero. OSLOM's lead of 0.0064 over the baseline there was significant, but the two averaged below 0.06 over \(\mu = 0.75\) and \(0.8\). Its whole-suite margin of 0.0209 therefore combined a lead of 0.0755 at \(\mu \le 0.4\) with a deficit of 0.0656 at \(\mu = 0.6\) and \(0.7\). SLPA, ego-splitting, and CoDA also led the baseline at the lowest mixing, SLPA and ego-splitting at \(\mu = 0.1\) and CoDA at \(\mu = 0.1\) and \(0.2\). Each fell significantly behind it from the next mixing value to \(\mu = 0.75\).

\begin{table}[b!]
 \sffamily\footnotesize%
 \begin{tabular*}{\textwidth}{@{\extracolsep{\fill}}@{}lcccc@{\hspace{6pt}}c@{}}
  \toprule
  \scriptsize\textbf{Method} & \scriptsize\textbf{Ω} & \scriptsize\textbf{Margin} & \scriptsize\textbf{Wins} & \scriptsize\textbf{Sets} & \scriptsize\textbf{\textit{p}} \\
  \midrule
  OSLOM & 0.8030 & +0.0817 & 138/150 & 14/15 & 1.2\tmmed{}×\tmmed{}10\tmsup{−23} \\
  CoDA & 0.6844 & −0.0369 & 65/150 & 6/15 & 0.0338 \\
  SLPA & 0.6234 & −0.0979 & 28/150 & 3/15 & 1.3\tmmed{}×\tmmed{}10\tmsup{−18} \\
  ego-splitting & 0.6035 & −0.1177 & 42/150 & 4/15 & 2.2\tmmed{}×\tmmed{}10\tmsup{−10} \\
  CPMd & 0.4516 & −0.2697 & 1/150 & 0/15 & 9.7\tmmed{}×\tmmed{}10\tmsup{−25} \\
  CD-DAWN & 0.4126 & −0.3087 & 0/150 & 0/15 & 9.7\tmmed{}×\tmmed{}10\tmsup{−25} \\
  LinkCommunities & 0.3925 & −0.3287 & 0/150 & 0/15 & 9.7\tmmed{}×\tmmed{}10\tmsup{−25} \\
  \bottomrule
  \end{tabular*}
  \caption{Mean accuracy against the planted cover (Ω) of each overlapping method on the 150 graphs with planted overlap at \textit{μ}\tmthick{}≤\tmthick{}0.5. Margins are against Leiden (Ω\tmthick{}=\tmthick{}0.7213), paired on the graph, and \textit{p} is from the Wilcoxon signed-rank test, corrected by Holm's procedure over the 42 tests of its family (Section~\ref{sec:protocol}). \tabterm{Wins} exclude graphs on which the two scored identically, as that test does. \tabterm{Sets} counts the 15 parameter sets, each a mixing parameter and a planted-overlap level, at which the margin averaged over the realizations was positive.}
  \label{tab:overlap-subset}  % chktex 24
\end{table}

Table~\ref{tab:overlap-subset} isolates the 150 graphs with planted overlap at \(\mu \le 0.5\). They form the suite's \emph{overlap subset}, a name used below for the same graphs of any suite, and comprise 15 parameter sets, each in ten realizations. In a graph-by-graph comparison, OSLOM's mean margin over the partition baseline was 0.0817, with a 95 percent bootstrap interval of 0.0793 to 0.0842. Its score was higher on 138 of the 150 graphs and at 14 of the 15 parameter sets. The paired Wilcoxon signed-rank test gave \(p = 1.2\times 10^{-23}\). OSLOM remained significantly ahead under every selection protocol \ponep[34]{tab:selection-protocol}{Table~15}, by between 0.0807 and 0.1345. Under each protocol, it scored higher on at least 128 of the 150 graphs. On the same subset, each of the other six overlapping methods fell significantly short of the partition baseline, by between 0.0369 and 0.3287.

Two qualifications apply to SLPA's place in these rankings. Its place above ego-splitting in Table~\ref{tab:overlap-subset} held under \(\Omega\) alone. Ego-splitting was ahead under \(\text{NMI}_{\max}\) and \(F_1\), not significantly, and under \(\Omega\) when the graphs were relabelled by their realized mixing \ponep[11, 46]{sec:data,sec:discussion-index}{Sections~3.4 and 8.3}. SLPA's scores were also obtained with its size-shaping stage (Section~\ref{sec:implementation}). Without the stage, at the configuration used on the real graphs, SLPA scored 0.2662 over the main suite and 0.4100 on its graphs with planted overlap at \(\mu \le 0.5\), against 0.4878 and 0.6234 with it. Its shortfall against the baseline would therefore have been larger without the stage, although the two configurations also differ in their grids.

\subsection{OSLOM's Lead and the Extent of Its Grid}
\label{sec:inert}

OSLOM's lead over the whole suite depended on how far its grid extended. The matched protocol selects, for each graph, the setting with the highest mean score across seeds (Section~\ref{sec:protocol}). This selection is fair only if the grid covers the relevant parameter range, not a part of it. Table~\ref{tab:inertness} shows how much OSLOM's accuracy varied with its threshold and coverage on the main suite and the weighted suite, with ten realizations of each graph. The spread of a parameter is the difference between the highest and the lowest mean accuracy across its levels. On the main suite, whose grid is that of Table~\ref{tab:grids}, the spread was 0.2642 across thresholds and 0.1371 across coverages, far larger than OSLOM's margin of 0.0209 over the partition baseline. The weighted suite of Section~\ref{sec:weights} was run on OSLOM's original grid of 15 settings, three thresholds from 0.05 to 0.2 and five coverages from 0.1 to 0.9, and none of its spreads exceeded 0.0138.

\begin{table}[b!]
 \sffamily\footnotesize%
 \begin{tabular*}{\textwidth}{@{\extracolsep{\fill}}lllcccc}
  \toprule
  \scriptsize\textbf{Suite} & \scriptsize\textbf{Weights} & \scriptsize\textbf{Parameter} & \scriptsize\textbf{Levels} & \scriptsize\textbf{Worst} & \scriptsize\textbf{Best} & \scriptsize\textbf{Spread} \\
  \midrule
  \multirow{2}{*}{Main} & \multirow{2}{*}{\texttt{-uw}} & threshold & 13 & 0.2940 & 0.5582 & 0.2642 \\
   &  & coverage & 8 & 0.4178 & 0.5549 & 0.1371 \\
  \cmidrule(lr){1-7}
  \multirow{4}{*}{Weighted} & \multirow{2}{*}{\texttt{-uw}} & threshold & 3 & 0.7635 & 0.7687 & 0.0052 \\
   &  & coverage & 5 & 0.7643 & 0.7671 & 0.0027 \\
   & \multirow{2}{*}{\texttt{-w}} & threshold & 3 & 0.7339 & 0.7438 & 0.0098 \\
   &  & coverage & 5 & 0.7309 & 0.7446 & 0.0138 \\
  \bottomrule
  \end{tabular*}
  \caption{Mean accuracy at each level of OSLOM's two parameters, its threshold and its coverage, on the planted suites over ten realizations of each, averaged over the levels of the other parameter. \tabterm{Levels} is the number of values the parameter took, \tabterm{Worst} and \tabterm{Best} are the lowest and highest of those means, and \tabterm{Spread} is their difference. The suites are named as in Table~\ref{tab:corpora}.}
  \label{tab:inertness}  % chktex 24
\end{table}

The large spreads came from the ends of the extended grid. Within the original 15 settings, neither spread on the main suite exceeded 0.0098. At \(\mu \le 0.5\), mean accuracy stayed at or above 0.80 at every threshold up to 0.9, but fell to 0.404 at 0.999, and it was 0.584 at a coverage of 1.0. Above \(\mu = 0.5\), however, the matched protocol selected a threshold of at least 0.95 or a coverage of 1.0 on 100 of the 160 graphs. Restricted to the original settings, OSLOM would have scored 0.5661 over the whole suite rather than 0.5922, below the partition baseline's 0.5714, and most of the difference arose above \(\mu = 0.5\). The selection was therefore fair only because the grid was extended beyond the original one to include these extremes \ponep[35]{sec:matched}{Section~6.1}.

\subsection{The Source of OSLOM's Margin}
\label{sec:where}

On the directed graphs of the main suite, OSLOM alone outscored the partition baseline (Table~\ref{tab:methods}). If that advantage comes from recovering multiple memberships that a partition cannot represent, two predictions follow: the margin should be absent where no overlap is planted, and it should grow as overlap increases. The suite varies planted overlap independently of the mixing parameter, so both can be tested on it.

\begin{wrapfigure}{R}{0pt}
  \includegraphics[width=\floatcolumn,alt={Line plot of OSLOM's accuracy margin over the partition baseline against the percentage of nodes given planted overlap, with separate lines for graphs below and above a mixing parameter of 0.5 and a horizontal line at zero. The lower-mixing line starts at zero, rises to a peak at 30 percent planted overlap and falls back. The higher-mixing line is negative throughout.}]{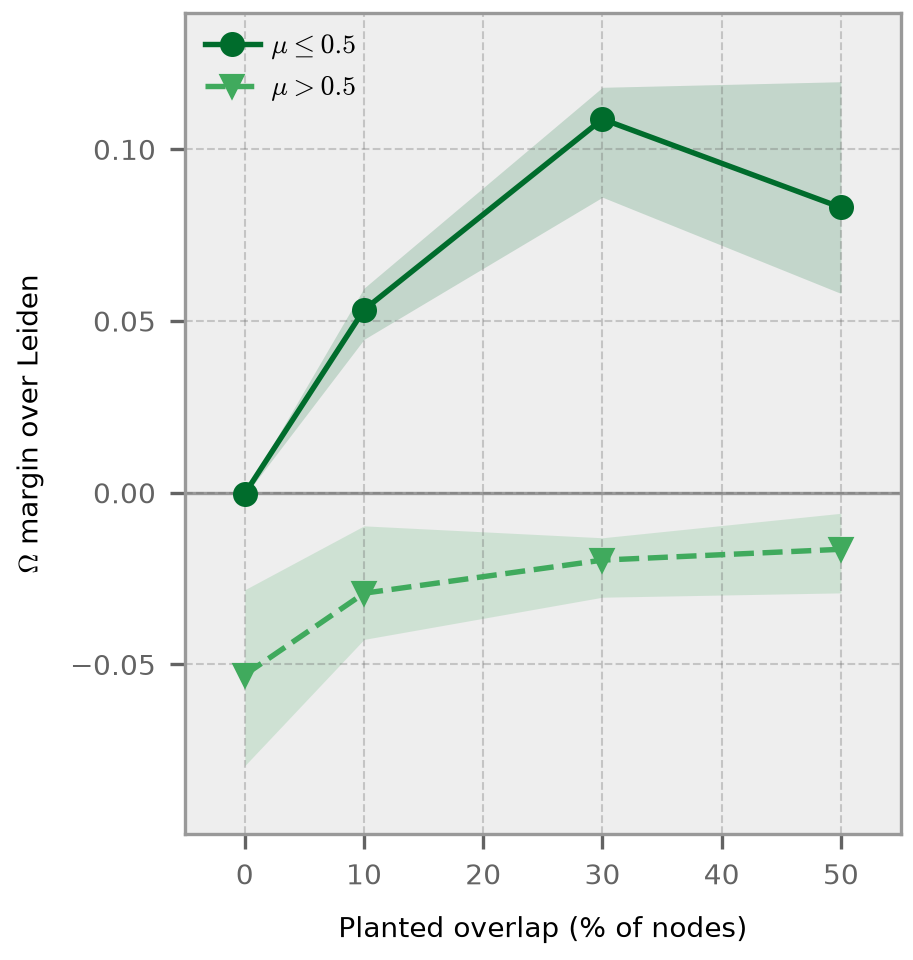}
  \caption{OSLOM's Ω margin over the partition baseline against planted overlap (percent of nodes), under the matched protocol, shown separately for \textit{μ}\tmthick{}≤\tmthick{}0.5 and \textit{μ}\tmthick{}>\tmthick{}0.5. Curves show graph-paired means within each overlap level and mixing regime. Bands span the lowest and highest of the ten realization means. The horizontal line marks zero margin.}
  \label{fig:overlap-margin}
\end{wrapfigure}

Figure~\ref{fig:overlap-margin} reports the margin at each overlap level. On each of the 50 graphs with no planted overlap at \(\mu \le 0.5\), the two methods' scores differed by at most 0.0045, and both of them scored at least 0.9938. A margin this small agrees with the first prediction, although both scores were so close to one that the two methods could hardly have differed. With planted overlap, the margin rose to 0.0533 at ten percent and 0.1088 at 30 percent, then fell to 0.0831 at 50 percent. Under \(\Omega\), the second prediction was therefore met only in part, since the margin grew from ten to 30 percent but not from 30 to 50.

Four overlap levels are too few to establish a monotone trend in either direction, and the downturn from 30 to 50 percent was specific to \(\Omega\). When the same covers were scored at the same setting under \(\text{NMI}_{\max}\) and \(F_1\), the margin continued to rise through 50 percent planted overlap (Section~\ref{sec:generalisation}). Of the three indices, only \(\Omega\) corrects pair agreement for chance. A decomposition of \(\Omega\) located the turn in that correction, which at 50 percent discounted more of the partition baseline's disagreement than of OSLOM's, and not in observed pair agreement, which also rose through 50 percent \ponep[46]{sec:discussion-index}{Section~8.3}.

Two other explanations of the downturn were examined. The first was that the planted cover is less distinct at 50 percent overlap, which the cover's own summaries did not support. The second was that its communities are less cohesive there. They were, which would explain why pair agreement rose more slowly from 30 to 50 percent, but four overlap levels show only that the two changed together, not that one caused the other. The measurements behind both are in the deposited results.

The role of multiple memberships was tested directly by collapsing OSLOM's covers to partitions (Table~\ref{tab:partition-ceiling}). Each node was kept in the community containing most of its edges, the setting was reselected on the collapsed covers under the matched protocol, and the collapsed covers were rescored. On the main suite, the collapsed covers scored below the partition baseline on average at every overlap level, so under \(\Omega\) the entire margin came from the multiple memberships OSLOM recovered. The same held on the suites with caps of three, four, and five memberships.

\begin{table}[tbp]
 \sffamily\footnotesize%
 \setlength{\tabcolsep}{4pt}%
 \begin{tabular*}{\textwidth}{@{\extracolsep{\fill}}lccccccc}
  \toprule
  \scriptsize\textbf{Suite} & \scriptsize\textbf{Overlap} & \scriptsize\textbf{Bound} & \scriptsize\textbf{Leiden Ω} & \scriptsize\textbf{OSLOM Ω} & \scriptsize\textbf{Margin} & \scriptsize\textbf{Collapsed} & \scriptsize\textbf{Above bound} \\
  \midrule
  \multirow{3}{*}{Main} & 10\% & 0.8868 & 0.8720 & 0.9252 & +0.0533 (45/50) & −0.0058 (22/50) & 40/50 \\
   & 30\% & 0.7401 & 0.6871 & 0.7958 & +0.1088 (50/50) & −0.0059 (16/50) & 37/50 \\
   & 50\% & 0.6506 & 0.6049 & 0.6879 & +0.0831 (43/50) & −0.0223 (2/50) & 33/50 \\
  \cmidrule(lr){1-8}
  \multirow{3}{*}{Three-membership} & 10\% & 0.7987 & 0.7748 & 0.8179 & +0.0431 (36/50) & −0.0152 (8/50) & 30/50 \\
   & 30\% & 0.5852 & 0.5453 & 0.5873 & +0.0419 (34/50) & −0.0366 (1/50) & 24/50 \\
   & 50\% & 0.4826 & 0.4884 & 0.4894 & +0.0011 (26/50) & −0.0246 (0/50) & 29/50 \\
  \cmidrule(lr){1-8}
  \multirow{3}{*}{Four-membership} & 10\% & 0.7310 & 0.6906 & 0.7217 & +0.0312 (37/50) & −0.0149 (0/50) & 21/50 \\
   & 30\% & 0.4907 & 0.4427 & 0.4449 & +0.0022 (21/50) & −0.0382 (0/50) & 18/50 \\
   & 50\% & 0.3927 & 0.3939 & 0.3863 & −0.0076 (21/50) & −0.0181 (1/50) & 29/50 \\
  \cmidrule(lr){1-8}
  \multirow{3}{*}{Five-membership} & 10\% & 0.6773 & 0.6296 & 0.6523 & +0.0227 (32/50) & −0.0165 (0/50) & 19/50 \\
   & 30\% & 0.4243 & 0.3897 & 0.3692 & −0.0205 (8/50) & −0.0354 (0/50) & 14/50 \\
   & 50\% & 0.3399 & 0.3611 & 0.3544 & −0.0067 (22/50) & −0.0138 (4/50) & 30/50 \\
  \cmidrule(lr){1-8}
  \multirow{3}{*}{Block-model} & 10\% & 0.9214 & 0.8953 & 0.9494 & +0.0541 (50/50) & +0.0010 (34/50) & 39/50 \\
   & 30\% & 0.7888 & 0.7107 & 0.8415 & +0.1308 (50/50) & +0.0214 (50/50) & 40/50 \\
   & 50\% & 0.6783 & 0.5349 & 0.7304 & +0.1955 (50/50) & +0.0467 (50/50) & 40/50 \\
  \bottomrule
  \end{tabular*}
  \caption{OSLOM against the partition baseline on the graphs with planted overlap at \textit{μ}\tmthick{}≤\tmthick{}0.5, in ten realizations of each planted family, with Ω against the planted cover under the matched protocol. Suites are named as in Table~\ref{tab:corpora}, and \tabterm{Overlap} is the percentage of nodes planted in more than one community. \tabterm{Bound} is the best score of the planted cover collapsed to a partition in four ways, with each overlapping node kept in the community holding most of its edges, in its largest, in its smallest, or in one of 100 uniform choices. It is a lower bound on the best score a partition can reach. \tabterm{Margin} is the mean paired difference between OSLOM and the baseline, with the number of graphs on which it was positive in parentheses. \tabterm{Collapsed} is the same margin for OSLOM's covers with each node kept in the community holding most of its edges and the setting re-selected. The last column counts the graphs on which OSLOM scored above the bound.}
  \label{tab:partition-ceiling}  % chktex 24
\end{table}

This conclusion applies only under \(\Omega\) and only to the LFR suites. After collapse, margins under \(\text{NMI}_{\max}\) remained 0.0205 at 30 percent overlap and 0.0296 at 50 percent. Under \(F_1\), the margins were 0.0003 and 0.0052, respectively. Under the block model, the collapsed covers' average scores remained above the baseline at every overlap level, by only 0.0010 at ten percent and by more at 30 and 50 percent, so multiple memberships were not the sole source of OSLOM's advantage on that generator.

Table~\ref{tab:partition-ceiling} also bounds what a partition can score. On the LFR suites, the planted cover was collapsed to one membership per node by the best of several rules, and its score is a lower bound on the best that any partition can reach on that graph. With two memberships, the collapsed planted cover scored 0.8868 at ten percent overlap and 0.6506 at 50 percent. Its score fell as the membership cap increased, reaching 0.3399 at 50 percent with five memberships. On 110 of the 150 graphs of the main suite, OSLOM scored above the bound, that is, above the collapsed planted cover itself. At 50 percent overlap, the baseline exceeded this bound with caps of three or more memberships, which shows that the bound was not always tight.

\begin{table}[tbp]
 \sffamily\footnotesize%
 \begin{tabular*}{\textwidth}{@{\extracolsep{\fill}}@{}cclccc}
  \toprule
   &  & \scriptsize\textbf{Method} & \scriptsize\textbf{all (\textit{n}\tmthick{}=\tmthick{}360)} & \scriptsize\textbf{\textit{μ}\tmthick{}≤\tmthick{}0.5 (\textit{n}\tmthick{}=\tmthick{}200)} & \scriptsize\textbf{\textit{μ}\tmthick{}≤\tmthick{}0.5, ov. (\textit{n}\tmthick{}=\tmthick{}150)} \\
  \midrule
   & \multirow{8}{*}{\rotatebox[origin=c]{90}{Block-model}} & OSLOM & 0.5969 & 0.8762 & 0.8404 \\
   &  & Leiden (baseline) & 0.5277 & 0.7832 & 0.7136 \\
   &  & CoDA & 0.3743 & 0.6158 & 0.5817 \\
   &  & ego-splitting & 0.3715 & 0.5847 & 0.5638 \\
   &  & SLPA & 0.4043 & 0.6071 & 0.5351 \\
   &  & LinkCommunities & 0.2697 & 0.4328 & 0.3003 \\
   &  & CPMd & 0.2385 & 0.3881 & 0.2667 \\
   &  & CD-DAWN & 0.0744 & 0.1279 & 0.0832 \\
  \cmidrule(lr){1-6}
   & \multirow{8}{*}{\rotatebox[origin=c]{90}{Three-membership}} & OSLOM & 0.5043 & 0.7236 & 0.6315 \\
   &  & Leiden (baseline) & 0.5043 & 0.7021 & 0.6028 \\
   &  & CoDA & 0.3880 & 0.6353 & 0.5636 \\
   &  & ego-splitting & 0.3858 & 0.5805 & 0.5440 \\
   &  & SLPA & 0.4310 & 0.6116 & 0.5189 \\
   &  & CPMd & 0.2800 & 0.4615 & 0.3657 \\
   &  & LinkCommunities & 0.2877 & 0.4663 & 0.3492 \\
   &  & CD-DAWN & 0.2458 & 0.4294 & 0.3280 \\
  \cmidrule(lr){1-6}
   & \multirow{8}{*}{\rotatebox[origin=c]{90}{Four-membership}} & OSLOM & 0.4495 & 0.6382 & 0.5177 \\
   &  & Leiden (baseline) & 0.4570 & 0.6318 & 0.5091 \\
   &  & ego-splitting & 0.3531 & 0.5288 & 0.4750 \\
   &  & CoDA & 0.3471 & 0.5659 & 0.4711 \\
   &  & SLPA & 0.3902 & 0.5512 & 0.4385 \\
   &  & CPMd & 0.2671 & 0.4375 & 0.3336 \\
   &  & LinkCommunities & 0.2722 & 0.4411 & 0.3155 \\
   &  & CD-DAWN & 0.2035 & 0.3539 & 0.2274 \\
  \cmidrule(lr){1-6}
   & \multirow{8}{*}{\rotatebox[origin=c]{90}{Five-membership}} & Leiden (baseline) & 0.4327 & 0.5951 & 0.4601 \\
   &  & OSLOM & 0.4212 & 0.5939 & 0.4586 \\
   &  & ego-splitting & 0.3302 & 0.4924 & 0.4266 \\
   &  & CoDA & 0.3232 & 0.5247 & 0.4162 \\
   &  & SLPA & 0.3659 & 0.5161 & 0.3915 \\
   &  & CPMd & 0.2554 & 0.4154 & 0.3042 \\
   &  & LinkCommunities & 0.2626 & 0.4237 & 0.2924 \\
   &  & CD-DAWN & 0.1719 & 0.2971 & 0.1516 \\
  \bottomrule
  \end{tabular*}
  \caption{Mean accuracy against the planted cover (Ω) on the robustness suites of Section~\ref{sec:generalisation}, on the subsets of Table~\ref{tab:methods} and under its matched protocol. The block-model suite replaces the generator with the directed block model, and the other three raise the main suite to three, four, and five memberships per overlapping node. Every suite is built on the grid of the main suite, and each of its 36 graphs is drawn in ten realizations, each scored as a graph of its own. The heading \tabterm{ov.} marks the graphs with planted overlap. Suites are named as in Table~\ref{tab:corpora}. Within each suite the methods, the partition baseline amongst them, are ordered by the last column.}
  \label{tab:methods-controls}  % chktex 24
\end{table}

\subsection{A Second Generator and Higher Membership Caps}
\label{sec:generalisation}

\begin{table}[b!]
 \sffamily\footnotesize%
 \begin{tabular*}{\textwidth}{@{\extracolsep{\fill}}lcccccc}
  \toprule
   &  &  &  &  & \multicolumn{2}{c}{\scriptsize\textbf{Ω positive}} \\
  \cmidrule(lr){6-7}
  \scriptsize\textbf{Suite} & \scriptsize\textbf{Overlap} & \scriptsize\textbf{Ω} & \scriptsize\textbf{\textup{NMI}\tmsubx{\textup{max}}} & \scriptsize\textbf{F\tmsub{1}} & \scriptsize\textbf{Realizations} & \scriptsize\textbf{Mixing values} \\
  \midrule
  \multirow{3}{*}{Main} & 10\% & +0.0533 (45/50) & +0.0513 (43/50) & +0.0147 (41/50) & 10/10 & 5/5 \\
   & 30\% & +0.1088 (50/50) & +0.1433 (49/50) & +0.0567 (49/50) & 10/10 & 5/5 \\
   & 50\% & +0.0831 (43/50) & +0.2092 (48/50) & +0.1042 (48/50) & 10/10 & 4/5 \\
  \cmidrule(lr){1-7}
  \multirow{3}{*}{Three-membership} & 10\% & +0.0431 (36/50) & +0.0400 (33/50) & +0.0133 (33/50) & 10/10 & 4/5 \\
   & 30\% & +0.0419 (34/50) & +0.1626 (49/50) & +0.0798 (47/50) & 10/10 & 3/5 \\
   & 50\% & +0.0011 (26/50) & +0.0661 (40/50) & +0.0387 (30/50) & 7/10 & 3/5 \\
  \cmidrule(lr){1-7}
  \multirow{3}{*}{Four-membership} & 10\% & +0.0312 (37/50) & +0.0308 (35/50) & +0.0107 (33/50) & 10/10 & 4/5 \\
   & 30\% & +0.0022 (21/50) & +0.1500 (49/50) & +0.0831 (47/50) & 4/10 & 2/5 \\
   & 50\% & −0.0076 (21/50) & +0.0097 (36/50) & −0.0036 (23/50) & 1/10 & 2/5 \\
  \cmidrule(lr){1-7}
  \multirow{3}{*}{Five-membership} & 10\% & +0.0227 (32/50) & +0.0241 (31/50) & +0.0091 (29/50) & 10/10 & 3/5 \\
   & 30\% & −0.0205 (8/50) & +0.0848 (49/50) & +0.0476 (47/50) & 0/10 & 1/5 \\
   & 50\% & −0.0067 (22/50) & +0.0032 (33/50) & −0.0076 (15/50) & 1/10 & 3/5 \\
  \bottomrule
  \end{tabular*}
  \caption{OSLOM's margin over the partition baseline as the number of communities each overlapping node belongs to rises from two to five, on the graphs with planted overlap at \textit{μ}\tmthick{}≤\tmthick{}0.5, paired graph by graph over ten realizations of each, every method at five seeds under the matched protocol. Suites are named as in Table~\ref{tab:corpora}, and \tabterm{Overlap} is the percentage of nodes planted in more than one community. Parentheses give the graphs on which the margin was positive. The two columns under \tabterm{Ω positive} count the realizations whose Ω margin, averaged over the row's five mixing parameters, was positive, and the mixing parameters whose Ω margin, averaged over the ten realizations, was positive. \textup{NMI}\tmsubx{\textup{max}} and F\tmsub{1} are read at the setting Ω selects, and their margins may be read for sign but not compared in size with Ω's.}
  \label{tab:multiplicity}  % chktex 24
\end{table}

The main comparison was made on one generator at one membership cap, LFR with two memberships per overlapping node. Two kinds of \emph{robustness suite} were used to test whether OSLOM's margin depends on either condition (Section~\ref{sec:families}). The first kept the grid and replaced the LFR generator with the block model, which differs from LFR in four respects \ponep[12]{sec:data}{Section~3.4}. The second kept LFR and raised the membership cap from two to three, four, and five. The collapse test of Section~\ref{sec:where} has already drawn on both. Each kind is reported first over the subsets of Table~\ref{tab:methods}, under the matched protocol and under the three other protocols, namely held-out selection, the defaults, and the median setting \ponep[34]{tab:selection-protocol}{Table~15}, and then by overlap level.

Under the block model, OSLOM was again the only overlapping method to score above the partition baseline, and it did so on every subset (Table~\ref{tab:methods-controls}, which repeats Table~\ref{tab:methods} for every method on the robustness suites). Its whole-suite margin was 0.0692 and significant, as on LFR. On the 150 graphs of the overlap subset, its margin was 0.1268, with a 95 percent bootstrap interval of 0.1242 to 0.1296, and OSLOM scored higher on all 150. None of the three other protocols changed the conclusion. On the same 150 graphs, OSLOM's margin under them ranged from 0.1191 to 0.2213, and it scored higher on at least 149 under each protocol. The other six overlapping methods remained significantly below the partition baseline on every subset under all three protocols.

On this generator, the margin widened from one overlap level to the next (Table~\ref{tab:partition-ceiling}), reaching 0.1955 at 50 percent planted overlap and remaining positive on all 50 graphs. Part of this widening came from the partition baseline, which at 50 percent overlap reached 79 percent of the collapsed planted cover's score, compared with 93 percent on the main suite. OSLOM's collapsed covers nevertheless outscored the baseline on all 50 graphs (Section~\ref{sec:where}).

The higher membership caps produced a different result. Under them, no overlapping method scored significantly above the partition baseline on the suite as a whole. On the overlap subset, OSLOM's margin fell with each added membership: 0.0817 with two, 0.0287 with three, 0.0086 with four, and −0.0015 with five. Under the Wilcoxon test, the margin at three memberships and the shortfall at five were significant, while the difference at four was not (\(p = 0.14\)). The bootstrap intervals on the mean, which hold the parameter sets fixed, agreed at three and five, the one at five ending just below zero, but at four the interval, 0.0069 to 0.0102, excluded zero. There OSLOM was ahead on 79 of the 150 graphs and behind on 71, and its wins were larger, by up to 0.114 against losses of at most 0.045. The mean, which weighs the size of each difference, was therefore positive, while the signed-rank test, which uses only their signs and ranks, did not separate the differences from zero.

Under the three other protocols, the margin on this subset again fell with each added membership, although the protocols changed its size. With four memberships, only the median setting kept the margin significantly above zero, at 0.0156, while held-out selection placed it significantly below, at −0.0068. With five memberships, the margin was significantly negative under held-out selection and at the defaults, as under the matched protocol, and positive but not significant at the median setting, at 0.0010. On these graphs, the median setting lowered the partition baseline's score by 0.0590 relative to the matched protocol, and OSLOM's by 0.0564. The baseline's accuracy depended more strongly on its resolution than OSLOM's did on its settings \ponep[37]{sec:comparison-results}{Section~6.2}.

\begin{figure}[b!]
  \centering
  \includegraphics[width=\textwidth,alt={Two line plots. On the left, OSLOM's margin over the partition baseline against planted overlap, one line per membership cap from two to five, with a horizontal line at zero. With two memberships the margin peaks at 30 percent overlap, and with each added membership it falls, below zero at 50 percent with four memberships and at 30 and 50 percent with five. On the right, the mean number of communities OSLOM assigned per node against the membership cap. For nodes planted in that many communities the mean falls steadily towards one, and for nodes planted in one community it stays just above one.}]{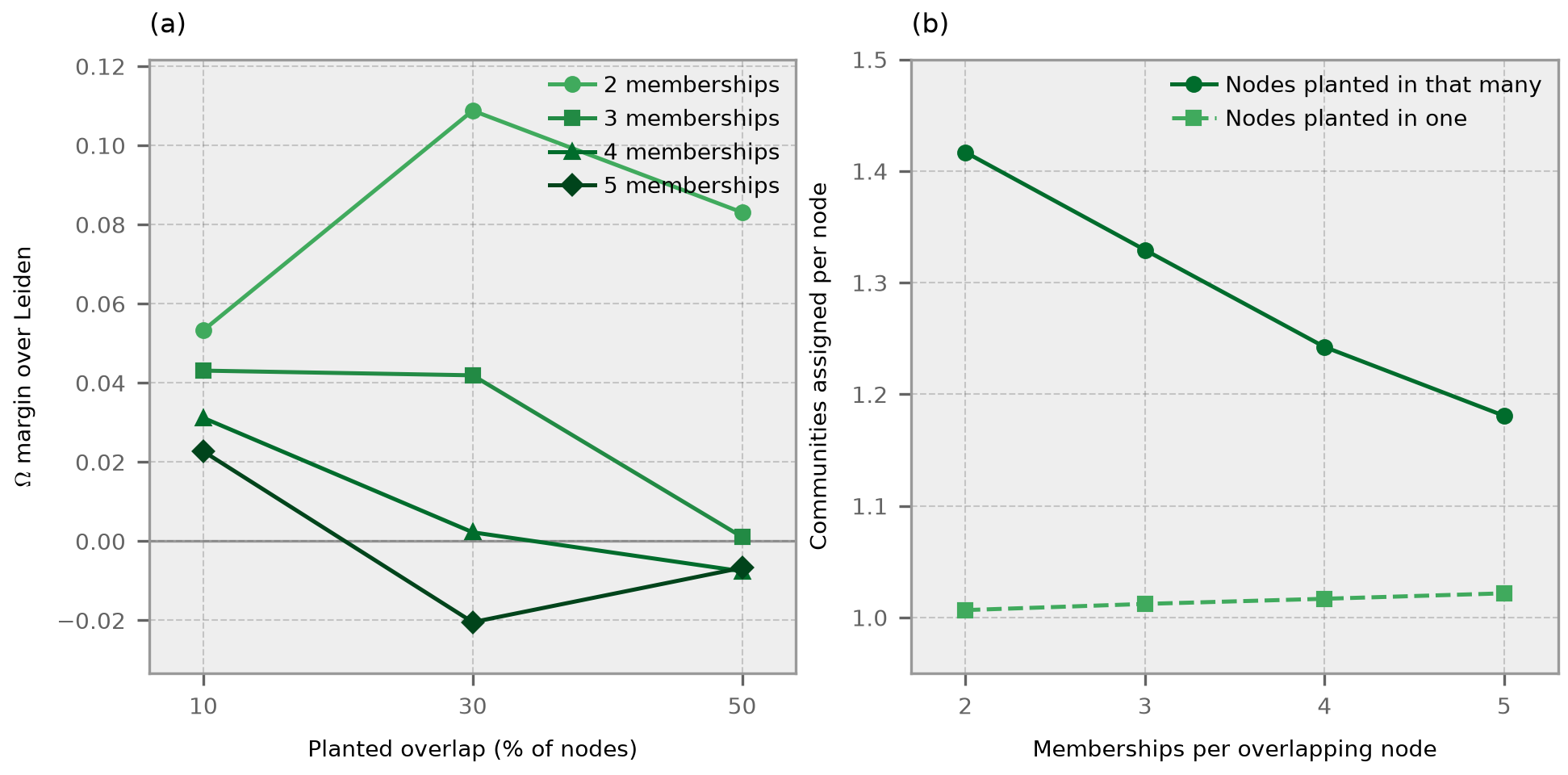}
  \caption{OSLOM against the partition baseline as the membership cap rises, on the LFR graphs with planted overlap at \(\mu \le 0.5\), under the matched protocol over ten realizations. (a)~The \(\Omega\) margin by planted overlap (percent of nodes), one line per cap, as in Table~\ref{tab:multiplicity}, with the horizontal line marking zero margin. (b)~The mean number of communities OSLOM assigned to a node planted in as many communities as the cap, and to a node planted in one, at the selected setting, over all graphs at \(\mu \le 0.5\).}
  \label{fig:recovery-by-cap}
\end{figure}

Table~\ref{tab:multiplicity} and Figure~\ref{fig:recovery-by-cap} show the decline by overlap level. With three memberships, the margin fell to 0.0011 at 50 percent overlap, with a per-graph standard deviation of 0.0316 and a minimum of −0.0600. On the same covers at the same setting, \(\text{NMI}_{\max}\) and \(F_1\) gave margins of 0.0661 and 0.0387. These margins were positive on 40 and 30 of the 50 graphs, respectively, compared with 26 for \(\Omega\). At this cap all three margins were therefore positive, that of \(\Omega\) only barely.

With four memberships, the margin was negative at 50 percent planted overlap and within 0.01 of zero at 30 percent. With five, OSLOM scored below the partition baseline at both levels, in all ten realizations at 30 percent and all but one at 50 percent. Its margin at 30 percent was −0.0205. The margin at ten percent overlap remained positive but fell with each added membership, from 0.0533 with two to 0.0227 with five. At 50 percent overlap, \(F_1\) also placed OSLOM below the baseline with four or five memberships, while \(\text{NMI}_{\max}\) put its margin within 0.01 of zero. With five memberships, both indices still gave a positive margin at 30 percent, where \(\Omega\) gave a negative one, so there the indices disagreed in sign \ponep[46]{sec:discussion-index}{Section~8.3}. Under \(F_1\), the other six methods scored below the baseline on every subset at every cap, as under \(\Omega\). Under \(\text{NMI}_{\max}\), ego-splitting's mean score on the overlap subset exceeded the baseline's by 0.0052, 0.0438, and 0.0476 with three, four, and five memberships, and CoDA's by 0.0125 and 0.0169 with four and five, although none of the five differences was significant after correction (\(p \ge 0.16\)).

The increase in realized mixing that accompanied higher caps did not explain this decline. At a requested \(\mu = 0.5\), mean realized mixing rose from 0.538 with two memberships to 0.565 with five. At \(\mu = 0.1\), where the drift was smallest, the margin at 30 percent overlap fell from 0.1781 with two memberships to 0.0054 with five.

The robustness suites did not change which of the seven overlapping methods led. OSLOM was the most accurate of them on each of those suites and on every subset, while the other six scored significantly below the partition baseline throughout. The two kinds tested different conditions, so their results do not conflict. Under \(\Omega\), the advantage was robust to the choice of generator but fragile as the membership cap rose, and a comparison on a single benchmark family cannot tell these two properties apart. The advantage thus proved fragile under the condition that is tested less often. An evaluation is normally asked to show that a result generalizes across generators, and the margin did persist under the alternative generator. The membership cap, by contrast, is fixed in some benchmark comparisons \autocite[15]{xieOverlappingCommunityDetection2013}, yet raising it weakened the margin at three memberships and removed it at four and five. Section~\ref{sec:limits-comp} therefore treats the cap as a limitation of the evidence.

This result also qualifies the mechanism proposed in Section~\ref{sec:where}, which attributed the margin to recovering multiple memberships that a partition cannot represent. If this mechanism were sufficient, raising the number of memberships per node should widen the margin. Instead, the margin closed.

\subsection{Recovery of Planted Overlap}
\label{sec:recovery}

OSLOM's assignments show why the margin closed as the cap rose (Figure~\ref{fig:recovery-by-cap}b). Each node has two counts: the number of communities in which it was planted, and the number to which OSLOM assigned it. The means below are of the assigned count, taken over the nodes with a given planted count on the graphs at \(\mu \le 0.5\), where communities were detectable. With two planted memberships, OSLOM assigned an average of 1.42 communities, and with three, 1.33. For nodes planted in four and five communities, the averages fell to 1.24 and 1.18, respectively. Nodes planted in five communities therefore received fewer assignments, on average, than those planted in two. Yet under every cap, nodes planted in one community were assigned to almost exactly one, 1.01 to 1.02 communities on average, so the decline was confined to the overlapping nodes.\footnote{These means pool 45,000 overlapping nodes and 155,000 single-membership nodes in each suite, across ten realizations per graph. OSLOM's assigned counts are averaged over its five seeds at the setting selected by the matched protocol. The partition baseline assigns every node to exactly one community by construction, which makes it the reference point for comparison.} Beyond \(\mu = 0.5\), the counts no longer followed the planted cover. At \(\mu \ge 0.75\), where all eight methods scored near zero, single-membership nodes received 1.45 to 1.64 communities on average, more than the overlapping nodes under the same cap.

The counts show how many communities OSLOM assigned, not whether they were the planted ones, since a node placed in two wrong communities also counts two. Recovery was therefore also measured against the planted cover, for the overlapping nodes and for their memberships. Let \(O\) and \(O'\) be the sets of nodes that the detected cover \(\mathcal{K}\) and the planted cover \(\mathcal{K}'\), respectively, place in more than one community. Node precision is the fraction of \(O\) that lies in \(O'\), \(|O \cap O'|/|O|\), and node recall is the fraction of \(O'\) that lies in \(O\), \(|O \cap O'|/|O'|\). Each planted community \(C'\) is matched to the detected community \(\beta(C')\) that shares the most members with it, and each detected community \(C\) is matched in the same way to a planted community \(\beta'(C)\). Ties are broken by a fixed order of the community labels, and a community that shares no member with the other cover has an empty match. Membership precision and recall then count the memberships of the overlapping nodes that the matching confirms,

\vspace{-5pt}
\begin{align}
  \text{membership precision} &= \frac{\bigl|\{(v, C) \in \mathcal{M} : v \in \beta'(C)\}\bigr|}{|\mathcal{M}|}, \label{eq:membership-precision}\\[1em]
  \text{membership recall} &= \frac{\bigl|\{(v, C') \in \mathcal{M}' : v \in \beta(C')\}\bigr|}{|\mathcal{M}'|}, \label{eq:membership-recall}
\end{align}
\vspace{1pt}

\noindent where \(\mathcal{M} = \{(v, C) : v \in O,\, C \in m_v\}\) and \(\mathcal{M}' = \{(v, C') : v \in O',\, C' \in m'_v\}\) are the memberships of the nodes in \(O\) and \(O'\), with \(m_v\) and \(m'_v\) as defined in Section~\ref{sec:indices}. A precision is undefined for a cover that places no node in more than one community, as every partition does, and such a cover is left out of its means. Because each planted community is matched separately, a detected community that merges two planted communities is the best match of both, so a partition can recover both memberships of the nodes they share. Each quantity is averaged over a method's seeds at the setting selected by the matched protocol, and then over graphs.

On the two-membership suite at \(\mu \le 0.5\), OSLOM placed 5.7, 14.2, and 19.4 percent of nodes in more than one community, against planted levels of ten, 30, and 50 percent. Its node precision exceeded 0.92 at every overlap level, but its node recall was only 0.54, 0.45, and 0.37 at the three levels. The other six overlapping methods were far less selective (Table~\ref{tab:recovery-methods}, which pools the three overlap levels). At ten percent planted overlap, the node precision of each was below 0.40, and where no overlap was planted, ego-splitting, LinkCommunities, and CoDA still placed 30, 57, and 12 percent of nodes in more than one community.

\begin{table}[b!]
 \sffamily\footnotesize%
 \begin{tabular*}{\textwidth}{@{\extracolsep{\fill}}lccccc}
  \toprule
   &  & \multicolumn{2}{c}{\scriptsize\textbf{Overlapping nodes}} & \multicolumn{2}{c}{\scriptsize\textbf{Their memberships}} \\
  \cmidrule(lr){3-4}\cmidrule(lr){5-6}
  \scriptsize\textbf{Method} & \scriptsize\textbf{Detected overlap} & \scriptsize\textbf{Precision} & \scriptsize\textbf{Recall} & \scriptsize\textbf{Precision} & \scriptsize\textbf{Recall} \\
  \midrule
  OSLOM & 13.1\% & 0.94 & 0.45 & 0.94 & 0.72 \\
  SLPA & 13.2\% & 0.44 & 0.21 & 0.69 & 0.59 \\
  ego-splitting & 44.2\% & 0.45 & 0.68 & 0.58 & 0.72 \\
  CD-DAWN & 5.8\% & 0.48 & 0.09 & 0.48 & 0.38 \\
  CPMd & 12.2\% & 0.56 & 0.24 & 0.84 & 0.42 \\
  LinkCommunities & 60.5\% & 0.25 & 0.51 & 0.82 & 0.27 \\
  CoDA & 24.7\% & 0.60 & 0.56 & 0.72 & 0.68 \\
  Leiden (baseline) & 0.0\% & --- & 0.00 & --- & 0.60 \\
  \bottomrule
  \end{tabular*}
  \caption{Recovery of planted overlap by each method on the 150 graphs of the main suite with planted overlap at \textit{μ}\tmthick{}≤\tmthick{}0.5, at the setting the matched protocol selects, as means over graphs. \tabterm{Detected overlap} is the percentage of nodes placed in more than one community, against planted levels of ten, 30, and 50 percent. \tabterm{Precision} and \tabterm{Recall} are those of the overlapping nodes and of their memberships (Section~\ref{sec:recovery}; Equations~\eqref{eq:membership-precision} and~\eqref{eq:membership-recall}). A precision is averaged over the graphs on which the cover placed a node in more than one community, and a dash marks a quantity that is undefined for a partition.}
  \label{tab:recovery-methods}  % chktex 24
\end{table}

Pooled over the three overlap levels, OSLOM placed 13 percent of nodes in more than one community, where an average of 30 percent were planted, and its node precision was 0.94, so nearly all of the nodes it reported as overlapping were planted as such. For the other six methods, that precision lay between 0.25 and 0.60. SLPA and CPMd reported about as much overlap as OSLOM, at 13 and 12 percent of nodes, and CD-DAWN reported six percent, but at precisions of 0.44, 0.56, and 0.48. Ego-splitting, LinkCommunities, and CoDA reported more, at 44, 60, and 25 percent of nodes, and each recovered more of the planted overlapping nodes than OSLOM did, with recalls of 0.68, 0.51, and 0.56 against 0.45, but at precisions of 0.45, 0.25, and 0.60.

On the 150 graphs of the suite's overlap subset, OSLOM's membership recall was 0.72, against 0.60 for the partition baseline. The baseline, which adds no membership, thus recovered more of the overlapping nodes' memberships than four of the seven overlapping methods did. With three memberships, the two methods were nearly level, at 0.53 and 0.52, and with four and five the baseline's recall was the higher, at 0.43 against 0.41 and 0.42 against 0.40. OSLOM's membership precision also fell as the cap rose, from 0.94 with two memberships to 0.69 with five. Under the block model, its membership recall was 0.77 against the baseline's 0.49, and it was higher on all 150 graphs.

The margin therefore closed because recovery weakened as more memberships were planted per node, not because the advantage shifted elsewhere. Although recovery was weak, it was not absent. With two memberships per overlapping node, partial recovery of the second accounted for the whole of OSLOM's advantage (Section~\ref{sec:where}). With three memberships, each membership beyond the first was added at a rate of 16.5 percent, against 41.7 percent of the second when only two were planted, so the rate fell to about two-fifths of what it had been. With four and five memberships, the rate roughly halved at each step, to 8.1 and 4.5 percent. A margin grounded in multiple membership cannot widen when most memberships beyond the first are not recovered.

\subsection{Sparser Graphs}
\label{sec:comparison-sparse}

Every comparison above was made at one density, with 13 to 14 arcs per node in the median graph of each suite, and some of the real graphs of Section~\ref{sec:transfer} are far sparser (Section~\ref{sec:wikitopcats}). The main suite was therefore built again with a requested mean degree of five instead of 15, over the same grid and in ten realizations (Section~\ref{sec:families}). Its graphs had 4.1 to 5.1 arcs per node, against 12.2 to 14.9 on the main suite. Every method and both controls were run on this \emph{sparse suite} over the grids of Table~\ref{tab:grids} and scored under the same protocol (Table~\ref{tab:methods-sparse}).

\begin{table}[b!]
 \sffamily\footnotesize%
 \begin{tabular*}{\textwidth}{@{\extracolsep{\fill}}lccc}
  \toprule
   &  & \multicolumn{2}{c}{\scriptsize\textbf{\textit{μ}\tmthick{}≤\tmthick{}0.5}} \\
  \cmidrule(lr){3-4}
  \scriptsize\textbf{Method} & \scriptsize\textbf{all (\textit{n}\tmthick{}=\tmthick{}360)} & \scriptsize\textbf{all (\textit{n}\tmthick{}=\tmthick{}200)} & \scriptsize\textbf{ov. (\textit{n}\tmthick{}=\tmthick{}150)} \\
  \midrule
  Leiden (baseline) & 0.3623 & 0.6207 & 0.5238 \\
  OSLOM & 0.3222 & 0.5570 & 0.4795 \\
  DC-SBM (control) & 0.2720 & 0.4899 & 0.4094 \\
  SLPA & 0.2812 & 0.4844 & 0.4028 \\
  LinkCommunities & 0.2346 & 0.3970 & 0.3338 \\
  ego-splitting & 0.2057 & 0.3543 & 0.3050 \\
  Infomap (control) & 0.2013 & 0.3516 & 0.3033 \\
  CPMd & 0.1657 & 0.2852 & 0.2349 \\
  CoDA & 0.1559 & 0.2779 & 0.2299 \\
  CD-DAWN & 0.0817 & 0.1431 & 0.1125 \\
  \bottomrule
  \end{tabular*}
  \caption{Mean accuracy against the planted cover (Ω) on the sparse suite, whose graphs have 4.1 to 5.1 arcs per node. The protocol, the columns, the realizations, and the order of the methods are those of Table~\ref{tab:methods}.}
  \label{tab:methods-sparse}  % chktex 24
\end{table}

On the sparse suite, the partition baseline scored highest on every subset. All seven overlapping methods scored significantly below it on each, under the matched protocol and under held-out selection, the defaults, and the median setting. OSLOM remained the most accurate of the seven, but its margin was negative, at −0.0400 over the suite and −0.0444 on the overlap subset, with a 95 percent bootstrap interval of −0.0473 to −0.0416. It scored higher than the baseline on 48 of the 150 graphs of that subset and at five of the 15 parameter sets. Under the three other protocols, its margin there ranged from −0.0578 to −0.0470. The baseline also led all seven methods under \(\text{NMI}_{\max}\) and \(F_1\), over the suite and on the overlap subset.

The baseline overtook OSLOM at a lower mixing parameter than on the main suite, where OSLOM led up to \(\mu = 0.4\) (Section~\ref{sec:comparison-results}). On the sparse suite, OSLOM scored higher at \(\mu = 0.1\), by 0.0329 and on all 30 graphs that were not tied. At \(\mu = 0.2\), its lead was 0.0033, and it scored higher on 18 of the 32 graphs that were not tied. From \(\mu = 0.3\) to \(0.6\), the baseline scored higher on every graph, by 0.0863 to 0.1420 up to \(\mu = 0.5\). The graphs are labelled by the requested mixing parameter, and the realized value departed further from it on the sparse suite than on the main one. That departure does not account for the shift. The sparse graphs at a requested \(\mu\) of 0.3 had realized values of 0.34 to 0.41, below the 0.43 to 0.46 of the main suite's graphs at \(\mu = 0.4\), on which OSLOM led.

The deficit was not confined to the graphs with planted overlap. At \(\mu \le 0.5\), it was largest where none was planted, with a margin of −0.1216 and OSLOM ahead on none of the 50 graphs. As on the main suite, the margin rose with the overlap level, to −0.0709 at ten percent and −0.0301 at 30 percent, with −0.0322 at 50 percent, but it remained negative at every level.

The other overlapping methods also changed places. On the overlap subset, LinkCommunities came third of the seven, behind OSLOM and SLPA, having been last on the main suite, and CoDA fell from second to sixth. LinkCommunities was still 0.1900 below the baseline there. Both controls were significantly below Leiden on every subset, the DC-SBM by 0.1144 on the overlap subset and Infomap by 0.2205. On that subset, OSLOM scored significantly above both controls, and SLPA above Infomap. The leads of LinkCommunities and ego-splitting over Infomap, 0.0305 and 0.0017, were not significant (\(p = 0.06\) and \(0.70\)), and no other overlapping method led the DC-SBM.

OSLOM's deficit could have come from the grids, which were set on the main suite and at this density limited some methods more often (Section~\ref{sec:settings}). CD-DAWN's best setting lay at an edge of its grid, with the last step adding more than 0.01, on 103 of the 360 graphs, so its scores are lower bounds, as on the main suite. The same held for OSLOM on 18 graphs, all at the top of its coverage and by at most 0.0260, for Infomap on 16, at the top of its Markov time, and for SLPA on six. The grids nevertheless do not account for the deficit. On the 111 graphs of the overlap subset on which neither OSLOM nor the baseline selected a setting at any edge of its grid, OSLOM's margin was −0.0342.

\subsection{Other Partitioning Methods}
\label{sec:infomap}

The partition baseline in every comparison so far was Leiden. To test whether the results depend on that choice, the two controls of Section~\ref{sec:roster}, Infomap and the DC-SBM, were run on every planted suite, at every size, under the matched protocol and over the grids of Table~\ref{tab:grids}. Infomap's selected Markov time lay at the top of its grid on six of the 1,800 graphs of the five 1,000-node suites at the main suite's density, all at \(\mu \le 0.2\), where it already returned close to the planted number of communities. It lay at the bottom on one, at \(\mu = 0.8\), where no setting scored above 0.0001, and at neither end of the grid on any other graph. The default reading of the DC-SBM, the form with the shorter description length, was the nested one on 1,253 of those 1,800 graphs, on 169 of the 180 at 10,000 nodes, and on all 72 at 50,000 nodes.

Infomap scored significantly below Leiden on every subset of Table~\ref{tab:methods}, under both generators, at every membership cap, and at all three sizes. On the main suite, it scored 0.4107 over all graphs against Leiden's 0.5714, and 0.6203 against 0.7213 on the overlap subset. Infomap and Leiden were within 0.005 of each other on average at \(\mu = 0.1\) and \(0.2\), but from \(\mu = 0.3\) to \(0.6\) Infomap fell further behind at each step. At \(\mu = 0.6\), it returned a median of 4.6 times the planted number of communities and scored 0.1048 against Leiden's 0.7216.

\begin{table}[b!]
 \sffamily\footnotesize%
 \begin{tabular*}{\textwidth}{@{\extracolsep{\fill}}lcccccc}
  \toprule
   & \multicolumn{2}{c}{\scriptsize\textbf{Matched}} & \multicolumn{4}{c}{\scriptsize\textbf{Undirected minus directed}} \\
  \cmidrule(lr){2-3}\cmidrule(lr){4-7}
  \scriptsize\textbf{Method} & \scriptsize\textbf{Directed} & \scriptsize\textbf{Undirected} & \scriptsize\textbf{Matched} & \scriptsize\textbf{Held out} & \scriptsize\textbf{Default} & \scriptsize\textbf{Median} \\
  \midrule
  OSLOM & 0.8030 & 0.8298 & +0.0268 & +0.0290 & +0.0286 & +0.0107 \\
  SLPA & 0.6234 & 0.7143 & +0.0909 & +0.0878 & +0.1090 & +0.1073 \\
  ego-splitting & 0.6035 & 0.6025 & −0.0010 & −0.0016 & −0.0076 & −0.0005 \\
  CD-DAWN & 0.4126 & 0.5226 & +0.1100 & +0.0918 & +0.0182 & +0.0153 \\
  CPMd & 0.4516 & 0.4739 & +0.0223 & +0.0504 & +0.0250 & +0.0013 \\
  LinkCommunities & 0.3925 & 0.3900 & −0.0025 & −0.0018 & +0.0018 & −0.0117 \\
  CoDA & 0.6844 & 0.4056 & −0.2788 & −0.2946 & +0.0309 & −0.1750 \\
  Leiden (baseline) & 0.7213 & 0.7194 & −0.0019 & −0.0053 & −0.0109 & −0.0060 \\
  \bottomrule
  \end{tabular*}
  \caption{Mean accuracy against the planted cover (Ω) of each method on the directed graphs of the main suite and on their undirected projection, in which an edge joins two nodes wherever an arc runs between them, over the 150 graphs with planted overlap at \textit{μ}\tmthick{}≤\tmthick{}0.5. The first two columns are under the matched protocol of Table~\ref{tab:methods}. The last four give the mean difference, paired on the graph, under the matched protocol and the three protocols of Section~\ref{sec:protocol} that use no reference cover on the scored graph: held out, the method's default, and the median over settings. SLPA's grid on the projection omits its direction-aware weighting.}
  \label{tab:projection}  % chktex 24
\end{table}

The DC-SBM also scored significantly below Leiden in every one of those comparisons. On the main suite, it scored 0.4579 over all graphs and 0.6296 on the overlap subset. At low mixing, its shortfall lay on the graphs with planted overlap. On the graphs without planted overlap, the form that the matched protocol selected on each graph returned the planted number of communities to within two percent at every \(\mu \le 0.4\), and its mean score was within 0.002 of Leiden's at each of those mixing levels. On the graphs with planted overlap at \(\mu \le 0.2\), where the protocol selected the flat form on 54 of the 60 graphs, it returned a median of 1.38 times the planted number of communities. On average, 61 percent of the overlapping nodes there lay in blocks made up of overlapping nodes alone, against nine percent at \(\mu = 0.4\). A block model places together the nodes that connect to the rest of the graph in the same way. A node planted in two communities connects to both, unlike the single-membership nodes of either, so the model gave such nodes blocks of their own.

More of the overlapping methods led the controls than led Leiden. On the overlap subset, OSLOM and CoDA scored significantly above Infomap on all five 1,000-node suites at the main suite's density, ego-splitting on four, and SLPA on three, so between two and four of the seven overlapping methods led Infomap on each suite. Against the DC-SBM, OSLOM led on all five and CoDA on two, so one or two led on each suite. Against Leiden, no overlapping method other than OSLOM scored significantly higher on any of them. How many overlapping methods fall below a partition therefore depends on which partitioning method supplies it. Leiden, the baseline of every other comparison in this paper, was the most accurate of the three.

\subsection{Undirected Graphs}
\label{sec:direction}

The graphs compared so far were directed, and each method was run in its directed form. \textcite[97]{malliarosClusteringCommunityDetection2013} judged that treating such a graph as undirected \enquote{is not a meaningful way to cluster directed networks}. To test whether direction contributed to the methods' accuracy, the seven overlapping methods and the partition baseline were also run on the undirected projection of every graph in the main suite. The projection joins two nodes by an edge wherever an arc runs between them in either direction, and the grids were those of the directed comparison.\footnote{On the projection, OSLOM was run from its authors' undirected binary, LinkCommunities with its authors' undirected similarity, and CPMd as undirected clique percolation. Leiden and ego-splitting used undirected modularity, and CD-DAWN and CoDA read each edge as two opposite arcs. SLPA's direction-aware weighting is constant on an undirected graph and was left out, which halved its grid to 18 settings.}

Table~\ref{tab:projection} pairs each method's scores on the directed and the undirected form of the overlap subset. Without direction, OSLOM, SLPA, CD-DAWN, and CPMd scored significantly higher under all four selection protocols, and under the matched protocol SLPA gained 0.0909 and CD-DAWN 0.1100. Under the same protocol, CoDA scored lower on all 150 graphs, by 0.2788 on average, and it scored significantly lower under the other protocols except its default, at which it scored higher. Ego-splitting and the partition baseline lost no more than 0.0109 under any protocol, and LinkCommunities did not change significantly except at its median setting, where it lost 0.0117. Discarding direction therefore cost CoDA, whose model gives each node separate outgoing and incoming memberships (Section~\ref{sec:roster}), far more than any other method, and raised the accuracy of four of the other six overlapping methods.

Against the partition baseline, the standing of the methods changed only for SLPA. On the projection, OSLOM still scored significantly above the baseline under every protocol, by 0.1104 under the matched one, and ego-splitting, CD-DAWN, CPMd, LinkCommunities, and CoDA still scored significantly below it. SLPA trailed the baseline by 0.0052 under both the matched protocol and held-out selection, not significantly, and scored significantly above it at its default and median settings, whereas on the directed graphs it had trailed significantly under every protocol. SLPA's propagation rule may account for the difference, since a listener hears only its in-neighbours on a directed graph and every neighbour on the projection (Appendix~\ref{app:slpa}).

\subsection{Larger Graphs}
\label{sec:comparison-scale}

\begin{table}[b!]
 \sffamily\footnotesize%
 \begin{tabular*}{\textwidth}{@{\extracolsep{\fill}}lcccc}
  \toprule
   & \multicolumn{2}{c}{\scriptsize\textbf{10,000 nodes}} & \multicolumn{2}{c}{\scriptsize\textbf{50,000 nodes}} \\
  \cmidrule(lr){2-3}\cmidrule(lr){4-5}
  \scriptsize\textbf{Method} & \scriptsize\textbf{all (\textit{n}\tmthick{}=\tmthick{}180)} & \scriptsize\textbf{ov., \textit{μ}\tmthick{}≤\tmthick{}0.5 (\textit{n}\tmthick{}=\tmthick{}75)} & \scriptsize\textbf{all (\textit{n}\tmthick{}=\tmthick{}72)} & \scriptsize\textbf{ov., \textit{μ}\tmthick{}≤\tmthick{}0.5 (\textit{n}\tmthick{}=\tmthick{}45)} \\
  \midrule
  ego-splitting & 0.6155 & 0.8177 & 0.8874 & 0.9006 \\
  OSLOM & 0.7556 & 0.8460 & 0.8774 & 0.8515 \\
  CoDA & 0.5199 & 0.7704 & 0.7608 & 0.7855 \\
  Leiden (baseline) & 0.7287 & 0.7337 & 0.8010 & 0.7365 \\
  SLPA & 0.4452 & 0.6014 & 0.6034 & 0.6071 \\
  CPMd & 0.4130 & 0.5603 & 0.6268 & 0.5767 \\
  CD-DAWN & 0.2782 & 0.4107 & 0.4211 & 0.4135 \\
  LinkCommunities & 0.1940 & 0.2720 & 0.1914 & 0.2064 \\
  \bottomrule
  \end{tabular*}
  \caption{Mean accuracy against the planted cover (Ω) on the 10,000-node and 50,000-node suites. At 10,000 nodes, the full grid was evaluated in five realizations. At 50,000 nodes, the graphs at \textit{μ}\tmthick{}≤\tmthick{}0.6 were evaluated in three realizations. Each method is selected from its grid at that size, and the grids differ between the sizes (Section~\ref{sec:comparison-scale}). Scores follow the matched protocol of Table~\ref{tab:methods} and are reported for all graphs and for the subset with planted overlap (\tabterm{ov.}) at \textit{μ}\tmthick{}≤\tmthick{}0.5. The two columns for all graphs span different ranges of \textit{μ} and are not compared. Methods are ordered by the last column.}
  \label{tab:methods-scale}  % chktex 24
\end{table}

\begin{figure}[b!]
  \centering
  \includegraphics[width=\textwidth,alt={Three line plots side by side, one per graph size, of accuracy against the mixing parameter for Leiden, drawn dashed, OSLOM, ego-splitting, and CoDA. At 1,000 nodes OSLOM is the highest up to a mixing parameter of 0.5 and ego-splitting falls fastest. At 10,000 nodes ego-splitting starts highest and falls below OSLOM as mixing increases. At 50,000 nodes, with points up to a mixing parameter of 0.6, ego-splitting leads at the lowest mixing values and every overlapping method stays above Leiden at low mixing.}]{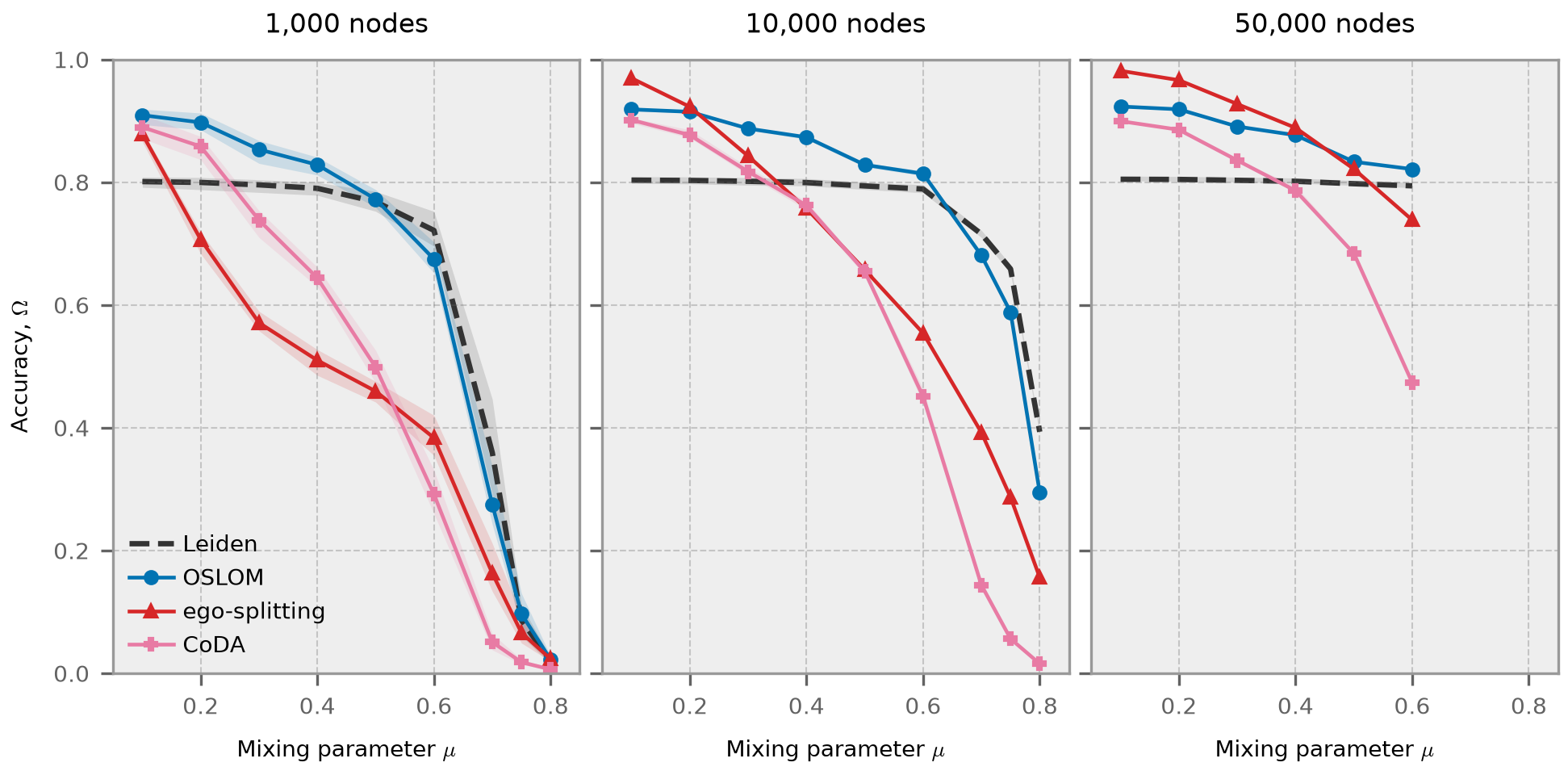}
  \caption{Accuracy against the planted cover (\(\Omega\)) as the mixing parameter increases, for OSLOM, ego-splitting, CoDA, and the partition baseline, on the main, 10,000-node, and 50,000-node suites under the matched protocol. Lines show means over the realizations at each mixing value, ten, five, and three at the three sizes, and each band spans the lowest and highest realization means. The dashed curve marks the partition baseline. The 50,000-node suite stops at \(\mu = 0.6\).}
  \label{fig:methods-scale}
\end{figure}

Graph size is the last condition tested. Every comparison above used graphs of 1,000 nodes, so the main suite was built again at 10,000 and 50,000 nodes (Section~\ref{sec:families}), and every method was scored under the same protocol (Table~\ref{tab:methods-scale} and Figure~\ref{fig:methods-scale}). Resolution parameters do not transfer between graph sizes, since community sizes are held constant while the number of edges grows (Section~\ref{sec:families}), so each value in the 1,000-node grids of the partition baseline and ego-splitting was multiplied by the number of nodes in thousands. Both grids were then extended above and below until the baseline selected neither end of its grid on any graph. SLPA and CD-DAWN kept the grids they had before the extension at 1,000 nodes, of 16 and nine settings. The other grids were those of Table~\ref{tab:grids}, except OSLOM's. At 10,000 nodes, OSLOM's grid stopped at a threshold of 0.8 and a coverage of 0.9, and at 50,000 nodes it kept the original 15 settings.

At 10,000 nodes, OSLOM's margin over the partition baseline persisted. On the 75 graphs of the overlap subset, it was 0.1124, with a 95 percent bootstrap interval of 0.1099 to 0.1149, positive on every graph. OSLOM was, however, no longer the only overlapping method to outscore the baseline there. Ego-splitting, which scored far below the baseline at 1,000 nodes, outscored it at 10,000 by 0.0840, on 50 of the 75 graphs. OSLOM's lead over ego-splitting, 0.0284, with an interval of 0.0272 to 0.0295, was not significant after correction (\(p = 0.09\)). OSLOM led at nine of the 15 parameter sets, and under held-out selection its lead, 0.0263, was not significant either (\(p = 0.11\)). CoDA, which had also scored below the baseline at 1,000 nodes, outscored it significantly on these graphs at both larger sizes, by 0.0367 on 51 of the 75 at 10,000 nodes and by 0.0490 on 34 of the 45 at 50,000. It ranked third at both, behind OSLOM and ego-splitting. At both sizes, OSLOM, ego-splitting, and CoDA also scored significantly above both controls on the overlap subset (Section~\ref{sec:infomap}). Over the whole 10,000-node suite, however, ego-splitting and CoDA both scored far below the baseline, at 0.6155 and 0.5199 against 0.7287.

At 50,000 nodes, ego-splitting overtook OSLOM. On the 45 graphs of the overlap subset, ego-splitting scored 0.9006 against OSLOM's 0.8515, a margin of 0.0492 with an interval of 0.0483 to 0.0500, and led on 38 of them (\(p = 8.2\times 10^{-7}\)). Under held-out selection, ego-splitting still led, by 0.0489. Selection over OSLOM's 15 settings at that size raised it by only 0.0038 over its default setting. At each method's documented default, OSLOM instead scored 0.8476 and ego-splitting 0.1961. That reading does not compare the two methods at this size, because ego-splitting's default resolution is the unscaled value, which its grid multiplies by 50 at 50,000 nodes \ponep[35]{sec:matched}{Section~6.1}.

The collapse test of Section~\ref{sec:where} was repeated at both larger sizes for OSLOM, ego-splitting, and CoDA, the three overlapping methods that outscored the partition baseline there on the overlap subset. On those graphs, no method's collapsed covers scored significantly above the baseline at either size, so under \(\Omega\) each method's margin came from the memberships its covers added, as OSLOM's did at 1,000 nodes. At 50,000 nodes, ego-splitting's margin fell from 0.1642 to −0.0002 after collapse (\(p = 0.85\)), and OSLOM's from 0.1150 to −0.0080. The two leading covers nevertheless added very different numbers of memberships. OSLOM assigned a node planted in two communities to 1.51 communities on average at both sizes, about half of the second memberships and close to the 1.42 it assigned at 1,000 nodes. Ego-splitting assigned such a node to 1.98 communities at 10,000 nodes and 1.86 at 50,000. At 50,000 nodes, its membership precision was 0.90, against OSLOM's 0.98, and its membership recall 0.89, against 0.77, both as defined in Equations~\eqref{eq:membership-precision} and~\eqref{eq:membership-recall}. The most accurate cover at 50,000 nodes therefore gave such nodes most of their second memberships, where the most accurate at 1,000 nodes had given them fewer than half.

At these sizes, the grids still limited several methods (Section~\ref{sec:settings}). Ego-splitting's best setting lay at the top of its grid on some graphs, 11 of the 180 at 10,000 nodes and three of the 72 at 50,000. Where it did, the last step of the grid added a median of 0.0004, so its scores are close lower bounds. CD-DAWN's grid was not scaled and limited it more often, so its scores at both sizes are lower bounds of unknown tightness. The best setting of LinkCommunities lay at the top of its grid, \(f = 5\), on 12 of the 180 graphs at 10,000 nodes, all at \(\mu = 0.8\), and on 53 of the 72 at 50,000, at every mixing parameter. Its factors were the same at every size because every cut is placed relative to its own graph (Section~\ref{sec:settings}). On this family, the median selected factor was 0.95 at 1,000 nodes and 1.05 at 10,000, close to the density cut, but at 50,000 nodes the most accurate cut on most graphs lay at the largest factor or beyond it. Where it lay at the top, the last step added a median of 0.0019 at 10,000 nodes and 0.0026 at 50,000, and at most 0.0120, so its scores, like ego-splitting's, are close lower bounds.

OSLOM's best setting lay at the top of its threshold grid, 0.8 at 10,000 nodes and 0.2 at 50,000, with the last step adding more than 0.01, on eight of the 180 graphs at 10,000 nodes, by up to 0.0179, and on none at 50,000. The same held at the top of SLPA's threshold grid on 13 graphs at 10,000 nodes and six at 50,000, by up to 0.0153. None of these limits affects which of the two leading methods scored higher.

The same holds for OSLOM's narrower grids at these sizes. Under the matched protocol a wider grid could only have raised OSLOM's scores, so at 10,000 nodes, where OSLOM led, it could only have widened OSLOM's lead. Over the whole suite at 50,000 nodes, ego-splitting's lead over OSLOM of 0.0100 was not significant (\(p = 0.25\)). At 1,000 nodes, over the range of mixing that the 50,000-node suite covers, the settings added beyond OSLOM's original grid raised its matched score by 0.0062 on average (Section~\ref{sec:inert}), less than that lead. If the graphs of 50,000 nodes responded as those of 1,000 nodes did, a full grid would have narrowed ego-splitting's lead without reversing it.

Taken together, the larger suites changed which overlapping method led, but at least one overlapping method outscored the partition baseline at every size. The comparison at larger sizes was made on the 10,000-node and 50,000-node suites alone, and was not repeated under the block model or at higher membership caps.

\subsection{Failure Modes at High Mixing}
\label{sec:competence}

Accuracy shows where a method stops working, but not what it returns when it does. At high mixing, a method's accuracy may fall to the partition baseline's and then approach zero, at which point its output says nothing about the graph. The point at which the two curves cross marks where the method ceases to lead, and its covers on either side of that point show how it fails.

On the main suite, OSLOM's crossing with the partition baseline, at \(\mu = 0.6\), is a limitation of the method, but from \(\mu = 0.75\) the two methods failed in ways that accuracy did not distinguish. At \(\mu = 0.8\), both were near zero, OSLOM at 0.0223 and the partition baseline at 0.0197, yet their outputs differed sharply. At the resolution selected by the matched protocol, the partition baseline returned between 11 and 71 communities where 16 to 30 were planted. Its partition was plausible in size and shape but wrong. Descriptive methods such as modularity maximization risk \enquote{confusing randomness with underlying generative structure} \autocite[8]{peixotoDescriptiveVsInferential2023}. OSLOM returned a median of 127 communities at its selected setting, mostly its highest significance threshold and coverage, and the all-singleton partition in most cases at its lowest thresholds.

The inferential control failed in a third way. From \(\mu = 0.75\), the DC-SBM returned a single block on every graph of this suite, and so reported no structure, as an inferential method does where no partition of the nodes is relevant to its model \autocite[6]{peixotoDescriptiveVsInferential2023}. At \(\mu = 0.7\), it returned a median of 1.4 blocks, where Leiden still scored 0.3595, and at 10,000 nodes a median of 11 blocks at that mixing level, where between 178 and 274 communities were planted and Leiden scored 0.7156. Its failure therefore began where the planted cover could still be partly recovered.

Under the block-model generator, there was no crossing. OSLOM remained significantly ahead of the partition baseline at every mixing parameter, by 0.0458 at \(\mu = 0.6\) (\(p = 0.036\)), and at \(\mu = 0.8\) it scored 0.0315 against the baseline's 0.0172. The outputs nevertheless showed the same contrast as on LFR. At its selected resolution, the partition baseline returned between nine and 71 communities where 13 to 18 were planted, and OSLOM's selected covers held a median of 120. OSLOM's fall below the partition baseline was therefore specific to the LFR generator, while the contrast in outputs was not.

\ponet[37]{sec:competence}{Section~6.3} examines, on the LFR graphs, which reference-free diagnostics would reveal the failures of OSLOM and of the partition baseline, and finds that stability and cover shape exposed them only when read together. On the block model, as on the LFR graphs there, the selected covers agreed poorly across seeds, at a mean \(\bar{\Omega}\) of 0.060 for the partition baseline and 0.214 for OSLOM.

\section{Real Graphs}
\label{sec:transfer}

The ranking of Section~\ref{sec:comparison} was established on graphs whose communities were planted. This section tests whether it transfers to real networks, where node metadata are the only reference. It describes the two datasets that have such a reference, ranks every method on them, traces SLPA's lead over OSLOM on one of them to its size-shaping stage, and then examines how OSLOM fragments real networks, with and without a reference.

\subsection{Real Graphs with a Reference Cover}
\label{sec:wikitopcats}

Section~\ref{sec:families} introduced the two real graphs that have a reference cover, \corpus{wiki-topcats} and \corpus{email-Eu-core}. This subsection describes how each was prepared and what its reference can support. The first, \corpus{wiki-topcats}, is a large hyperlink network of Wikipedia articles, each labelled with editorial categories \autocite[562]{yinLocalHigherOrderGraph2017}. Its edges are directed and its categories overlap, which makes it the closer of the two to the knowledge graphs that motivate this paper (Section~\ref{sec:introduction}), although it carries no edge weights.

From this network, 25 subsamples were drawn by snowball sampling. Each began from a seed category drawn at random from the 14,981 categories of 50 to 400 articles. It then grew by adding, one at a time, the category that shared the most articles with its pool, provided it shared at least ten, until the pool held 60 categories or 8,000 articles. A subsample was retained only if it contained at least 20 categories and at least 1,000 articles.\footnote{This criterion was fixed before any method's performance was measured, and it excluded samples too sparse to support a comparison of community structure. Nine of the 34 seeds drawn failed it.} Each subsample is the subgraph induced on its pool, without the articles that have no link inside it, and Table~\ref{tab:corpora} gives the median size of the 25. They hold 40 to 60 categories each and are sparse, with a median of 3.7 arcs per node and a range of 1.5 to 11.5. Their reference overlap, that is, the share of articles in more than one category, ranges from 21 to 68 percent.

The first five subsamples were drawn and scored before the other 20. The comparisons of Sections~\ref{sec:size-shaping} and~\ref{sec:fragmentation} use those five alone, and their reference overlap ranges from 26 to 66 percent.

The subsamples are independent in their categories but not in their articles. Categories taken by one subsample were unavailable to the later ones, so no two subsamples share a category. Therefore held-out selection, which chooses a subsample's setting on the other 24, never sees the categories it is scored against. An article can belong to several categories, however, so two subsamples can hold the same articles. Of the 300 pairs of subsamples, 58 share more than four articles, which is the most that any two of the first five share. The pair that shares the most has 2,376 in common, 71 percent of the smaller subsample. To allow for this, Section~\ref{sec:inversion-real} also reports the ranking in two further ways: with held-out selection kept away from subsamples that share articles, and over the subsamples of which no two share more than four.

The second graph, \corpus{email-Eu-core}, is a network of 986 members of a European research institution. Its directed edges represent emails sent from one member to another, and the institution's 42 departments provide the reference cover \autocite[561]{yinLocalHigherOrderGraph2017}. This reference differs in kind from the categories of \corpus{wiki-topcats}, since departments are organizational metadata, a standing record of who works with whom. The dataset is a single graph, and its departments form a partition. It can therefore test whether the ranking of the methods transfers to real graphs, but not the overlap mechanism of Section~\ref{sec:where}.

Both references require caution. Editorial categories record what articles are about, and departments how an institution is organized. Neither is derived from the graph, and metadata of this kind do not in general constitute community structure \autocite[1]{peelGroundTruthMetadata2017}. The comparison is therefore paired. Every method is measured on the same graphs against the same reference, so whatever limit the metadata impose on the scores is the same for all of them. Relative scores can then be compared, although an absolute score cannot be read as accuracy against the graph's underlying community structure.

\subsection{Ranking of the Methods on Real Graphs}
\label{sec:inversion-real}

With those cautions, every method was scored on both datasets, and Table~\ref{tab:transfer-methods} reports each beside the partition baseline. Each method was run over its grid for the planted suites at 1,000 nodes (Section~\ref{sec:settings}), with SLPA's size-shaping stage left out. OSLOM's grid was enlarged in two ways. It was run at three search depths, 3/3, 10/50, and 20/50, rather than at the default alone. It was also run with the thresholds 0.0025, 0.005, and 0.01, below the planted grid's lowest, because on the planted grid its best setting on both datasets lay at that edge. The enlarged grid held 384 settings. With the three lower thresholds, OSLOM's best setting under \(\Omega\) lay inside its grid on \corpus{email-Eu-core}. On \corpus{wiki-topcats}, it lay at the lowest threshold, where the last step added 0.0085, less than the 0.01 at which a grid is taken to limit a method (Section~\ref{sec:settings}).

Three readings of each index are reported: at the method's best setting, at its median setting, and, on \corpus{wiki-topcats}, at the setting chosen by held-out selection (Section~\ref{sec:wikitopcats}). The partition baseline's grid of nine settings was the smallest of the eight methods compared, so the best-setting reading favoured the methods with larger grids.

\begin{table}[tbp]
 \sffamily\footnotesize%
 \setlength{\tabcolsep}{3.5pt}%
 \begin{tabular*}{\textwidth}{@{\extracolsep{\fill}}llcccccccc}
  \toprule
   &  &  &  & \multicolumn{3}{c}{\scriptsize\textbf{Ω}} & \multicolumn{3}{c}{\scriptsize\textbf{F\tmsub{1}}} \\
  \cmidrule(lr){5-7}\cmidrule(lr){8-10}
  \scriptsize\textbf{Dataset} & \scriptsize\textbf{Method} & \scriptsize\textbf{Settings} & \scriptsize\textbf{Median \textit{k}} & \scriptsize\textbf{Best} & \scriptsize\textbf{Median} & \scriptsize\textbf{Held out} & \scriptsize\textbf{Best} & \scriptsize\textbf{Median} & \scriptsize\textbf{Held out} \\
  \midrule
  \multirow{10}{*}{\corpus{wiki-topcats}} & OSLOM & 384 & 549 & 0.1959 & 0.1359 & 0.1926 & 0.1859 & 0.1493 & 0.1840 \\
   & SLPA (no shaping) & 36 & 1653 & 0.1503 & 0.1182 & 0.1503 & 0.1457 & 0.1241 & 0.1457 \\
   & ego-splitting & 32 & 168 & 0.1170 & 0.0946 & 0.1131 & 0.2485 & 0.1599 & 0.2445 \\
   & CD-DAWN & 25 & 156 & 0.0258 & 0.0143 & 0.0239 & 0.0642 & 0.0580 & 0.0642 \\
   & CPMd & 19 & 0 & 0.0458 & 0.0002 & 0.0458 & 0.0729 & 0.0228 & 0.0729 \\
   & LinkCommunities & 25 & 592 & 0.2041 & 0.0998 & 0.1940 & 0.1813 & 0.1257 & 0.1763 \\
   & CoDA & 16 & 101 & 0.0887 & 0.0351 & 0.0887 & 0.2257 & 0.1385 & 0.2257 \\
   & Leiden & 9 & 184 & 0.2076 & 0.1942 & 0.2076 & 0.2266 & 0.2121 & 0.2266 \\
   & Infomap & 58 & 597 & 0.1270 & 0.1008 & 0.1220 & 0.1452 & 0.1386 & 0.1409 \\
   & DC-SBM & 2 & 55 & 0.1416 & 0.1341 & 0.1416 & 0.2673 & 0.2517 & 0.2673 \\
  \cmidrule(lr){1-10}
  \multirow{10}{*}{\corpus{email-Eu-core}} & OSLOM & 384 & 44 & 0.5806 & 0.4502 & --- & 0.5884 & 0.4921 & --- \\
   & SLPA (no shaping) & 36 & 27 & 0.0064 & 0.0006 & --- & 0.1785 & 0.1220 & --- \\
   & ego-splitting & 32 & 22 & 0.5609 & 0.3113 & --- & 0.5922 & 0.4509 & --- \\
   & CD-DAWN & 25 & 5 & 0.0000 & −0.0001 & --- & 0.1207 & 0.0635 & --- \\
   & CPMd & 19 & 7 & 0.0976 & 0.0318 & --- & 0.3786 & 0.2474 & --- \\
   & LinkCommunities & 25 & 264 & 0.1545 & 0.0201 & --- & 0.3422 & 0.2709 & --- \\
   & CoDA & 16 & 24 & 0.2625 & 0.2370 & --- & 0.3917 & 0.3800 & --- \\
   & Leiden & 9 & 31 & 0.6046 & 0.5279 & --- & 0.5094 & 0.4876 & --- \\
   & Infomap & 58 & 26 & 0.5548 & 0.1324 & --- & 0.4804 & 0.3219 & --- \\
   & DC-SBM & 2 & 41 & 0.4593 & 0.4460 & --- & 0.4850 & 0.4613 & --- \\
  \bottomrule
  \end{tabular*}
  \caption{Accuracy of every method on the two real directed graphs that carry a reference cover. \corpus{wiki-topcats} is 25 subsamples of 40 to 60 editorial categories each, an overlapping reference, and \corpus{email-Eu-core} is one graph whose 42 departments form a partition. Leiden is the partition baseline, and Infomap and the DC-SBM are the controls. Each method's grid is its grid on the planted suites at 1,000 nodes (Section~\ref{sec:settings}), with three lower thresholds added for OSLOM, which is run at each of three search depths (3/3, 10/50, and 20/50). \tabterm{SLPA (no shaping)} is run without its size-shaping stage, and each stochastic method at five seeds. \tabterm{Settings} is the size of each grid, and \tabterm{Median \textit{k}} is the median community count over its settings. Each setting is averaged over seeds and graphs, and each index is read at its own best, median, and held-out setting. Held-out selection chooses each subsample's setting on the other 24, and is undefined on \corpus{email-Eu-core}, a single graph.}
  \label{tab:transfer-methods}  % chktex 24
\end{table}

On \corpus{email-Eu-core}, the partition baseline scored highest under \(\Omega\) at both the best and median settings. It scored 0.6046 at its best setting, against OSLOM's 0.5806 and ego-splitting's 0.5609, and 0.5279 at the median, against OSLOM's 0.4502. The other two indices placed overlapping methods ahead at some readings. Under \(F_1\), ego-splitting (0.5922) and OSLOM (0.5884) outscored the baseline (0.5094) at their best settings, and OSLOM also at the median, with 0.4921 against 0.4876. Under \(\text{NMI}_{\max}\), OSLOM's best setting scored 0.4798 against the baseline's 0.4772.

On \corpus{wiki-topcats}, the partition baseline scored highest under \(\Omega\) at every reading, with 0.2076 at its best setting, 0.1942 at the median, and 0.2076 under held-out selection. LinkCommunities came closest at the best setting and under held-out selection, with 0.2041 and 0.1940, and OSLOM followed with 0.1959 and 0.1926. OSLOM scored below the baseline under all three indices at each reading. Under \(\text{NMI}_{\max}\), LinkCommunities outscored the baseline at its best setting, with 0.0956 against 0.0683, and under held-out selection, with 0.0908 against 0.0657, but not at the median, with 0.0478 against 0.0615. Under \(F_1\), ego-splitting outscored the baseline at its best setting and under held-out selection, with 0.2485 and 0.2445 against 0.2266, and no other overlapping method did at any reading.

The ranking varied from one subsample to the next. At the settings selected over the 25, the baseline scored highest of the eight methods on ten subsamples, LinkCommunities and OSLOM on seven each, and CD-DAWN on one, on which no method scored above 0.10. LinkCommunities scored above the baseline on nine of the 25, as did OSLOM. On the first five alone, LinkCommunities had outscored the baseline under \(\Omega\) at its best setting, with 0.2047 against 0.1874. That lead rested on one subsample, on which it scored 0.3664 against 0.1370. The draw was extended by 20 to test the lead, and over the 25 it did not hold.

That subsample is one of the pair that shares the most articles (Section~\ref{sec:wikitopcats}), and on the other of the pair LinkCommunities again scored far above the baseline, with 0.3291 against 0.1433. The two readings that allow for the shared articles nevertheless left the baseline highest under \(\Omega\). With held-out selection barred from choosing a subsample's setting on any subsample that shares more than four articles with it, the baseline scored 0.2020, LinkCommunities 0.1974, and OSLOM 0.1889. Over the ten subsamples that remain when every subsample sharing more than four articles with an earlier one is dropped, the baseline scored 0.2054 at its best setting and 0.2007 under held-out selection, against LinkCommunities' 0.1935 at both and OSLOM's 0.1859 and 0.1751.

The covers behind LinkCommunities' scores were unlike the reference. At its best setting on the 25 subsamples, it returned 156 to 3,136 communities against 40 to 60 categories. Between 47 and 82 percent of them had five members or fewer, beside a largest community of 33 to 2,245 nodes. The index \(\Omega\) counts node pairs, of which a community of five members holds only ten, whereas \(F_1\) averages over communities, so each counts as much as the largest. The many small communities therefore weighed on its \(F_1\) score far more than on its \(\Omega\) score, as the size floor of Section~\ref{sec:fragmentation} shows for OSLOM. Its place on these subsamples also differs from its place on planted graphs. On planted overlap at \(\mu \le 0.5\), LinkCommunities ranked below OSLOM, CoDA, SLPA, and ego-splitting on each of the five 1,000-node suites of Sections~\ref{sec:comparison-results} and~\ref{sec:generalisation}, and third of the seven on the sparse suite (Section~\ref{sec:comparison-sparse}).

Search depth did not change OSLOM's standing. Across its three depths, its mean \(\Omega\) over the settings varied by 0.0320 on \corpus{email-Eu-core} and 0.0053 on \corpus{wiki-topcats}. These ranges were smaller than the variation across either of OSLOM's other two parameters on either dataset, and at every search depth OSLOM scored below the partition baseline under \(\Omega\), at both readings and on both datasets.

Neither control outscored the partition baseline under \(\Omega\). The first, Infomap, scored below it on both datasets, at every reading under every index. On \corpus{email-Eu-core}, its best setting scored \(\Omega = 0.5548\) against the baseline's 0.6046. The second control, the DC-SBM, had the smallest grid of all, the two forms of the model. At its best setting, it scored below the partition baseline under every index on \corpus{email-Eu-core} and under \(\Omega\) and \(\text{NMI}_{\max}\) on \corpus{wiki-topcats}, but under \(F_1\) on \corpus{wiki-topcats} it scored 0.2673, the highest of the ten methods, above ego-splitting's 0.2485 and the baseline's 0.2266.

The two datasets were also projected to undirected graphs, as the main suite was in Section~\ref{sec:direction}, and the seven overlapping methods and the partition baseline were run on the projections. On \corpus{email-Eu-core}, the partition baseline again scored highest at both the best and median settings, with \(\Omega = 0.6109\) at the best setting against ego-splitting's 0.5744 and OSLOM's 0.5723.

On \corpus{wiki-topcats}, the highest mean score under \(\Omega\) passed from the baseline to OSLOM. Over the 25 projections, OSLOM scored 0.2139 at its best setting and 0.2094 under held-out selection, against the baseline's 0.2087 and 0.2034, and at the settings selected over the 25 it scored above the baseline on 14 subsamples. The change came from OSLOM's scores. At the settings selected on each form of the graphs, its score was higher on the projection than on the directed graph on 19 of the 25 subsamples, and by 0.0179 on average over the 25, whereas the baseline's mean score rose by 0.0011. LinkCommunities, the overlapping method closest to the baseline on the directed graphs, scored 0.1820 at its best setting on the projections and 0.1755 under held-out selection.

On the projections, however, the two readings that allow for shared articles disagreed. When held-out selection avoided the subsamples that share articles, OSLOM scored 0.2063 and the baseline 0.2024. On the ten subsamples left when those that share articles were dropped, the baseline scored 0.2061 at its best setting and 0.2035 under held-out selection, against OSLOM's 0.2054 and 0.1880. OSLOM's lead on the projections therefore depended on the subsamples read.

\subsection{The Role of SLPA's Size-Shaping Stage}
\label{sec:size-shaping}

One difference between Table~\ref{tab:transfer-methods} and the planted comparison remains. SLPA was scored on the planted suites with its size-shaping stage, and Table~\ref{tab:transfer-methods} leaves the stage out (Section~\ref{sec:implementation}). A second comparison therefore set SLPA with the stage against OSLOM at its default search depth alone, on \corpus{email-Eu-core} and on the first five \corpus{wiki-topcats} subsamples (Table~\ref{tab:transfer}). These were the two most accurate overlapping methods over the whole main suite (Table~\ref{tab:methods}), where OSLOM scored the higher. On \corpus{email-Eu-core}, it did so again, under all three indices and at both the best and the median setting. Under \(\Omega\), OSLOM scored higher than SLPA at the median (\(\Omega = 0.4627\) against 0.2798) and at the best setting (0.5599 against 0.3189). On \corpus{wiki-topcats}, the order was reversed. Under all three indices, SLPA scored above OSLOM at both the best setting and the median. The rest of this subsection traces SLPA's lead there to its size-shaping stage.

\begin{table}[tbp]
 \sffamily\footnotesize%
 \begin{tabular*}{\textwidth}{@{\extracolsep{\fill}}llcccccccc}
  \toprule
   &  &  &  & \multicolumn{3}{c}{\scriptsize\textbf{Best setting}} & \multicolumn{3}{c}{\scriptsize\textbf{Median setting}} \\
  \cmidrule(lr){5-7}\cmidrule(lr){8-10}
  \scriptsize\textbf{Dataset} & \scriptsize\textbf{Method} & \scriptsize\textbf{Settings} & \scriptsize\textbf{Median \textit{k}} & \scriptsize\textbf{F\tmsub{1}} & \scriptsize\textbf{Ω} & \scriptsize\textbf{\textup{NMI}\tmsubx{\textup{max}}} & \scriptsize\textbf{F\tmsub{1}} & \scriptsize\textbf{Ω} & \scriptsize\textbf{\textup{NMI}\tmsubx{\textup{max}}} \\
  \midrule
  \multirow{2}{*}{\corpus{wiki-topcats}} & OSLOM & 15 & 366 & 0.1759 & 0.1510 & 0.0483 & 0.1677 & 0.1350 & 0.0395 \\
   & SLPA & 240 & 64 & 0.3144 & 0.1746 & 0.0725 & 0.2676 & 0.1472 & 0.0498 \\
  \cmidrule(lr){1-10}
  \multirow{2}{*}{\corpus{email-Eu-core}} & OSLOM & 15 & 34 & 0.5651 & 0.5599 & 0.4605 & 0.5361 & 0.4627 & 0.3905 \\
   & SLPA & 240 & 23 & 0.3532 & 0.3189 & 0.1557 & 0.3128 & 0.2798 & 0.1061 \\
  \bottomrule
  \end{tabular*}
  \caption{OSLOM at its default search depth (10/50) alone, and SLPA with its size-shaping stage, on the first five \corpus{wiki-topcats} subsamples and on \corpus{email-Eu-core}, at their best and median settings. \tabterm{Settings} and \tabterm{Median \textit{k}} are as in Table~\ref{tab:transfer-methods}, each setting is averaged over seeds and graphs before the best and the median are taken, and each index takes its own best setting. OSLOM was run at three seeds on \corpus{wiki-topcats} and five on \corpus{email-Eu-core}, and SLPA at five on both.}
  \label{tab:transfer}  % chktex 24
\end{table}

Two asymmetries of this comparison favoured SLPA. The first was the size of the grids. OSLOM's best setting was selected from 15 settings and SLPA's from 240 on the same graphs, so taking the maximum favoured the larger grid for a reason unrelated to detection. The median setting removes that advantage, and at it SLPA still led on \corpus{wiki-topcats}, with 0.1472 against OSLOM's 0.1350, although the gap halved, from 0.0235 at the best setting to 0.0122. Under held-out selection, SLPA also led OSLOM in \(\Omega\), with 0.1708 against 0.1472. Grid size therefore did not produce the reversal, though it accounted for about half of it.

OSLOM's 15 settings were its original grid, without the settings added on the planted suites, where the additions raised its scores mainly above \(\mu = 0.5\) (Section~\ref{sec:inert}). Even within the 15, OSLOM was more sensitive to its parameters on these graphs than on the planted suites. On \corpus{wiki-topcats}, its accuracy moved by 0.0476 across the coverage parameter alone, 3.9 times the median gap between the two methods, so this variation could determine their order. On \corpus{email-Eu-core}, OSLOM's margin at the median exceeded the variation across its settings, so the ranking of the two methods was robust there.

The second asymmetry was the size-shaping stage itself, since SLPA could shape community sizes and OSLOM could not. Three of SLPA's six swept parameters were the lower and upper size thresholds and the split size of that stage (Appendix~\ref{app:slpa}), with values scaled to each dataset's communities. Amongst the others, the iteration budget \(T\) was 20 or 50, and the threshold \(r\) ranged from 0.1 to 0.3. Adding a size floor substantially improved OSLOM's \(F_1\) score on \corpus{wiki-topcats} (Section~\ref{sec:fragmentation}), which indicates that community size mattered under \(F_1\) on this dataset.

Table~\ref{tab:transfer-methods} tests the second asymmetry directly, since it leaves the stage out. Its grids also turn the first asymmetry in OSLOM's favour, with 384 settings against SLPA's 36. Without the stage, SLPA scored below OSLOM under \(\Omega\) and \(F_1\) at every reading, over the 25 subsamples and over the first five alone. On those five, SLPA's \(\Omega\) score at the best setting was 0.1414, compared with OSLOM's 0.1658. OSLOM's larger grid did not produce its lead, since at its default depth alone and on its original 15 settings, against SLPA's 36, it still scored 0.1510. SLPA's lead in Table~\ref{tab:transfer} therefore depended on the size-shaping stage, whose sizes were scaled to the reference categories themselves.

On \corpus{email-Eu-core}, the same two asymmetries applied, with the same grids of 15 and 240 settings, and both again favoured SLPA. They can only have narrowed OSLOM's margin on that graph. OSLOM's lead there therefore owes nothing to either asymmetry, whereas SLPA's lead on \corpus{wiki-topcats} depended on one.

\subsection{Fragmentation of OSLOM's Covers}
\label{sec:fragmentation}

On the first five \corpus{wiki-topcats} subsamples, OSLOM returned six to seven times as many communities as the reference holds, a median of 366 across its 15 settings at the default search depth (Table~\ref{tab:transfer}) against 52 to 60. On \corpus{email-Eu-core}, it instead returned a median of 34 communities against 42 departments in the reference, so fragmentation was not a fixed property of the method.

To show what the excess communities held, Table~\ref{tab:size-floor} removes the communities below a size floor and rescores what remains. For each of those five subsamples, the most accurate setting was selected, and its cover was rescored at each floor without rerunning detection, so each row shows the same cover under a different filter. At a floor of 20, the community count fell from 297 to 65, against 52 to 60 in the reference, while \(F_1\) rose by 45 percent, \(\Omega\) fell by 0.6 percent, and \(\text{NMI}_{\max}\) was unchanged to four decimal places. The discarded communities therefore did not appear to be fragments of the reference structure. They held nodes that the significance test did not place, as on the planted graphs where detection failed (Section~\ref{sec:competence}).

\begin{wraptable}{R}{0pt}
 \sffamily\footnotesize%
 \begin{tabular}{cccccc}
  \toprule
  \scriptsize\textbf{Floor} & \scriptsize\textbf{\textit{k}} & \scriptsize\textbf{Mean size} & \scriptsize\textbf{F\tmsub{1}} & \scriptsize\textbf{Ω} & \scriptsize\textbf{\textup{NMI}\tmsubx{\textup{max}}} \\
  \midrule
  1 & 297 & 21 & 0.1705 & 0.1546 & 0.0397 \\
  5 & 110 & 54 & 0.2146 & 0.1545 & 0.0397 \\
  20 & 65 & 85 & 0.2476 & 0.1537 & 0.0397 \\
  50 & 40 & 117 & 0.2734 & 0.1502 & 0.0397 \\
  \bottomrule
  \end{tabular}
  \caption{OSLOM's covers on the first five \corpus{wiki-topcats} subsamples, scored at four size floors, each subsample at the setting most accurate on it, averaged over three seeds and then over subsamples. Communities with fewer members than the floor are discarded before scoring, and nothing is re-detected.}
  \label{tab:size-floor}  % chktex 24
\end{wraptable}

Fragmentation of the same kind has been reported on the \corpus{Enron} email network. \citeauthor{mallMultilevelHierarchicalKernel2014} found that OSLOM divided it into between 1,970 and 3,149 communities at every level of its hierarchy (\citeyear[{12, Table~6}]{mallMultilevelHierarchicalKernel2014}). For networks of that scale, they concluded that \enquote{OSLOM cannot identify good quality coarser clusters} \autocite[17]{mallMultilevelHierarchicalKernel2014}. Their graph is the version of the corpus in the SNAP collection \autocite{leskovecSNAPDatasetsStanford2014}, 36,692 nodes treated as undirected and unweighted \autocite[9, 16]{mallMultilevelHierarchicalKernel2014}, which is neither of the two \corpus{Enron} graphs used in this paper. To check their result, OSLOM's undirected binary was run on that graph at its default depth and ten seeds, and it reproduced the result. Across the four hierarchy levels, community counts ranged from 3,036 to 3,075, 2,128 to 2,174, 1,986 to 2,016, and 1,874 to 1,978, respectively. The study reported 3,149, 2,177, 2,014, and 1,970 communities at those levels \autocite[{12, Table~6}]{mallMultilevelHierarchicalKernel2014}. Very small communities were common at every level, with 69 percent having five or fewer members at the first level and 95 percent at the fourth. At the fourth level, nine of the ten runs left three or four communities above the size floor, one of them holding about 90 percent of the nodes.

Comparable fragmentation appeared on the unrestricted \corpus{Enron} graph used in this paper, which was built from the published corpus, is directed, and has more than twice as many nodes as the SNAP graph. As Table~\ref{tab:cover-shape} shows, OSLOM returned 2,845 communities on this graph, within the range reported by \textcite[{12, Table~6}]{mallMultilevelHierarchicalKernel2014}. At least half of the 2,845 were communities of one, the form in which OSLOM returns a node that joins no significant module and has no neighbour in one (Appendix~\ref{app:oslom}), and the median community size was one.

\begin{table}[tbp]
 \sffamily\footnotesize%
 \setlength{\tabcolsep}{2.2pt}%
 \begin{tabular*}{\textwidth}{@{\extracolsep{\fill}}lllccccccccc}
  \toprule
  \scriptsize\textbf{Dataset} & \scriptsize\textbf{Method} & \scriptsize\textbf{Weights} & \scriptsize\textbf{\textit{k}} & \scriptsize\textbf{\textit{k}\tmsubx{≥20}} & \scriptsize\textbf{Very small} & \scriptsize\textbf{Med.} & \scriptsize\textbf{Largest} & \scriptsize\textbf{Overlap} & \scriptsize\textbf{Placed} & \scriptsize\textbf{Ω} & \scriptsize\textbf{Interval} \\
  \midrule
  \multirow{8}{*}{\corpus{Advogato}} & OSLOM & \texttt{-uw} & 310 & 104 & 52.1\% & 5 & 3.9\% & 9.18\% & 100.0\% & 0.477 & 0.466--0.489 \\
   & OSLOM & \texttt{-w} & 223 & 62 & 54.2\% & 3 & 7.4\% & 4.19\% & 100.0\% & 0.502 & 0.482--0.522 \\
   & SLPA & \texttt{-uw} & 965 & 7 & 97.8\% & 1 & 80.1\% & 14.09\% & 100.0\% & 0.888 & 0.827--0.932 \\
   & SLPA & \texttt{-w} & 1,015 & 8 & 97.2\% & 1 & 77.3\% & 18.02\% & 100.0\% & 0.865 & 0.784--0.919 \\
   & ego-splitting & \texttt{-uw} & 92 & 13 & 82.9\% & 3 & 16.3\% & 10.77\% & 67.6\% & 0.589 & 0.529--0.650 \\
   & ego-splitting & \texttt{-w} & 91 & 12 & 83.4\% & 3 & 16.6\% & 10.69\% & 67.6\% & 0.612 & 0.576--0.656 \\
   & CD-DAWN & \texttt{-uw} & 70 & 1 & 98.6\% & 2 & 97.1\% & 0.00\% & 99.6\% & 1.000 & 1.000--1.000 \\
   & CD-DAWN & \texttt{-w} & 71 & 1 & 98.6\% & 2 & 97.1\% & 0.02\% & 99.8\% & 1.000 & 1.000--1.000 \\
  \cmidrule(lr){1-12}
  \multirow{8}{*}{\shortstack[l]{\corpus{Enron},\\internal}} & OSLOM & \texttt{-uw} & 296 & 222 & 16.9\% & 60 & 4.2\% & 6.59\% & 100.0\% & 0.500 & 0.468--0.531 \\
   & OSLOM & \texttt{-w} & 146 & 87 & 36.1\% & 67 & 6.2\% & 2.57\% & 100.0\% & 0.597 & 0.574--0.619 \\
   & SLPA & \texttt{-uw} & 902 & 24 & 93.3\% & 1 & 77.9\% & 17.49\% & 100.0\% & 0.658 & 0.566--0.754 \\
   & SLPA & \texttt{-w} & 1,071 & 103 & 82.4\% & 1 & 48.6\% & 48.46\% & 100.0\% & 0.618 & 0.560--0.675 \\
   & ego-splitting & \texttt{-uw} & 38 & 11 & 66.4\% & 3 & 11.4\% & 7.36\% & 56.0\% & 0.689 & 0.659--0.723 \\
   & ego-splitting & \texttt{-w} & 37 & 10 & 67.9\% & 3 & 16.5\% & 7.23\% & 56.0\% & 0.637 & 0.607--0.671 \\
   & CD-DAWN & \texttt{-uw} & 337 & 1 & 99.6\% & 1 & 94.4\% & 0.01\% & 96.1\% & 0.986\textsuperscript{\dag} & 0.984--0.988 \\
   & CD-DAWN & \texttt{-w} & 300 & 1 & 99.7\% & 1 & 98.2\% & 0.00\% & 99.8\% & 0.987\textsuperscript{\dag} & 0.986--0.988 \\
  \cmidrule(lr){1-12}
  \multirow{8}{*}{\shortstack[l]{\corpus{Enron},\\unrestricted}} & OSLOM & \texttt{-uw} & 2,845 & 622 & 74.1\% & 1 & 2.0\% & 3.87\% & 100.0\% & 0.626 & 0.614--0.637 \\
   & OSLOM & \texttt{-w} & 2,893 & 318 & 87.2\% & 1 & 2.3\% & 0.90\% & 100.0\% & 0.608 & 0.598--0.616 \\
   & SLPA & \texttt{-uw} & 10,025 & 474 & 91.1\% & 1 & 43.1\% & 29.02\% & 100.0\% & 0.649 & 0.582--0.724 \\
   & SLPA & \texttt{-w} & 10,143 & 529 & 90.6\% & 1 & 24.7\% & 37.72\% & 100.0\% & 0.706 & 0.674--0.738 \\
   & ego-splitting & \texttt{-uw} & 340 & 62 & 65.9\% & 4 & 5.2\% & 5.39\% & 27.4\% & 0.658 & 0.615--0.704 \\
   & ego-splitting & \texttt{-w} & 339 & 61 & 66.5\% & 4 & 5.5\% & 5.49\% & 27.4\% & 0.750 & 0.724--0.780 \\
   & CD-DAWN & \texttt{-uw} & 4,112 & 43 & 98.4\% & 1 & 79.7\% & 0.15\% & 88.8\% & 0.982\textsuperscript{\dag} & 0.981--0.984 \\
   & CD-DAWN & \texttt{-w} & 3,339 & 27 & 98.4\% & 1 & 88.8\% & 0.43\% & 97.1\% & 0.974\textsuperscript{\dag} & 0.970--0.978 \\
  \bottomrule
  \end{tabular*}
  \caption{Cover shape on the two networks without a reference cover, with \corpus{Enron} as both the internal and the unrestricted graph. \textit{k} is the number of communities and \textit{k}\tmsubx{≥20} the number with 20 or more members. \tabterm{Very small} is the share of communities with five or fewer members, \tabterm{Med.} is the median community size, \tabterm{Largest} is the share of the graph's nodes in the largest community, \tabterm{Overlap} is the share of placed nodes in more than one community, and \tabterm{Placed} is the share of the graph's nodes in at least one community, each a mean over the seeds' covers. Ω is stability, the mean agreement over every pair of the 20 seeds on the nodes that at least one of their covers places, with a 95 percent interval from a bootstrap over seeds. A dagger (\textsuperscript{\dag}) marks a sampled estimate of Ω \ponep[30--31]{sec:reporting}{Section~5.4}.}
  \label{tab:cover-shape}  % chktex 24
\end{table}

The comparison between the unrestricted and internal \corpus{Enron} graphs points to graph construction as another contributor to fragmentation. The unrestricted graph showed fragmentation like that reported by \textcite[{12, Table~6}]{mallMultilevelHierarchicalKernel2014}, but the internal graph did not. Restricting the network to addresses inside the organization took the community count from 2,845 to 296 and the share of very small communities from 74.1 to 16.9 percent, while the median community size rose from one to 60 (Table~\ref{tab:cover-shape}). The external correspondence tail consisted mostly of one-off senders and automated traffic, and OSLOM fragmented this tail. The published warning is therefore consistent with a property of the graph rather than of the method. The inference is indirect, however, since the restriction was tested on the graph built for this paper and not on the one that \textcite{mallMultilevelHierarchicalKernel2014} analysed.

Fragmentation of this kind therefore calls for two remedies, a size floor and a restriction of the graph to the population of interest, and it is not a reason to choose a different method. Neither remedy suffices alone. A size floor does not restrict the cover to the target population, and on the unrestricted graph it still left 622 communities of 20 or more members, against 222 on the internal graph. Restricting the graph, in turn, left 17 percent of the internal graph's communities very small.

The result on \corpus{wiki-topcats} supports considering a size floor there, but not applying one indiscriminately. First, small communities may be genuine in other graphs. On the internal \corpus{Enron} graph, 16.9 percent of communities were very small, compared with 61 percent on the first five \corpus{wiki-topcats} subsamples at OSLOM's default setting. Without a reference cover for \corpus{Enron}, these communities cannot be identified as artefacts. Search depth did not explain the difference. OSLOM was run at a shallower depth on \corpus{Enron} than on the subsamples (Section~\ref{sec:settings}), but at the default depth 16.1 percent of its communities were still very small \ponep[45]{tab:hub-depth}{Table~20}. Second, bringing the detected count closer to the reference does not establish that a size floor is appropriate. Quality measures can prefer covers of the wrong granularity \ponep{sec:peak}{Section~4}, so the count alone cannot show whether the floor removed spurious fragments or genuine communities.

Fragmentation was not the only way in which a method failed on the real graphs. CD-DAWN failed on every one of them in the opposite way. On the three without a reference cover, a single community held 79.7 to 98.2 percent of the nodes (Table~\ref{tab:cover-shape}), and on the two with a reference cover, its best setting scored 0.0258 on \corpus{wiki-topcats} and zero on \corpus{email-Eu-core} (Table~\ref{tab:transfer-methods}).

\section{Edge Weights}
\label{sec:configuration}

The networks that motivate this paper are weighted (Section~\ref{sec:introduction}), whereas the planted suites of the main comparison are not. This section examines what a method gains or loses when it is given a graph's edge weights. It first measures the effect of the weights on the accuracy of the five methods that were run with and without them and then examines why OSLOM detected less overlap with the weights than without them. It next maps the conditions under which weights improve accuracy, and it ends with a test of a pre-weighting scheme, which assigns a weight to every edge before detection.

\subsection{The Effect of Edge Weights on Accuracy}
\label{sec:weights}

That a method can read edge weights does not imply that reading them improves its accuracy. As implemented for this paper, five of the eight methods read them (Section~\ref{sec:settings}): OSLOM, SLPA, ego-splitting, CD-DAWN, and the partition baseline. Each of the five was therefore run in two configurations on the weighted suite (Section~\ref{sec:families}), which has 16 parameter sets in ten realizations each, 160 graphs in all. In its \emph{weighted configuration} a method reads the edge weights, and in its \emph{unweighted configuration} it treats the same graph as unweighted. The two configurations of a method shared their graphs, parameter grid, and seeds, so the comparison was paired.\footnote{OSLOM and SLPA were run on this suite over smaller grids than in the main comparison (Table~\ref{tab:grids}). OSLOM's was its original grid of 15 settings (Section~\ref{sec:inert}), and SLPA's had eight, four thresholds from 0.05 to 0.2 at both lower size thresholds, without direction-aware weights. Ego-splitting, CD-DAWN, and the partition baseline were run over the grids of the main comparison.} On a reciprocated pair of arcs, OSLOM's directed binary creates spurious overlap without weights and suppresses it with them \ponep[45]{sec:discussion-shared}{Section~8.2}. Between one and 14 percent of the arcs of this section's weighted suites are reciprocated, so its comparisons were little exposed to that behaviour.

\begin{wraptable}{R}{0pt}
 \sffamily\footnotesize%
 \begin{tabular}{llcc}
  \toprule
   &  & \multicolumn{2}{c}{\scriptsize\textbf{Mean Ω}} \\
  \cmidrule(lr){3-4}
  \scriptsize\textbf{Method} & \scriptsize\textbf{Weights} & \scriptsize\textbf{All 160} & \scriptsize\textbf{Overlapping} \\
  \midrule
  \multirow{2}{*}{OSLOM} & \texttt{-uw} & 0.7734 & 0.7477 \\
   & \texttt{-w} & 0.7506 & 0.7241 \\
  \cmidrule(lr){1-4}
  \multirow{2}{*}{SLPA} & \texttt{-uw} & 0.5941 & 0.5322 \\
   & \texttt{-w} & 0.5579 & 0.4999 \\
  \cmidrule(lr){1-4}
  \multirow{2}{*}{ego-splitting} & \texttt{-uw} & 0.4807 & 0.4821 \\
   & \texttt{-w} & 0.4347 & 0.4349 \\
  \cmidrule(lr){1-4}
  \multirow{2}{*}{CD-DAWN} & \texttt{-uw} & 0.2910 & 0.2906 \\
   & \texttt{-w} & 0.1416 & 0.1396 \\
  \cmidrule(lr){1-4}
  \multirow{2}{*}{Leiden} & \texttt{-uw} & 0.7688 & 0.7129 \\
   & \texttt{-w} & 0.6264 & 0.5958 \\
  \bottomrule
  \end{tabular}
  \caption{Mean Ω accuracy under the matched protocol on the weighted planted suite for the five methods run with and without the edge weights, each over its own grid. The two data columns give the mean over all 160 graph realizations and over the 90 with planted overlap at \textit{μ}\tmthick{}≤\tmthick{}0.5. The suite has 16 parameter sets in ten realizations each, every run at 20 seeds, and the two configurations of a method share graphs, grid, and seeds.}
  \label{tab:weight-arms}  % chktex 24
\end{wraptable}

\begin{figure}[tbp]
  \pairleft{%
    \includegraphics[width=\floatcolumn,alt={Scatter plot of the accuracy gained by dropping the graph's edge weights against the percentage of nodes given planted overlap, one point per graph realization, with the mean drawn as a line over a shaded band and a horizontal line at zero. Most points are above zero, all of them at 30 and 50 percent planted overlap, and the mean rises with planted overlap to 30 percent and stays near that level at 50.}]{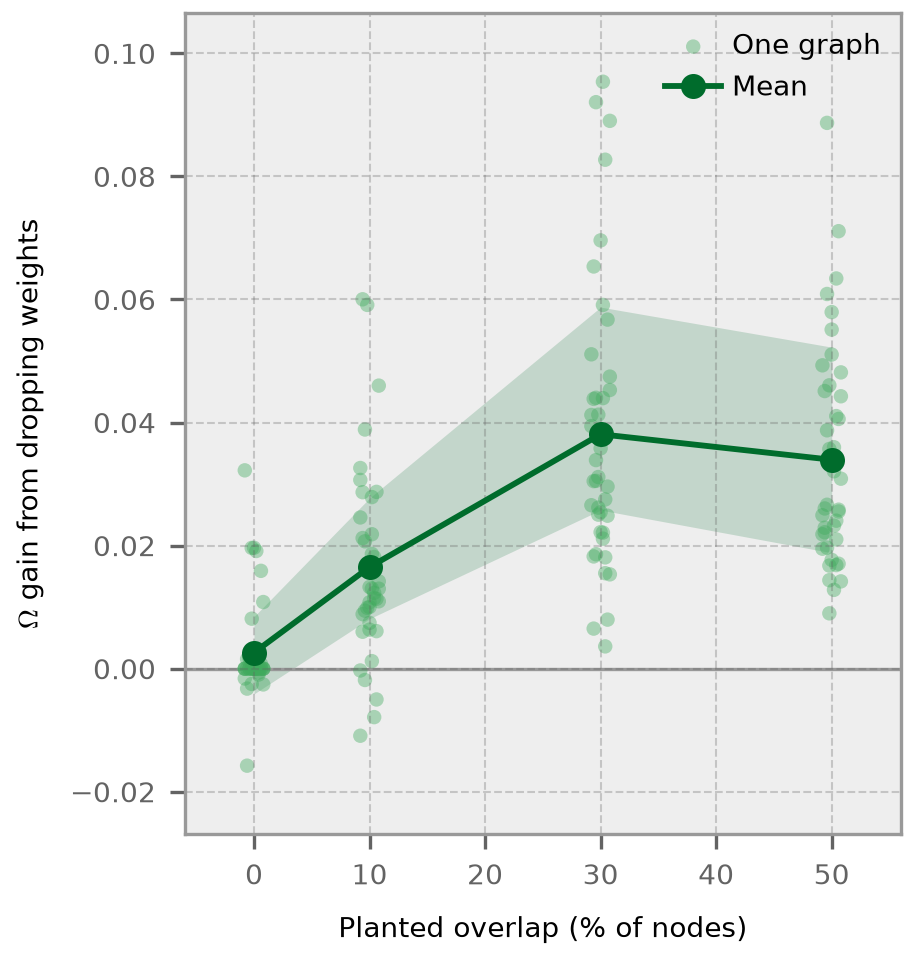}
    \caption{Gain in Ω accuracy from withholding the graph's edge weights from OSLOM, paired graph by graph under the matched protocol at 20 seeds. Each of the suite's 16 parameter sets was generated in ten realizations, and each realization is one point. Points are offset horizontally for visibility. At each planted-overlap level (percent of nodes), the line shows the mean across graphs and the band spans the range of realization means. The horizontal line marks zero gain.}
  \label{fig:weight-arm-accuracy}}%
  \pairright{%
    \includegraphics[width=\floatcolumn,alt={Line plot of detected overlap against planted overlap for the two weight configurations, with a dotted parity line. Both configurations lie far below parity, and the configuration given the weights lies below the other by a gap that widens as planted overlap rises.}]{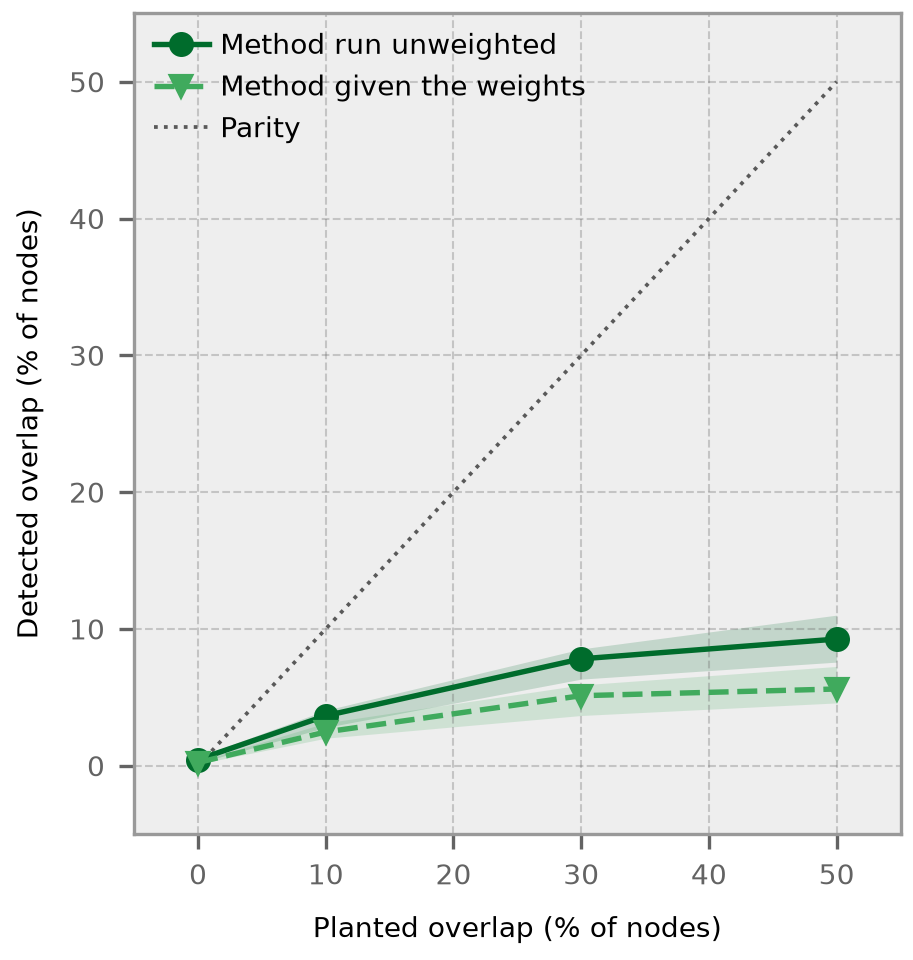}
    \caption{Overlap detected by OSLOM against planted overlap (both as percentages of nodes) on the weighted planted suite, averaged over OSLOM's settings. The suite's 16 parameter sets were each generated in ten realizations and run at 20 seeds. At each planted-overlap level, lines show means for OSLOM with and without edge weights, and shaded bands span the range of the ten realization means. The dotted line marks parity.}
  \label{fig:weight-arm-overlap}}
\end{figure}

Figure~\ref{fig:weight-arm-accuracy} and Table~\ref{tab:weight-arms} report the comparison at 20 seeds. Starting with OSLOM, its unweighted configuration was the more accurate on 127 of the 160 graphs, by as much as 0.0954, and the less accurate on 12, by no more than 0.0158. Each of those 12 carried at most ten percent planted overlap. The remaining 21 were ties, all of them graphs without planted overlap at \(\mu \le 0.5\), on which both configurations recovered the planted partition exactly. The mean gain from withholding the weights grew with planted overlap to 0.0381 at 30 percent and was 0.0340 at 50 percent, and at those two levels the unweighted configuration was the more accurate on every graph. The weights therefore did the most harm where the most overlap was planted.

Figure~\ref{fig:weight-arm-overlap} helps explain the loss. Neither configuration detected nearly as much overlap as was planted. At the 50 percent level, the better of the two placed nine percent of nodes in more than one community, averaged over its settings. The weighted configuration detected less than the unweighted one, and the gap between them widened at every step of planted overlap. Given the weights, OSLOM suppressed overlap, and its accuracy fell with it.

The loss also bears on the comparison with the partition baseline, whose scores Table~\ref{tab:weight-arms} gives beside those of OSLOM's two configurations. Over the whole suite, the unweighted configuration averaged 0.7734 and the weighted one 0.7506. On the 90 graphs with planted overlap at \(\mu \le 0.5\), the unweighted configuration scored 0.7477, above the 0.7129 of the baseline's unweighted configuration, while the weighted one, at 0.7241, kept less than half of that margin. The weights harmed the baseline considerably more than they harmed OSLOM, so the margin was wider when both methods read them. That wider margin did not mean that OSLOM itself benefited from the weights.

The three other overlapping methods run in both configurations, SLPA, ego-splitting, and CD-DAWN, were also the more accurate on average without the weights. SLPA's unweighted configuration led on 117 of the 160 graphs, ego-splitting's on 158, and CD-DAWN's on 136, and the mean gains over all 160 were 0.0361, 0.0460, and 0.1494, respectively (Table~\ref{tab:weight-arms}). Detected overlap did not move in the same direction for all three. CD-DAWN detected less overlap in its weighted configuration at every planted level, placing 3.98 percent of nodes in more than one community at the 50 percent level, against 10.29 percent in the unweighted one. Ego-splitting placed about 40 percent of nodes in more than one community in either configuration, even on graphs without planted overlap, and its weighted configuration lowered that share only at the 50 percent level, from 56.15 to 46.80 percent. SLPA's weighted configuration detected more overlap at every planted level, 27.30 percent of nodes at the 50 percent level against 15.39, and 20.25 percent against 8.92 on graphs without planted overlap. These percentages are read at the setting selected on each graph. In each configuration, all three methods scored below the partition baseline. The loss of accuracy in the weighted configuration was therefore not specific to OSLOM. The loss of detected overlap was shared by CD-DAWN and, at the highest planted level, by ego-splitting, but not by SLPA.

The weighted suite also allowed one measurement that the main comparison could not include. WECAN, a method that clusters weighted edges and cannot run on an unweighted graph, was excluded from that comparison (Section~\ref{sec:roster}) and was run instead on this suite's first realization. On those 16 graphs, it ranked last of the six methods scored on the suite, below OSLOM, SLPA, ego-splitting, CD-DAWN, and the partition baseline. Its covers held one to three communities, where the planted covers held 21 to 30, and on eight of the 16 graphs it returned a single community.

\subsection{The Source of the Overlap Suppression}
\label{sec:weights-source}

OSLOM's weighted configuration suppressed overlap on the weighted suite (Figure~\ref{fig:weight-arm-overlap}), and it did so more strongly on the two weighted real graphs. It placed 2.57 percent of the nodes of the internal \corpus{Enron} graph in more than one community, against 6.59 percent in the unweighted configuration, and 4.19 percent of those of the \corpus{Advogato} trust network, against 9.18 (Table~\ref{tab:cover-shape}). The communities of both graphs are expected to overlap, yet the weighted covers were nearly partitions.\footnote{On the internal \corpus{Enron} graph, the reference-free diagnostics nevertheless preferred the weighted configuration in all four comparisons \ponep[40]{sec:battery}{Section~7.2}.} This section examines what caused the suppression.

One candidate is the variance of the weights. OSLOM's significance test asks whether a node's connection to a community exceeds what a configuration-model null would predict. In the weighted configuration, the connection is tested against a null based on the weight distribution, whose variance is much larger than that of the degree distribution. A node's second, weaker attachment, characteristic of a genuine overlapping membership, may then fail to clear the threshold. On this account, weights make the test more conservative, and the memberships that it fails to certify are the overlapping ones.

A first experiment tested this account on \corpus{Advogato}. The network's weights are declared trust levels with three possible values, so its strength distribution is very nearly a rescaled version of its degree distribution. A null based on strength is therefore close to the degree null of the unweighted configuration.\footnote{The coefficient of variation of strength was three percent higher than that of degree on \corpus{Advogato} and 2.1 times as high on \corpus{Enron}, whose weights are message counts. The ratio of a node's strength to its degree had a coefficient of variation of 0.15 across the nodes of \corpus{Advogato} and of 3.8 across those of \corpus{Enron}.} The account predicts little loss of overlap on such a network, yet detected overlap more than halved, so the variance of the weights did not explain the suppression.

A second experiment, on the same network, tested whether the suppression depended on the information carried by the weights. The weights were permuted across edges, which preserved the exact multiset of weights, with the same three trust levels in the same proportions and the same variance, while breaking the association between each weight and its edge. If the suppression depended on that association, permuting the weights should have weakened it. Instead, it persisted. Across five permutations, the weighted configuration placed 4.03 to 4.16 percent of nodes in more than one community, compared with 4.19 percent under the real weights and 9.18 percent under the unweighted configuration.\footnote{Each permutation was generated from a recorded seed and run at the same 20 seeds as the two configurations. The unweighted configuration does not read edge weights, so it was not rerun. For SLPA, the experiment had a different outcome. Its weighted configuration detected more overlap than its unweighted one, 18.02 percent against 14.09, and with permuted weights the share fell to 14.20 percent, close to the unweighted result. Permuting the weights therefore removed their effect on SLPA.}

Because \corpus{Advogato} has only three trust levels, the permutation may have destroyed too little information to provide a strong test. The same experiment was therefore repeated on \corpus{Enron}, whose message-count weights have a much wider distribution. There the weighted configuration placed 2.57 percent of nodes in more than one community under the real weights and a mean of 2.95 percent across the five permutations, against 6.59 percent under the unweighted configuration. The permutation thus restored only nine percent of the overlap that the real weights had suppressed on \corpus{Enron}, and none of it on \corpus{Advogato}, where the weights were nearly flat.\footnote{The same five permutations changed SLPA's covers substantially. The overlap detected by its weighted configuration rose from 48.46 percent to an average of 75.91 percent, and its community count from 1,071 to 1,866.}

\begin{table}[b!]
 \sffamily\footnotesize%
 \begin{tabular*}{\textwidth}{@{\extracolsep{\fill}}cccccc}
  \toprule
   & \multicolumn{5}{c}{\scriptsize\textbf{Mixing parameter \textit{μ}}} \\
  \cmidrule(lr){2-6}
  \scriptsize\textbf{Contrast} & \scriptsize\textbf{0.3} & \scriptsize\textbf{0.4} & \scriptsize\textbf{0.5} & \scriptsize\textbf{0.6} & \scriptsize\textbf{0.7} \\
  \midrule
  19 & +0.019 (0) & +0.011 (2) & \textbf{−0.007} (28) & \textbf{−0.047} (40) & \textbf{−0.219} (40) \\
  9 & +0.020 (1) & +0.012 (3) & \textbf{−0.003} (26) & \textbf{−0.034} (38) & \textbf{−0.174} (40) \\
  4 & +0.021 (0) & +0.014 (1) & +0.004 (18) & \textbf{−0.009} (26) & \textbf{−0.078} (39) \\
  2.3 & +0.022 (0) & +0.017 (1) & +0.016 (8) & +0.038 (2) & +0.039 (11) \\
  1.5 & +0.023 (0) & +0.023 (1) & +0.038 (1) & +0.118 (0) & +0.150 (0) \\
  1.0 & +0.026 (0) & +0.035 (0) & +0.075 (0) & +0.223 (0) & +0.179 (0) \\
  0.67 & +0.037 (0) & +0.061 (0) & +0.138 (0) & +0.332 (0) & +0.184 (0) \\
  \bottomrule
  \end{tabular*}
  \caption{Accuracy gained by withholding the graph's edge weights from OSLOM, on a weighted planted suite that crosses the mixing parameter \textit{μ} of the topology with the contrast of the weights, the mean weight of an internal edge over that of an external one. Each cell is the mean paired difference in Ω over the 40 graphs at that point, four levels of planted overlap in ten realizations, with each configuration at its best setting (search depth 10/50, five seeds). Parentheses give the number of those graphs on which the weighted configuration was the more accurate, and bold marks the cells in which it was the more accurate on average. Contrasts and mixing parameters are the requested values. The row at a contrast of 2.3 uses the construction of the suite of Table~\ref{tab:weight-arms}.}
  \label{tab:weight-map}  % chktex 24
\end{table}

A third experiment gave every edge a weight of one. Such \emph{unit weights} have no variance and carry no information, so the weighted configuration reads them but can learn nothing from them. It still placed only 4.37 percent of nodes in more than one community on \corpus{Advogato} and 3.33 on \corpus{Enron}, against 9.18 and 6.59 without weights. Most of the suppression therefore arose in the method's \emph{weighted code path}, the computation that it performs only when it reads weights, and not from the values of the weights.

That conclusion was tested again on planted graphs, those of the real-weight suite, whose weights are drawn from \corpus{Enron}'s or \corpus{Advogato}'s distribution and tilted towards the planted communities at several strengths \ponep[28]{tab:weight-families}{Table~9}. OSLOM was run at the setting used on \corpus{Enron}, a threshold of 0.1, a coverage of 0.5, and a depth of 3/3. Unit weights again suppressed overlap, to 1.59 percent of nodes in more than one community against 3.97 without weights, and \corpus{Advogato}'s weights did so whether permuted or not, as on the real network. \corpus{Enron}'s weights did not, leaving 3.27 to 4.46 percent, and permuting them raised overlap above the unweighted configuration's, so the planted graphs reproduced the real behaviour only in part. The unweighted configuration remained the more accurate on nearly every realization with the \corpus{Enron} sample and on most with the \corpus{Advogato} sample \ponep[28]{tab:weight-families}{Table~9}.

The way in which the weighted code path scores an attachment shows how it can suppress overlap whatever the weights are. The significance test scores a node's attachment to a community from the probability of its links under the configuration-model null. With weights, it adds the probability of the links' weights under an exponential null, whose mean is the harmonic mean of the two endpoints' average weights \autocite[6--7]{lancichinettiFindingStatisticallySignificant2011}. In the authors' code (Appendix~\ref{app:oslom}), the combination is Fisher's method, over the in-link and out-link probabilities in the unweighted configuration and over the two weight probabilities as well in the weighted one. When all weights are equal, each weight probability is the chance that a sum of \(k\) unit exponential variables exceeds \(k\), which lies between 0.37 and 0.46 for one to ten links. Such a term carries no information, but it still raises the combined probability. For a node with five links to the community, link probabilities of 0.05 in and out combine to 0.0175 without weights and to 0.0542 with them. A weak second attachment, the typical overlapping membership, is the one most easily pushed past the significance threshold.

\begin{table}[b!]
 \sffamily\footnotesize%
 \begin{tabular*}{\textwidth}{@{\extracolsep{\fill}}ccccccccc}
  \toprule
   & \multicolumn{4}{c}{\scriptsize\textbf{OSLOM}} & \multicolumn{4}{c}{\scriptsize\textbf{Partition baseline}} \\
  \cmidrule(lr){2-5}\cmidrule(lr){6-9}
   & \multicolumn{2}{c}{\scriptsize\textbf{Two-valued}} & \multicolumn{2}{c}{\scriptsize\textbf{Power law}} & \multicolumn{2}{c}{\scriptsize\textbf{Two-valued}} & \multicolumn{2}{c}{\scriptsize\textbf{Power law}} \\
  \cmidrule(lr){2-3}\cmidrule(lr){4-5}\cmidrule(lr){6-7}\cmidrule(lr){8-9}\scriptsize\textbf{Contrast} & \scriptsize\textbf{150--300} & \scriptsize\textbf{30--100} & \scriptsize\textbf{150--300} & \scriptsize\textbf{30--100} & \scriptsize\textbf{150--300} & \scriptsize\textbf{30--100} & \scriptsize\textbf{150--300} & \scriptsize\textbf{30--100} \\
  \midrule
  99 & 0.641 & 0.098 & 0.254 & 0.036 & 0.710 & 0.282 & 0.549 & 0.163 \\
  19 & 0.473 & 0.021 & 0.107 & 0.013 & 0.695 & 0.233 & 0.452 & 0.049 \\
  9 & 0.070 & 0.000 & 0.034 & 0.006 & 0.673 & 0.186 & 0.273 & 0.023 \\
  4 & 0.000 & 0.000 & 0.005 & 0.002 & 0.485 & 0.095 & 0.021 & 0.010 \\
  2.3 & 0.000 & 0.000 & 0.002 & 0.001 & 0.110 & 0.042 & 0.007 & 0.004 \\
  1.5 & 0.000 & 0.000 & 0.000 & 0.000 & 0.010 & 0.011 & 0.002 & 0.002 \\
  1.0 & 0.000 & 0.000 & 0.000 & 0.000 & 0.000 & 0.000 & 0.001 & 0.000 \\
  0.67 & 0.000 & 0.000 & 0.000 & 0.000 & 0.000 & 0.000 & 0.000 & 0.000 \\
  \bottomrule
  \end{tabular*}
  \caption{Accuracy (Ω against the planted cover) of OSLOM and the partition baseline, each given the edge weights, on graphs whose communities are planted in the weights alone. Under \tabterm{Two-valued}, internal edges carry the printed multiple of the weight of external ones. Under \tabterm{Power law}, the weights follow the power law of the other weighted suites, and the printed contrast is the requested one. Columns give the planted community sizes. Each cell is the mean over the 20 graphs at that point, four levels of planted overlap in five realizations, with each method at its best setting (OSLOM at search depth 10/50, five seeds).}
  \label{tab:weight-only}  % chktex 24
\end{table}

\subsection{Conditions for a Gain from Edge Weights}
\label{sec:weights-conditions}

The finding of Section~\ref{sec:weights}, namely, that the weights lowered OSLOM's accuracy, is conditional. OSLOM can benefit from weights only when they carry a strong signal of community structure, and the signal in the weighted suite was not strong enough. On every graph of that suite, the weights separated the planted communities more clearly than the edges did, yet the unweighted configuration was the more accurate on average. Even at \(\mu = 0.6\), the unweighted configuration scored 0.662 and the weighted one 0.623. At that mixing level, 61 to 64 percent of the edges crossed community boundaries, but only 39 to 43 percent of their total weight did.

The contrast suite was built to map the conditions under which weights improve accuracy (Section~\ref{sec:families}, Table~\ref{tab:weight-map}). The \emph{contrast} of a graph's weights is the mean weight of an internal edge divided by that of an external one. The suite crosses this ratio, from 19 down to 0.67, with the mixing parameter, from \(\mu = 0.3\) to \(0.7\), and each combination was built at the same four levels of planted overlap, in ten realizations. Both ranges give the requested values. The realized contrasts lay within eight percent of them, and the realized mixing parameter averaged 0.34 at the lowest value and 0.73 at the highest.

The unweighted configuration was the more accurate on average in two regions, at every contrast where \(\mu \le 0.4\) and at every mixing parameter where the contrast was at most 2.3, the nominal value of the weighted suite. The weighted configuration led on average only where \(\mu \ge 0.5\) and the contrast was at least four, and it led by most at \(\mu = 0.7\) and a contrast of 19, scoring 0.403 against 0.185. Even there, the weights helped least where there was most overlap to detect, with an advantage of 0.371 on the graphs without planted overlap and of 0.154 on those with 50 percent. The weighted configuration led at eight combinations of the two parameters. At six of them, those with \(\mu \ge 0.6\), beyond the crossing of Section~\ref{sec:competence}, the partition baseline, in the better of its two configurations, was more accurate than both of OSLOM's. The same boundary held under other readings. At a depth of 3/3, under \(\text{NMI}_{\max}\) or \(F_1\), or at the method's default setting, the weighted configuration again led on average only where \(\mu \ge 0.5\) and the contrast was at least four, and under each of these readings it led at \(\mu = 0.7\) wherever that second condition held.

The weights-only suite takes the contrast suite's question to its limit by placing the planted communities in the weights alone (Section~\ref{sec:families}, Table~\ref{tab:weight-only}). Each graph was generated by the LFR construction, and its edges were then rewired by degree-preserving swaps, so that every node kept its degree and its planted memberships while the topology lost its community structure. The planted communities had either 150 to 300 nodes or 30 to 100, the sizes of the main suite. The weights were either two-valued, with one weight on every external edge and a fixed multiple of it on every internal one, or drawn from the power law of the other weighted suites, in which case the realized contrast lay within 26 percent of the requested one. The realized mixing parameter of the rewired graphs lay between 0.68 and 0.95, and without the weights neither OSLOM nor the partition baseline agreed with the planted cover better than chance on any graph, with \(|\Omega| \le 0.002\).

With the weights, OSLOM recovered much of the planted cover only on the larger communities with two-valued weights. There the weighted configuration scored \(\Omega = 0.641\) at a contrast of 99 and 0.473 at 19, averaged over the planted-overlap levels. It scored only 0.070 at a contrast of nine and recovered no structure at a contrast of four or less. At a contrast of 99, the score fell from 0.920 on graphs without planted overlap to 0.325 on graphs with 50 percent. With power-law weights, \(\Omega\) averaged in the same way never exceeded 0.254, and on the smaller communities it reached at most 0.098 with either kind of weight. The partition baseline scored 0.673 on the larger communities with two-valued weights at a contrast of nine, which confirms that the planted structure was recoverable from them.

The weights-only suite is also what allows the absence of a gain from weights to be interpreted. A method that gains nothing from its weights and a method that never receives them produce the same results, and only the second indicates a defect. OSLOM's recovery of part of the planted cover from the weights alone showed that the weights reached the method, and the partition baseline's recovery showed that they carried the planted structure. One case was left untested, since no weighted suite had its topology and its weights encode different planted covers.

\subsection{Edge Pre-Weighting}
\label{sec:preweighting}

\begin{wraptable}{R}{0pt}
 \sffamily\footnotesize%
 \begin{tabular}{lccccc}
  \toprule
   & \multicolumn{3}{c}{\scriptsize\textbf{Δ}} &  &  \\
  \cmidrule(lr){2-4}
  \scriptsize\textbf{Variant} & \scriptsize\textbf{Mean} & \scriptsize\textbf{Med.} & \scriptsize\textbf{\textit{μ}\tmthick{}≥\tmthick{}0.5} & \scriptsize\textbf{Wins} & \scriptsize\textbf{Loss.} \\
  \midrule
  R/→/20/D & −0.0686 & −0.0286 & −0.1002 & 0 & 435 \\
  U/↔/20/D & −0.0684 & −0.0236 & −0.1018 & 6 & 380 \\
  R/↔/5/D & −0.0663 & −0.0240 & −0.0985 & 0 & 395 \\
  R/↔/20/D & −0.0654 & −0.0225 & −0.0974 & 0 & 394 \\
  R/↔/20/U & −0.0642 & −0.0232 & −0.0965 & 0 & 395 \\
  \cmidrule(lr){1-6}
  Unit weights & −0.0682 & −0.0237 & −0.1015 & 7 & 379 \\
  \bottomrule
  \end{tabular}
  \caption{Change in Ω accuracy for each WERW-Kpath pre-weighting variant relative to the unweighted control on the same graph, threshold, and coverage. Each variant is named by four choices: how a walk selects its next edge, reinforced (\tabterm{R}) by the weights accumulated so far, as published, or uniformly (\tabterm{U}), whether it traverses out-edges (\tabterm{→}) only or edges in both directions (\tabterm{↔}), its maximum length \textit{κ}, and whether its first vertex is drawn in proportion to degree (\tabterm{D}) or uniformly (\tabterm{U}). The last row gives unit weights passed to the weighted configuration, \texttt{-w}, at the same settings. Δ is the row's score minus the control score, its mean (also at \textit{μ}\tmthick{}≥\tmthick{}0.5 alone) and median (\tabterm{Med.}) over the paired comparisons. \tabterm{Wins} and \tabterm{Loss.} count the positive and negative differences. Each row has 540 comparisons, the 36 graphs of the suite's first realization at 15 settings, and all remaining pairs are exact ties.}
  \label{tab:werw}  % chktex 24
\end{wraptable}

In the preceding sections, the weights were part of the data, planted by the generator or recorded with the real graph. A pre-weighting scheme instead computes a weight for every edge of an unweighted graph before detection. One such scheme was tested, Weighted Edge Random Walk-\(\kappa\) Path or WERW-Kpath \autocite[654]{demeoEnhancingCommunityDetection2013a}. \citeauthor{demeoEnhancingCommunityDetection2013a} reported that it yielded a significant accuracy gain for OSLOM at \(\mu = 0.6\), for all four pairs of benchmark exponents tested (\citeyear[665]{demeoEnhancingCommunityDetection2013a}). Table~\ref{tab:werw} reports the scheme under the conditions of this paper, on the directed graphs of the main suite, with the covers scored against the planted overlapping ones under \(\Omega\). Because the graphs and the index differed from those of the original study, this comparison tested whether the gain transfers, not whether it replicates. The scheme was run in five variants, the published one and four that each change one of its choices (how a walk selects its next edge, which edges it may traverse, its maximum length, or how its first vertex is drawn). All five reduced accuracy on average. Each was assessed in 540 paired comparisons, the 36 graphs of the suite's first realization at 15 settings. Four won none, and the fifth, in which a walk selects its next edge uniformly, won six, lost 380, and tied in the rest. At \(\mu = 0.6\), where the gain was reported, every variant lost all 60 of its paired comparisons, by a mean of between 0.214 and 0.233.

The loss of accuracy was not specific to WERW-Kpath, whose weights carried no community signal. Before detection, their contrast (Section~\ref{sec:weights-conditions}) averaged 0.9982 for the published variant and between 0.9966 and 0.9995 for the other four. The correlation between an edge's weight and the degrees of its endpoints was at most 0.071 in magnitude for every variant on every graph. Unit weights (Section~\ref{sec:weights-source}) were therefore passed to the weighted configuration at the same settings, and the last row of Table~\ref{tab:werw} reports them. Their mean change in accuracy, −0.0682, lay within the range of the five variants, −0.0642 to −0.0686, and at \(\mu = 0.6\) they lost all 60 of their paired comparisons, by a mean of 0.2347. Like four of the five variants, unit weights nearly doubled the number of communities returned across the suite, 299.0 against 154.1, and all of the increase lay at \(\mu \ge 0.7\), where neither configuration detected the planted cover. At \(\mu \le 0.5\), they returned slightly fewer communities than the unweighted configuration and placed 4.71 percent of nodes in more than one, against 8.27 percent. The loss under WERW-Kpath therefore arose in OSLOM's weighted code path, as the suppression of Section~\ref{sec:weights-source} did, and not in the weights that the scheme assigns.\footnote{As published, a walk selects its next edge by a reinforcement rule, a P\'olya urn, whose variance dominates the scheme's output. The variant that selects edges uniformly has no urn. It won six comparisons and lost as much on average as the others, so removing the urn did not remove the loss.}

\begin{table}[b!]
 \sffamily\footnotesize%
 \begin{tabular*}{\textwidth}{@{\extracolsep{\fill}}ccccccccc}
  \toprule
   &  & \multicolumn{4}{c}{\scriptsize\textbf{Mean NMI}} & \multicolumn{3}{c}{\scriptsize\textbf{Gains/losses against no weights}} \\
  \cmidrule(lr){3-6}\cmidrule(lr){7-9}
  \scriptsize\textbf{\textit{μ}} & \scriptsize\textbf{Realized \textit{μ}} & \scriptsize\textbf{No weights} & \scriptsize\textbf{Constant} & \scriptsize\textbf{WERW-Kpath} & \scriptsize\textbf{Uniform} & \scriptsize\textbf{Constant} & \scriptsize\textbf{WERW-Kpath} & \scriptsize\textbf{Uniform} \\
  \midrule
  0.1 & 0.113 & 0.9999 & 1.0000 & 1.0000 & 1.0000 & 4/0 & 4/2 & 4/0 \\
  0.2 & 0.212 & 1.0000 & 1.0000 & 1.0000 & 1.0000 & 1/0 & 1/0 & 1/0 \\
  0.3 & 0.313 & 0.9999 & 1.0000 & 1.0000 & 1.0000 & 5/0 & 5/2 & 5/0 \\
  0.4 & 0.412 & 0.9994 & 0.9998 & 0.9996 & 0.9998 & 14/2 & 12/7 & 16/3 \\
  0.5 & 0.511 & 0.9894 & 0.9885 & 0.9862 & 0.9880 & 15/5 & 10/17 & 17/10 \\
  0.6 & 0.609 & 0.9115 & 0.8484 & 0.8437 & 0.8471 & 16/107 & 8/117 & 11/111 \\
  \bottomrule
  \end{tabular*}
  \caption{OSLOM with and without edge weights on undirected LFR graphs built to the conditions of the study that reported the weighting scheme's gain (Section~\ref{sec:preweighting}), 240 graphs at each mixing parameter, each run ten times, and scored by the normalized mutual information that study uses. The weighted runs assign unit weight to every edge (\tabterm{Constant}), \tabterm{WERW-Kpath} as published, or its uniform reading without the reinforcement (\tabterm{Uniform}). A graph counts as a gain or a loss when a paired \textit{t}-test over its ten runs gives \textit{p}\tmthick{}<\tmthick{}0.001, the original criterion.}
  \label{tab:werw-replication}  % chktex 24
\end{table}

The comparison above tested whether the published gain transferred. A separate comparison tested whether it held under the original conditions (Table~\ref{tab:werw-replication}). The replication used undirected LFR graphs with 1,000 nodes, four pairs of degree and community-size exponents, mean degrees of 15, 20, and 25, and six mixing parameters from 0.1 to 0.6 \autocite[664]{demeoEnhancingCommunityDetection2013a}. The maximum degree was 50, and the community-size ranges were ten to 50 or 20 to 100 nodes. Because the original study specified neither, both were taken from the benchmark's standard settings \autocite[{6}]{lancichinettiCommunityDetectionAlgorithms2009}. Each graph was detected ten times with OSLOM's undirected binary. The directed binary was not used because it creates spurious overlap on reciprocated arcs \ponep[45]{sec:discussion-shared}{Section~8.2}. The covers were scored under the normalized mutual information index defined by \textcite[4--5]{danonComparingCommunityStructure2005}. As in the original study, a change was counted as significant at \(p < 0.001\) across the ten runs \autocite[665]{demeoEnhancingCommunityDetection2013a}.

The gain did not replicate. At \(\mu \le 0.4\), OSLOM scored at least 0.999 on average with or without weights. At \(\mu = 0.6\), where the gain was reported, it scored 0.912 without weights and 0.844 with the scheme's, a significant loss on 117 of the 240 graphs and a significant gain on eight. With unit weights it scored 0.848, so the loss again arose in the weighted code path (Section~\ref{sec:weights-source}). At none of the six mixing parameters did the scheme's weights score higher than unit weights.

\section{Runtime}
\label{sec:cost}

So far, the methods have been compared by accuracy alone. Whether a method can be used on a given graph also depends on how long it takes and on how that time grows with the size of the graph, so runtime was measured as well, under a protocol of its own. Table~\ref{tab:timing} reports wall-clock times for all eight methods on one planted family at constant density, over a size ladder from 1,000 to 50,000 nodes. Each method was timed at its default (Section~\ref{sec:protocol}). Runs were made one call at a time on a single core, on cluster nodes of one hardware series, at three seeds for each method and size. No run on this ladder reached its time limit, so no row is censored.\footnote{Two time limits were used. Of the 144 runs, 141 had a one-hour limit. None came close to it, and the longest run took 16 minutes. OSLOM's three runs at the largest size, the most expensive of all, were made with a four-hour limit in a separate job on another node in the same hardware series. They took 68 to 76 minutes. A one-hour limit, useful for the other seven methods, would have censored these three measurements and obscured OSLOM's runtime at the largest sizes. CPMd, LinkCommunities, and CoDA, timed later, each ran in a job of its own on a third node of the same series.}

Two quantities summarize each method's runtime. The \emph{growth exponent} describes how quickly runtime increases with graph size. It is the slope \(b\) of a least-squares regression of log time on log graph size, which fits the method's median wall-clock time as \(t(n) \propto n^{b}\), and the \(R^{2}\) of each fit is reported beside it to show when a single exponent represents a curved runtime profile poorly. The \emph{constant factor} is the level of that curve, and it is read from the measured times at the largest size.

OSLOM, which led on planted overlap at 1,000 nodes, was the most expensive of the eight methods at 50,000 nodes, taking roughly 200 times as long as SLPA. The other seven methods had exponents between 0.78 and 1.20, so none grew much faster than linearly at this density. OSLOM's was 1.35. Its higher exponent compounded its higher constant factor, so the gap in runtime widened as graph size increased. CoDA's exponent, the lowest, also had the poorest fit, with \(R^{2} = 0.94\), because its runtime less than doubled from 1,000 to 5,000 nodes and grew about linearly above that.

\begin{wraptable}{R}{0pt}
 \sffamily\footnotesize%
 \begin{tabular}{lcccccccc}
  \toprule
  \scriptsize\textbf{Method} & \scriptsize\textbf{1k} & \scriptsize\textbf{2k} & \scriptsize\textbf{5k} & \scriptsize\textbf{10k} & \scriptsize\textbf{20k} & \scriptsize\textbf{50k} & \scriptsize\textbf{Exp.} & \scriptsize\textbf{\textit{R}\tmsup{2}} \\
  \midrule
  Leiden & 0.11 & 0.24 & 0.71 & 1.60 & 3.59 & 10.1 & 1.16 & 1.000 \\
  CPMd & 0.29 & 0.50 & 1.45 & 2.97 & 6.17 & 16.6 & 1.05 & 0.999 \\
  SLPA & 0.34 & 0.60 & 1.79 & 4.12 & 8.55 & 20.7 & 1.08 & 0.998 \\
  LinkCommunities & 0.57 & 1.34 & 3.61 & 7.60 & 15.8 & 41.8 & 1.09 & 0.999 \\
  ego-splitting & 0.85 & 2.04 & 6.71 & 15.4 & 33.1 & 89.5 & 1.20 & 0.998 \\
  CD-DAWN & 1.73 & 4.59 & 14.1 & 31.0 & 65.1 & 161 & 1.16 & 0.996 \\
  CoDA & 18.9 & 22.9 & 31.8 & 66.4 & 144 & 380 & 0.78 & 0.942 \\
  OSLOM & 20.0 & 46.6 & 145 & 345 & 979 & 4,157 & 1.35 & 0.996 \\
  \bottomrule
  \end{tabular}
  \caption{Median wall-clock time in seconds per run over three seeds, on one core of cluster nodes of a single series, with each method at its documented default setting. Columns give the number of nodes in thousands (k). The graphs are a single planted family at constant density, so edges rise with nodes. \tabterm{Exp.} is the least-squares slope of \textup{log} seconds on \textup{log}\tmthin{}\textit{n}, and \textit{R}\tmsup{2} is the coefficient of determination of that fit. Methods are ordered by their time at 50,000 nodes, the fastest first.}
  \label{tab:timing}  % chktex 24
\end{wraptable}

The constant factor depends on how a method was implemented as well as on the method itself, and the implementations differ in two respects that pull in opposite directions. The first is compilation, which favours OSLOM and CoDA. Both are compiled binaries, run as subprocesses, whereas the other six methods are implemented in Python. Four of the six, Leiden, ego-splitting, CPMd, and LinkCommunities, pass their main step to a compiled library. SLPA passes only its size-shaping stage to one, so its propagation runs as interpreted code, as does the whole of CD-DAWN. The ratio of a binary's time to that of SLPA or CD-DAWN is therefore a lower bound on the difference in algorithmic cost, since compiling either of those two would widen it. Against the four methods whose main step is compiled, the ratio is closer to a comparison of the methods themselves. The second respect is overhead, which works against the two binaries. Every call to a binary starts a process and reads the graph from a file, and both steps are timed because they are part of the cost to a user. They account for a material share of OSLOM's runtime on the smallest graph and are negligible on the largest. A constant factor of any size leaves the slope of a log-log fit unchanged, so growth is a property of the method, whereas the level of runtime also reflects the implementation used in this paper.

\begin{wraptable}{R}{0pt}
 \sffamily\footnotesize%
 \begin{tabular}{lccc}
  \toprule
  \scriptsize\textbf{Method} & \scriptsize\textbf{100k} & \scriptsize\textbf{200k} & \scriptsize\textbf{500k} \\
  \midrule
  Leiden & 26.3 & 59.1 & 163 \\
  CPMd & 29.4 & 64.3 & 215 \\
  SLPA & 44.1 & 92.8 & 275 \\
  LinkCommunities & 91.8 & 186 & 464 \\
  ego-splitting & 219 & 470 & 1,580 \\
  CD-DAWN & 380 & 703 & 1,778 \\
  CoDA & 748 & 1,598 & 3,920 \\
  OSLOM & 11,431 & 27,002 & 91,732 \\
  \bottomrule
  \end{tabular}
  \caption{Median wall-clock time in seconds per run at three larger sizes of the planted family of Table~\ref{tab:timing}, in thousands of nodes (k), with that table's seeds, core, settings, node series, and order of methods. The requested density is unchanged, and the realized mean degree was 13.4 to 13.5. Each size of each method ran as a separate job.}
  \label{tab:timing-large}  % chktex 24
\end{wraptable}

\begin{figure}[b!]
  \centering
  \includegraphics[width=\textwidth,alt={Two plots on logarithmic scales. On the left, seconds per run against the number of nodes from 1,000 to 500,000 for the eight methods. Every method's time rises close to a straight line, OSLOM is the slowest throughout and Leiden the fastest. On the right, seconds per run at 50,000 nodes against the requested mean degree of ten, 30, and 60. Every method slows as density rises, CPMd most steeply, from the fastest at degree ten to a lower bound above every other method at degree 60.}]{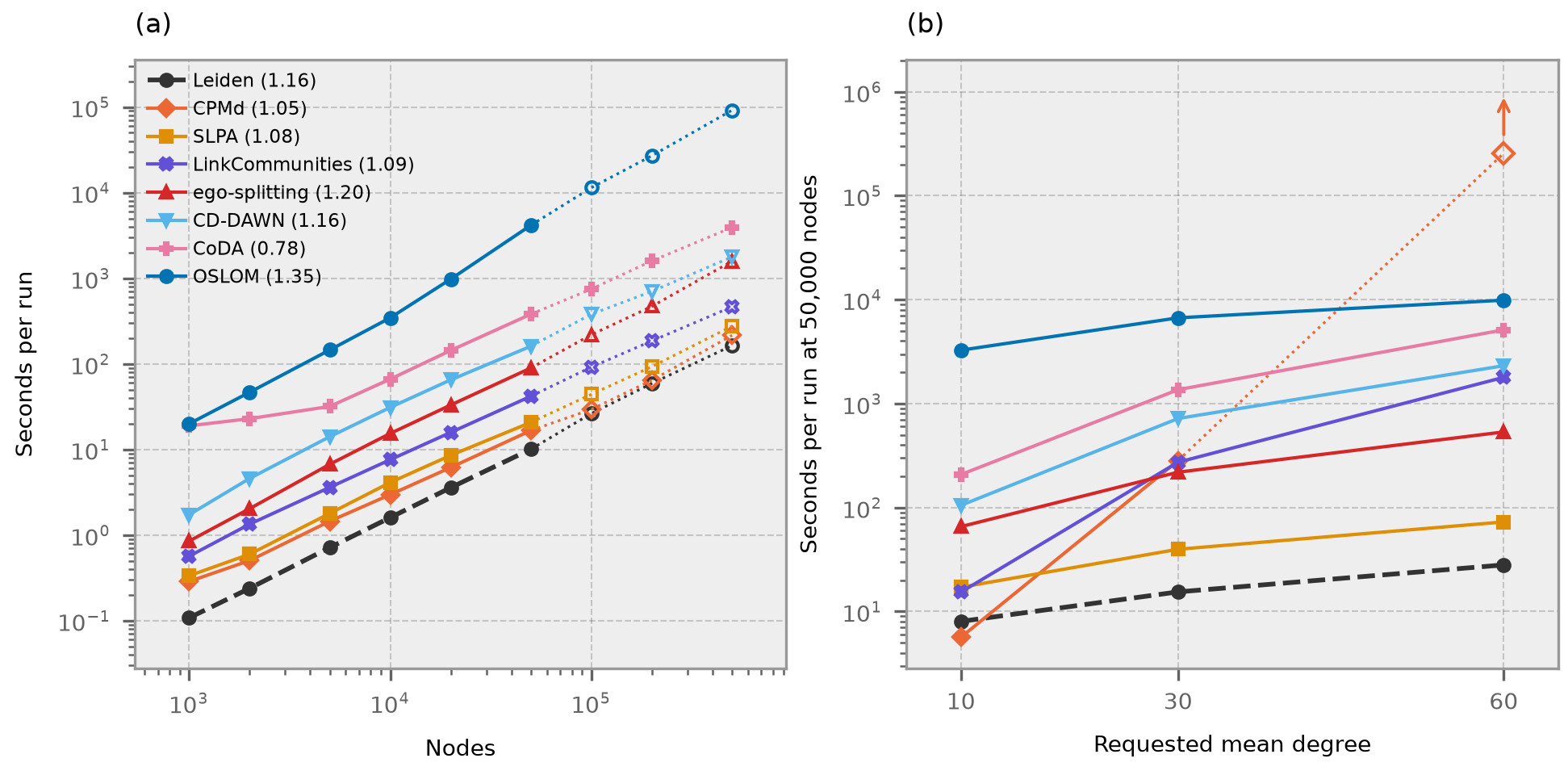}
  \caption{Median wall-clock time per run, each method at its documented default setting on one core. (a)~The size ladder of Table~\ref{tab:timing} at a requested mean degree of 15, filled markers joined by solid lines, and the larger sizes of Table~\ref{tab:timing-large}, hollow markers joined by dotted lines, on logarithmic axes. The legend gives each method's growth exponent from Table~\ref{tab:timing}. (b)~The time at 50,000 nodes at the three requested mean degrees of Table~\ref{tab:timing-density}. A hollow marker with an arrow marks a method and density at which every seed reached the time limit, so that its value is a lower bound. The dashed curve marks the partition baseline.}
  \label{fig:timing}
\end{figure}

Two further experiments extended the timing beyond the main ladder. The first carried the sizes up to 500,000 nodes (Table~\ref{tab:timing-large} and Figure~\ref{fig:timing}a). The time limit was four days for five of the methods and 71 hours for CPMd, LinkCommunities, and CoDA, and every method completed every rung within its limit. At 500,000 nodes, OSLOM took 25.5 hours per run, 23 to 562 times as long as the other seven methods.\footnote{OSLOM's runs at 200,000 and 500,000 nodes, its runs at the highest density, and CPMd's runs at 10,000 nodes at that density were first timed on a second series of cluster nodes and then retimed on the first series. In all five cases, the second-series times were lower, at 0.88 to 0.96 times the first-series times. The tables report the first-series measurements throughout.} Each rung ran as a separate job, however, so this experiment gave the runtime at each size but no estimate of growth made within a single job.

The second experiment supplied that estimate, at three densities (Table~\ref{tab:timing-density} and Figure~\ref{fig:timing}b). At each of them, every method was timed at 10,000 and 50,000 nodes in a single job on one node. The one exception was CPMd at the highest of the three, a requested mean degree of 60. There it took 61.9 hours at 10,000 nodes, 242 times as long as OSLOM, and at 50,000 nodes every one of its seeds reached the 71-hour limit, so its growth was not measured. OSLOM's exponent ranged from 1.47 to 1.52, compared with 0.77 to 1.27 across the exponents measured for the other seven methods. Amongst the exponents measured, OSLOM's was therefore the highest whatever the mean degree, as it had been on the main ladder.

The level of runtime, unlike its growth, responded to density differently from one method to the next. At 50,000 nodes, tripling the requested mean degree from ten to 30 multiplied CPMd's runtime by 50, LinkCommunities' by 18, CD-DAWN's by 6.8, CoDA's by 6.6, and the other methods' runtimes by 1.9 to 3.3. As a result, the ratio of OSLOM's runtime to CD-DAWN's fell from 31 at a mean degree of ten to nine at a mean degree of 30.

\begin{table}[tbp]
 \sffamily\footnotesize%
 \begin{tabular*}{\textwidth}{@{\extracolsep{\fill}}lcccccc}
  \toprule
   & \multicolumn{3}{c}{\scriptsize\textbf{Seconds at 50,000 nodes}} & \multicolumn{3}{c}{\scriptsize\textbf{Exponent, 10,000 to 50,000 nodes}} \\
  \cmidrule(lr){2-4}\cmidrule(lr){5-7}
  \scriptsize\textbf{Method} & \scriptsize\textbf{Degree 10} & \scriptsize\textbf{Degree 30} & \scriptsize\textbf{Degree 60} & \scriptsize\textbf{Degree 10} & \scriptsize\textbf{Degree 30} & \scriptsize\textbf{Degree 60} \\
  \midrule
  Leiden & 8.03 & 15.4 & 28.1 & 1.14 & 1.18 & 1.21 \\
  CPMd & 5.65 & 283 & > 255,600 & 1.16 & 0.77 &  \\
  SLPA & 17.1 & 39.7 & 72.7 & 1.14 & 1.14 & 1.12 \\
  LinkCommunities & 15.4 & 273 & 1,789 & 1.09 & 1.07 & 1.13 \\
  ego-splitting & 65.5 & 219 & 534 & 1.16 & 1.18 & 1.25 \\
  CD-DAWN & 105 & 719 & 2,314 & 1.27 & 1.14 & 1.18 \\
  CoDA & 208 & 1,361 & 5,124 & 1.04 & 1.01 & 0.95 \\
  OSLOM & 3,265 & 6,684 & 9,887 & 1.52 & 1.47 & 1.47 \\
  \bottomrule
  \end{tabular*}
  \caption{Wall-clock time against density. The planted family of Table~\ref{tab:timing}, which requests a mean degree of 15, was rebuilt at requested mean degrees of ten, 30, and 60, realized as 9.0, 25.8, and 47.9 at 50,000 nodes. Seconds are medians over three seeds. Each exponent is the slope between the two sizes, both timed in one job on one node, and the seconds at different degrees come from separate jobs. A cell in which every seed reached the time limit shows the limit as a lower bound and has no exponent. Methods are in the order of Table~\ref{tab:timing}.}
  \label{tab:timing-density}  % chktex 24
\end{table}

These measurements do not rank the methods a second time. They show the size at which a choice made on accuracy becomes costly. OSLOM's accuracy advantage (Section~\ref{sec:comparison-results}) was established on graphs of 1,000 nodes, where it took 20 seconds per run, and on the same graph family it took over an hour per run at 50,000 nodes. Choosing OSLOM for its accuracy at 1,000 nodes therefore also selects the steepest runtime curve amongst those measured. At 50,000 nodes, however, OSLOM no longer led the accuracy comparison under the matched protocol or held-out selection (Section~\ref{sec:comparison-scale}), and the method that did lead was also far cheaper. Ego-splitting was 46 times faster than OSLOM at the two methods' documented defaults. At the setting that the matched protocol selected most often for each method, where ego-splitting's runs took about twice as long as at its default, it was still 23 times faster.

\section{Discussion}
\label{sec:discussion}

This section interprets the results of Sections~\ref{sec:comparison} to~\ref{sec:cost}. It first considers what the representation of overlap contributed to accuracy and the conditions under which that contribution held, and then relates the comparison to earlier ones. It next takes up the real graphs and the edge weights, and it ends with the implications for practice.

\subsection{The Contribution of Overlap}
\label{sec:discussion-overlap}

The partition baseline is what made the contribution of overlap measurable. At 1,000 nodes, six of the seven overlapping methods scored below it on every subset of Table~\ref{tab:methods}, under both generators, at every membership cap, and at both densities. OSLOM was the exception at the main suite's density, and its margin there came from the memberships it added. When its covers on the main suite were collapsed to one membership per node, they scored below the baseline, so the whole of the \(\Omega\) margin was lost (Section~\ref{sec:where}). OSLOM nevertheless recovered fewer than half of the planted second memberships (Section~\ref{sec:recovery}), so the margin rested on a minority of the planted overlap.

What distinguished OSLOM's covers was the precision of their overlap, not its amount (Section~\ref{sec:recovery} and Table~\ref{tab:recovery-methods}). The nodes that OSLOM placed in more than one community were planted overlapping nodes with a precision of 0.94, against 0.25 to 0.60 for the other six methods. Three of the six reported about as much overlap as OSLOM or less. The other three reported more, and recovered more of the planted overlapping nodes than OSLOM did, so the amount of detected overlap did not separate OSLOM from the rest. The partition baseline, whose covers can hold at most one of an overlapping node's memberships, still recovered a larger share of those memberships than four of the six did.

The index used to score the covers explains why precision mattered more than amount. Under \(\Omega\), as Equation~\eqref{eq:omega} defines it, two covers agree on a pair of nodes only when both place the pair together in the same number of communities, so a membership that was not planted costs agreement just as a missing one does. A partition gives every node one membership, which is the planted number for at least half of the nodes of every planted graph. Recovering more of the planted overlapping nodes was therefore not sufficient at this size, and the three methods that recovered more of them than OSLOM all scored below the baseline.

\subsection{Conditions on the Results}
\label{sec:discussion-conditions}

The preceding section reported two results, that six overlapping methods scored below the partition baseline and that OSLOM scored above it, and neither is unconditional. OSLOM's margin over the baseline depended on the mixing parameter, the membership cap, the extent of its grid, density, and graph size. The count of methods below the baseline depended on which partitioning method served in that role and on direction, and both results depended on the index used.

The margin was concentrated at low mixing, persisted under a change of generator, and weakened as the membership cap rose. On the main suite at \(\mu \le 0.5\), OSLOM outscored the baseline on at least 128 of the 150 graphs with planted overlap under every selection protocol (Section~\ref{sec:where}), and its curve crossed the baseline's at \(\mu = 0.6\) (Section~\ref{sec:competence}). Under the block-model generator, the two curves did not cross, and OSLOM's covers, collapsed to one membership per node, still scored above the baseline at 30 and 50 percent planted overlap (Section~\ref{sec:generalisation}). At a membership cap of four, however, only the median setting kept the margin significantly above zero on the graphs with planted overlap at \(\mu \le 0.5\), and at five no protocol did (Section~\ref{sec:generalisation}).

The lead over the whole main suite depended, in addition, on the extent of OSLOM's grid. Restricted to its original settings, OSLOM would have scored below the baseline over that suite. Most of the difference arose above \(\mu = 0.5\), where the matched protocol most often selected a setting at the upper end of the extended grid (Section~\ref{sec:inert}). The comparison was therefore fair to OSLOM only because its grid was extended past the original one.

A lower density removed the advantage altogether. On the sparse suite, which has a third as many arcs per node as the main one, the baseline outscored all seven overlapping methods on every subset, under every selection protocol and all three indices. It overtook OSLOM between \(\mu = 0.2\) and \(0.3\), whereas on the main suite the two curves crossed at \(\mu = 0.6\) (Section~\ref{sec:comparison-sparse}). OSLOM's deficit on the sparse suite was largest on the graphs without planted overlap, so it did not arise in the recovery of overlap, and OSLOM remained the most accurate of the seven. The main suite's result is therefore a result at about 14 arcs per node. The density between five and 14 arcs per node at which the baseline overtakes OSLOM was not measured.

Nor did the ranking at 1,000 nodes determine the leader at larger sizes. At 50,000 nodes, ego-splitting, which had scored well below the partition baseline at 1,000 nodes, outscored both the baseline and OSLOM over the grids run at that size, and it also led under held-out selection (Section~\ref{sec:comparison-scale}). Its margin, like OSLOM's at 1,000 nodes, came from the memberships that its covers added, but it added far more of them, assigning a node planted in two communities to 1.86 communities on average where OSLOM assigned it to 1.51. CoDA, also below the baseline at 1,000 nodes, outscored it at both larger sizes on the graphs with planted overlap at \(\mu \le 0.5\), although it remained behind OSLOM and ego-splitting.

The other result, that six methods scored below the baseline, is specific to Leiden. Against the two controls, Infomap and the DC-SBM, which scored below Leiden on every planted suite, between one and four of the seven scored significantly higher on the graphs with planted overlap at \(\mu \le 0.5\) of each 1,000-node suite (Section~\ref{sec:infomap}). The count therefore measures the overlapping methods against the most accurate of the three partitioning methods, not against partitions in general. Direction qualifies it as well. On the undirected projection of the main suite, SLPA no longer scored significantly below the baseline on the graphs with planted overlap at \(\mu \le 0.5\), and at its default and median settings it scored significantly above it (Section~\ref{sec:direction}).

The last condition is the index used, which affected the results on the membership cap most. Under all three indices, OSLOM's mean margin on the graphs with planted overlap at \(\mu \le 0.5\) fell with each added membership, but only under \(\Omega\) was it below zero at a cap of five. That the other six methods scored below the baseline held at every cap under \(\Omega\) and \(F_1\). Under \(\text{NMI}_{\max}\), it held only at a cap of two, since at each higher cap at least one of the six had a mean score above the baseline's, though not significantly (Section~\ref{sec:generalisation}). The downturn in OSLOM's margin from 30 to 50 percent planted overlap was likewise specific to \(\Omega\) (Section~\ref{sec:where}). Earlier work also found the index to change the ranking of two of these methods. On LFR graphs of 1,000 nodes, \citeauthor{fortunatoCommunityDetectionNetworks2016} observed that Ganxis, an alternative name for SLPA \autocite[3]{hricCommunityDetectionNetworks2014}, appeared to outperform LinkCommunities clearly under an NMI. Under the Omega index, it led only for \(\mu\) \enquote{until about 0.5}, beyond which LinkCommunities scored higher (\citeyear[15--16]{fortunatoCommunityDetectionNetworks2016}).

\subsection{Relation to Earlier Comparisons}
\label{sec:discussion-earlier}

The comparisons reviewed in Section~\ref{sec:related} ranked overlapping methods against one another. Such a ranking identifies the best of the overlapping methods, but it cannot show whether any of them outscores a partitioning method, which for that purpose must be run on the same graphs under the same selection protocol. Where no reference cover exists, model selection between block models with and without overlapping groups makes the corresponding comparison. As Section~\ref{sec:introduction} noted, it too preferred the alternative without overlap on most of the real networks studied \autocite[1--2]{peixotoModelSelectionHypothesis2015}.

Amongst the overlapping methods themselves, the present ranking can still be compared with that of \citeauthor{xieOverlappingCommunityDetection2013}'s survey, which ran four of the seven, namely OSLOM, SLPA, LinkCommunities, and clique percolation (\citeyear[14]{xieOverlappingCommunityDetection2013}). On LFR graphs of 5,000 nodes at \(\mu = 0.3\), with ten or 50 percent of nodes overlapping, the survey summed each method's ranks over two to eight memberships. By that sum, SLPA stood above OSLOM under both of the survey's indices, at both overlap levels, and for both of its ranges of community size \autocite[19--20]{xieOverlappingCommunityDetection2013}. In the present comparison, the two exchanged places. At that mixing parameter and those overlap levels, OSLOM scored above SLPA, and SLPA above CPMd and LinkCommunities, at every membership cap from two to five, on the sparse suite, and on the undirected projection, under both \(\Omega\) and \(\text{NMI}_{\max}\), each method at its best setting. The partition baseline scored above SLPA in all 20 of those comparisons on the directed graphs and below it in all four on the projection, where over all the graphs with planted overlap at \(\mu \le 0.5\) the two did not differ significantly (Section~\ref{sec:discussion-conditions}). The exchange therefore did not depend on direction, the membership cap, the index, or density. The survey's graphs had a mean degree of ten \autocite[15]{xieOverlappingCommunityDetection2013}, which lies between the two densities compared here. Three differences of design remain: graph size, the settings searched, and SLPA's implementation. The implementation cannot account for the exchange, because its size-shaping stage raised SLPA's scores here (Section~\ref{sec:comparison-results}). The survey also reported that the number of memberships \enquote{has great impacts on OSLOM with a rapid drop for large \(O_m\)} in the identification of overlapping nodes \autocite[23]{xieOverlappingCommunityDetection2013}, which is consistent with the decline of OSLOM's margin as the cap rose (Section~\ref{sec:generalisation}).

The papers that introduced the seven methods are only partly relevant to the question of whether an overlapping method outscores a partitioning one. Three compared their method with other overlapping methods alone, namely OSLOM's on its overlapping benchmark (Section~\ref{sec:related}), SLPA's \autocite[347]{xieSLPAUncoveringOverlapping2011}, and ego-splitting's, on undirected graphs \autocite[151]{epastoEgoSplittingFrameworkNonOverlapping2017}. Directed clique percolation was compared only with its undirected form \autocite[14]{pallaDirectedNetworkModules2007}. Two methods were compared with partitioning ones, but against the metadata of real networks. LinkCommunities was found to \enquote{reveal more about every network's metadata} than clique percolation, greedy modularity optimization, and Infomap \autocite[761--762]{ahnLinkCommunitiesReveal2010}, and CoDA scored an \(F_1\) of 0.15 on the \corpus{LiveJournal} network, against 0.12 for each of two graph-partitioning methods \autocite[329]{yangDetectingCohesive2mode2014}. Only CD-DAWN's authors scored partitioning methods against planted covers. On directed, weighted LFR graphs of 2,000 nodes, of which 20 overlapped \autocite[23]{kumarOverlappingCommunityDetection2025}, they found that \enquote{OSLOM and SURPRISE show the best performance, followed closely by INFOMAP, with CD-DAWN emerging as the second-best algorithm overall} \autocite[25]{kumarOverlappingCommunityDetection2025}. That benchmark places OSLOM first, as the present comparison does, but with one percent of its nodes overlapping it is a weak test of the recovery of overlap.

\subsection{Real Graphs and Density}
\label{sec:discussion-reversal}

The results discussed so far were obtained on planted graphs, and neither real graph reproduced the main suite's ranking. On the directed form of both, the partition baseline scored highest under \(\Omega\). On \corpus{email-Eu-core}, whose reference is a partition, it led at both the best and the median setting, ahead of OSLOM, ego-splitting, and both controls, whereas under \(F_1\) ego-splitting and OSLOM outscored it at their best settings, and OSLOM at the median as well. The result under \(\Omega\) does not conflict with the planted one. OSLOM's margin on the planted graphs came from the second memberships it recovered (Section~\ref{sec:discussion-overlap}), and a reference that is a partition has none to recover. On the planted graphs without overlap, likewise, the two methods scored within 0.0045 of each other on every graph (Section~\ref{sec:where}).

On \corpus{wiki-topcats}, whose reference overlaps, the baseline also scored highest under \(\Omega\) over the 25 directed subsamples, at every reading, with LinkCommunities and OSLOM closest behind (Section~\ref{sec:inversion-real}). The leading method changed from one subsample to the next. Over the first five subsamples alone, LinkCommunities had outscored the baseline, and that lead rested on one subsample. On the undirected projections of the same subsamples, OSLOM had the highest mean over the 25, and the baseline the highest over the ten of which no two share more than four articles. A ranking read from a few subsamples of one network is therefore fragile. The pooled reading averages over subsamples on which three different methods led, and the baseline's lead under it was narrow enough to pass to OSLOM when direction was discarded.

LinkCommunities' place close behind the baseline came with covers unlike the reference. Its covers held more communities, and far smaller ones, which lowered its \(F_1\) score far more than its \(\Omega\) score. Under \(F_1\) it did not outscore the baseline, although under \(\text{NMI}_{\max}\) it did at its best setting and under held-out selection. The same behaviour has been reported against other references. Scoring methods against the metadata groups of many networks, \citeauthor{hricCommunityDetectionNetworks2014} found that LinkCommunities gave the highest recall in most instances because it \enquote{usually detects many more communities than the other methods}, and that its precision was very low (\citeyear[7]{hricCommunityDetectionNetworks2014}). On one network with known communities, \citeauthor{jebabliCommunityDetectionAlgorithm2018} reported for it the highest Omega index of seven overlapping methods (\citeyear[{678, Table~26}]{jebabliCommunityDetectionAlgorithm2018}). Its behaviour on \corpus{wiki-topcats} is therefore not peculiar to that dataset.

For the baseline's lead on \corpus{wiki-topcats}, density offers an explanation that the planted graphs could test. The subsamples are sparse, with a median of 3.7 arcs per node, against 13 to 14 for the median graph of every planted suite but the sparse one, whose graphs have 4.1 to 5.1. On the sparse suite, the baseline also scored highest (Section~\ref{sec:discussion-conditions}), so a lower density was sufficient to reverse OSLOM's lead on planted graphs, with no change of generator or of reference. The explanation is incomplete in two respects. The sparse suite does not reproduce the real ranking in full, since on it OSLOM was the most accurate overlapping method and LinkCommunities the third, whereas on the directed subsamples LinkCommunities scored above OSLOM at the best setting and under held-out selection. Nor does density explain the baseline's lead on \corpus{email-Eu-core}, which has 25 arcs per node, more than any planted suite.

Two further explanations of the ranking on \corpus{wiki-topcats} remain untested. The first is that a ranking established on planted graphs may not transfer to real hyperlink structure. The second is that editorial categories may be an unsuitable reference for community detection on a hyperlink graph. The categories limit the score that any method can reach on \corpus{wiki-topcats}. The partition baseline scored 0.2076 against them and 0.6046 against the departments of \corpus{email-Eu-core}. Department labels plausibly capture much of an email graph's structure because they describe who works with whom, whereas editorial categories largely do not capture the structure of a hyperlink graph.

The two explanations could be separated only on a real directed graph whose overlapping reference cover is defined by the process that generated its edges, not assigned as metadata. Such a reference would allow OSLOM's recovery of multiple memberships to be tested on real data (Section~\ref{sec:where}), and a failure to recover it could not be attributed to a mismatch between metadata and graph structure. Planted graphs meet this condition by construction, whereas node metadata do not. No directed, weighted dataset with such a reference could be identified \ponep[47]{sec:discussion-gap}{Section~8.4}.

\subsection{Edge Weights}
\label{sec:discussion-weights}

Many real networks carry edge weights, yet on the planted suites the weights lowered accuracy more often than they raised it. On the weighted suite, each of the five methods run in both configurations, OSLOM, SLPA, ego-splitting, CD-DAWN, and the partition baseline, was the more accurate on average without the weights (Section~\ref{sec:weights}). For OSLOM, the loss of accuracy came with a loss of detected overlap, and unit weights, which carry no information, produced most of that suppression on both weighted real graphs (Section~\ref{sec:weights-source}). The suppression therefore arose largely in OSLOM's weighted code path, in the way it scores an attachment, and not in what the weights say. That scoring affects most a weak second attachment, the typical overlapping membership, so the weighted configuration removes memberships of the kind from which OSLOM's margin over a partition came (Section~\ref{sec:discussion-overlap}). On the weighted suite's graphs with planted overlap at \(\mu \le 0.5\), it kept less than half of the unweighted configuration's margin over the baseline (Section~\ref{sec:weights}).

Weights can raise OSLOM's accuracy, but they did so mainly under conditions in which a partition was the more accurate. On the contrast suite, the weighted configuration led on average only where \(\mu \ge 0.5\) and the contrast between internal and external weights was at least four. It led at eight combinations of mixing and contrast, and at six of them the partition baseline, in the better of its two configurations, was more accurate than both of OSLOM's (Section~\ref{sec:weights-conditions}). On the weights-only suite, OSLOM recovered almost nothing at a contrast of nine, even with the community sizes and the weight distribution that favoured it most, whereas the baseline recovered much of the planted cover from the same weights. OSLOM's authors tested the method with edge weights against Infomap on benchmarks without overlapping communities, and attributed its accuracy there to the edges, writing that \enquote{OSLOM is able to recognize the right clusters from the topology alone} \autocite[{Supporting Information~S1, p.~3}]{lancichinettiFindingStatisticallySignificant2011}. The present results are consistent with that account, and they add that the weight term has a cost in detected overlap.

For weighted real networks, these results reach only as far as could be measured. Neither weighted real graph has a reference cover, so what was measured on them is the loss of overlap, with less than half as many nodes in more than one community as without the weights (Section~\ref{sec:weights-source}), and not the effect of that loss on accuracy. Taken together, the results show that a method's ability to read weights is no evidence that its covers improve with them.

\subsection{Implications for Practice}
\label{sec:discussion-practice}

The first implication is for the evaluation of an overlapping method. Such a method should be compared with a partition baseline on the same graphs under the same selection protocol, and preferred on grounds of accuracy only where it outscores that baseline. The baseline should be the most accurate partitioning method available (Section~\ref{sec:discussion-conditions}). Where an overlapping method does outscore it, collapsing its covers to one membership per node shows whether the advantage depends on multiple memberships (Section~\ref{sec:where}). The comparison should also be made under more than one index and at more than one membership cap, graph size, and density, since each of these changed which methods scored above the baseline (Section~\ref{sec:discussion-conditions}).

For the choice of a method, the results give no single answer across graph sizes or densities. OSLOM's advantage was established at 1,000 nodes, the size at which it was cheapest to run, and at the main suite's density. On the sparse suite, the partition baseline outscored it (Section~\ref{sec:comparison-sparse}). At 50,000 nodes, OSLOM was the most expensive of the eight methods and no longer led, and ego-splitting, which did lead, was far faster (Section~\ref{sec:cost}). The partition baseline was the cheapest of the eight at every measured size and density except the sparsest, where CPMd was faster (Section~\ref{sec:cost}). Where no reference cover is available for such a comparison, the results do not settle the choice. A partition costs least, but it cannot place a node in more than one community. Where an application needs such memberships, the planted results favour OSLOM, the method whose added memberships were most often the planted ones (Section~\ref{sec:discussion-overlap}) and the most accurate of the seven at both densities tested at 1,000 nodes.

Three further results concern how a method is run. First, the weights that come with a graph should not be assumed to improve accuracy. Where a method is run in its weighted configuration, a second run with unit weights shows how much of the effect comes from the weighted code path and how much from the weights (Section~\ref{sec:discussion-weights}). Pre-weighting did not help either, since the gain reported for WERW-Kpath neither replicated under the original conditions nor transferred to the directed comparison (Section~\ref{sec:preweighting}). Second, when OSLOM's settings are selected, its grid should be wider than the original one, since its lead over the whole main suite depended on the extension (Section~\ref{sec:discussion-conditions}). Third, when OSLOM fragments a real graph, both a size floor and a restriction of the graph to the target population may be needed (Section~\ref{sec:fragmentation}).

\section{Limitations}
\label{sec:limits-comp}

The conclusions of this paper are qualified by five groups of limitations, which concern the benchmarks, the real graphs, the methods and their settings, the measurement of accuracy, and the runtime comparison.

\subsection{Benchmarks}
\label{sec:limits-benchmarks}

The planted graphs came from two generators, the LFR benchmark and the block model, but only some of the findings were tested on both. The ranking of the methods, OSLOM's margin, the collapse test, and the failure modes were tested on graphs from each generator (Sections~\ref{sec:where}, \ref{sec:generalisation}, and~\ref{sec:competence}). The comparisons at larger sizes and at the lower density, by contrast, used LFR graphs only, so their findings may be specific to that generator (Sections~\ref{sec:comparison-scale} and~\ref{sec:comparison-sparse}).

The planted overlap, moreover, was regular. Every overlapping node of a suite belonged to the same number of communities, the suite's membership cap (Section~\ref{sec:families}), which was two in the main suite and three, four, or five in the robustness suites of Section~\ref{sec:generalisation}. Accuracy was therefore not measured above a cap of five, nor on graphs whose overlapping nodes differ in their number of memberships. This limit applies to the planted references and not to the methods, which were free to return any number of memberships for a node.

Density and direction were covered less fully than mixing and overlap. Accuracy was measured at two densities only, that of the main suite and that of the sparse suite, and the sparse suite has a single size and membership cap, 1,000 nodes and two memberships (Section~\ref{sec:comparison-sparse}). The ranking at the lower density is therefore not known at higher caps or at larger sizes, and the recovery of planted overlap was measured at the main suite's density alone (Section~\ref{sec:recovery}). At the other densities of the runtime comparison, runtime was measured and accuracy was not (Section~\ref{sec:cost}). Direction was tested on the main suite and on the two real graphs (Sections~\ref{sec:direction} and~\ref{sec:inversion-real}), but not under the block-model generator, at higher membership caps, or at larger sizes.

Edge weights were studied under two restrictions. Their effect on accuracy was measured on planted graphs alone, since neither weighted real graph has a reference cover (Section~\ref{sec:discussion-weights}). On those planted graphs, the weights were built from the planted cover, and no graph was tested in which the topology and the weights encode different planted covers (Section~\ref{sec:weights-conditions}).

\subsection{Real Graphs}
\label{sec:limits-real}

The results on real graphs did not establish whether the planted ranking transfers, because both references are node metadata, editorial categories on \corpus{wiki-topcats} and departments on \corpus{email-Eu-core}, and are subject to the cautions of Section~\ref{sec:wikitopcats}. A paired comparison holds the reference fixed across methods on one dataset, but not across datasets. Why the two datasets gave different results therefore cannot be identified, since the departmental reference is a partition whereas the editorial categories overlap, and the two graphs also differ in structure and in density (Section~\ref{sec:discussion-reversal}).

Three further limits lie in how the real graphs were sampled and searched. First, the \corpus{wiki-topcats} subsamples are not independent graphs, since 58 of their 300 pairs share more than four articles. On their undirected projections, restricting the 25 to ten subsamples of which no two share more than four changed which method had the highest mean under \(\Omega\) (Section~\ref{sec:inversion-real}). Second, SLPA's size-shaping stage and the size floor were examined on the first five subsamples alone (Sections~\ref{sec:size-shaping} and~\ref{sec:fragmentation}). Third, the methods' grids on the real graphs differed widely in size, and a reading at the best setting favours the larger grid (Section~\ref{sec:inversion-real}).

\subsection{Methods and Settings}
\label{sec:limits-methods}

The comparison covers seven overlapping methods, and its rankings do not extend beyond them. Two families that accept directed graphs and choose their own number of communities are not represented, flow compression with overlapping modules and block models with overlapping groups. Neither was run, and for the block model a pilot found that the result depended on how the model was fitted (Section~\ref{sec:roster}).

The baseline is a further limit. Every margin was measured against a single partitioning method, Leiden, which maximized directed modularity at the resolution that each selection protocol chose. A more accurate partitioning method could lower the count of overlapping methods that outscored the baseline (Section~\ref{sec:discussion-conditions}), and none was sought. Leiden and Infomap are, moreover, descriptive methods (Section~\ref{sec:roster}) that were used on the planted suites with an inferential aim. \textcite[17--18]{peixotoDescriptiveVsInferential2023} named modularity maximization and Infomap amongst the methods that need not explicitly articulate a generative model of the network, and gave the use of Infomap to uncover the communities generated by the LFR benchmark as an example of descriptive methods \enquote{employed with inferential aims}. The DC-SBM is inferential, but it was fitted without overlapping groups and at the library's defaults.

Three limits concern the settings. First, OSLOM's grid was narrower at the larger sizes and on the weighted suite than on the unweighted suites of 1,000 nodes, and SLPA's was narrower on the weighted suite (Sections~\ref{sec:comparison-scale}, \ref{sec:inert}, and~\ref{sec:weights}). Second, CD-DAWN's scores are lower bounds on 76 graphs of the main suite and on 103 of the sparse suite, and at the larger sizes they are lower bounds of unknown tightness (Sections~\ref{sec:settings}, \ref{sec:comparison-scale}, and~\ref{sec:comparison-sparse}). Third, SLPA's size-shaping stage was given sizes taken from the planted communities on the planted suites and scaled to the reference categories on the real graphs, an advantage that no other method had (Sections~\ref{sec:settings} and~\ref{sec:size-shaping}).

\subsection{Measurement}
\label{sec:limits-measurement}

The conclusions rest mainly on one index, \(\Omega\), under which settings were selected and methods ranked. Several results changed under the other two indices, \(\text{NMI}_{\max}\) and \(F_1\) (Sections~\ref{sec:discussion-conditions} and~\ref{sec:discussion-reversal}). On the planted suites, moreover, each method's scores under those two indices were read at the setting selected under \(\Omega\), and not at the setting that either index would itself have selected (Section~\ref{sec:indices}).

The matched protocol selects each graph's setting with that graph's own reference cover, taking the setting with the highest mean score across seeds (Section~\ref{sec:protocol}). Its score therefore measures what a method achieves when the reference is available, not when it is absent. Three protocols that do not use the scored graph's reference cover were reported beside it, held-out selection, the default, and the median setting, and the choice amongst the four decided the sign of OSLOM's margin at the higher membership caps (Section~\ref{sec:discussion-conditions}).

The uncertainty of the margins is understated in two respects. The first is the number of realizations. Each parameter set has ten at 1,000 nodes and five at 10,000, but only three at 50,000, so the bootstrap intervals understate the uncertainty of the reversal reported at that size (Section~\ref{sec:protocol}). The second is the correction of the \(p\)-values, which was made within families of tests and not across them. Under \(\Omega\), the comparison holds 37 such families and 945 tests, so the chance of at least one false positive across the whole comparison exceeds the five percent that the correction holds within each family (Section~\ref{sec:protocol}).

OSLOM's results are also not exactly reproducible across machines. Outside the comparisons of Section~\ref{sec:configuration}, it was run in its unweighted configuration, and the stability of that configuration on the internal \corpus{Enron} graph differed by 0.005 between two processor architectures, against a spread of 0.047 across seeds on one machine \ponep[49]{sec:limits-repro}{Section~9.4}.

\subsection{Runtime}
\label{sec:limits-runtime}

Runtime was measured on one planted family at four densities, but at a single mixing level and a single overlap level, and with each method at its documented default setting (Section~\ref{sec:cost}). How runtime changes with mixing, overlap, or setting was therefore not established. The one exception is that ego-splitting and OSLOM were also timed at 50,000 nodes at the setting that the matched protocol selected most often for each. The runs above 50,000 nodes gave the level of runtime at each size but no growth measured within a job, and beyond the main ladder such growth was measured only from 10,000 to 50,000 nodes, at three densities. The timing reached 500,000 nodes, nearly six times the size of the largest graph used elsewhere in this paper, the unrestricted \corpus{Enron} graph (85,741 nodes and 360,121 edges), whereas the accuracy comparison stopped at 50,000 (Section~\ref{sec:comparison-scale}). Above that size, the cost of each method was therefore measured and its accuracy was not.\footnote{Where scalability and not accuracy is the primary constraint, methods designed for larger graphs are available. \textcite[3]{shchurOverlappingCommunityDetection2019} trained an overlapping community detector on a graph with 63,000 nodes and 810,000 edges in three minutes on a single GPU. That method was not evaluated in this paper.}

\section{Conclusion}
\label{sec:conclusion}

Whether the memberships that an overlapping cover adds make it more accurate than a partition was tested by scoring seven overlapping methods and a partition baseline, Leiden, on the same directed graphs under one selection protocol. At 1,000 nodes and about 14 arcs per node, no method other than OSLOM scored above the baseline on any of the five planted suites, either over all their graphs or over those at \(\mu \le 0.5\). On the main suite, under \(\Omega\), OSLOM's margin came entirely from the memberships it added, since its covers scored below the baseline once collapsed to one membership per node. At \(\mu \le 0.5\), it nevertheless placed a node planted in two communities in 1.42 communities on average. The most accurate overlapping covers on these graphs therefore gave such nodes fewer than half of their second memberships, and what set them apart from those of the other six methods was the precision of the overlap they reported, not its amount.

The result is conditional. Under \(\Omega\), OSLOM's margin persisted under a second generator but closed as the membership cap rose to four and five, and over the whole main suite its lead depended on settings added beyond its original grid. The margin did not survive a lower density, since with a third as many arcs per node all seven methods scored below the baseline. At 50,000 nodes, the most accurate method was ego-splitting, not OSLOM. That only one method in seven scored above the baseline is, moreover, specific to Leiden. Infomap and the DC-SBM scored below it on every suite, and against them between one and four of the seven overlapping methods scored significantly higher on the graphs with planted overlap at \(\mu \le 0.5\), depending on the suite and the control.

The real graphs gave the same result as the sparse suite. On the directed form of both, the baseline scored highest under \(\Omega\). It did so on \corpus{email-Eu-core}, whose reference is a partition, and on \corpus{wiki-topcats}, over 25 subsamples on which the leading method changed from one to the next. On the undirected projections of those subsamples, the highest mean passed to OSLOM, by a margin that depended on the subsamples read. Edge weights, for their part, lowered the mean accuracy of every method run both with and without them. For OSLOM, most of the accompanying loss of detected overlap remained when every edge was given unit weight, so it arose in how the method handles weights and not in their values.

The comparison contributes a design as well as a ranking: a partition baseline scored under the same selection protocol as the overlapping methods, a collapse test that attributes a margin to the memberships a cover adds, and controls on the choice of baseline. An overlapping method should be compared with a partition baseline in this way, and preferred on grounds of accuracy only where it outscores that baseline. A partition cannot place a node in more than one community, so where an application needs such memberships, the comparison shows what they gain or cost in accuracy.

Several questions remain open. The first is whether the planted ranking transfers to real directed graphs, which could not be settled because no real graph was identified whose overlapping reference is defined by the process that generated its edges. The ranking was also not measured at densities other than the two compared, above five memberships per overlapping node, against a block model with overlapping groups, or with weights that encode a cover other than the topology's. The conclusions on accuracy therefore concern agreement with planted covers and with the metadata references available.

\section*{Data and Code Availability}
\label{sec:availability}
\addcontentsline{toc}{section}{Data and Code Availability}

The analyses, tables, and figures of this paper can be reproduced from the code repository and the results deposit that it shares with the companion paper \autocite{pizzornoQualityStabilitySelection2026}.\footnote{\url{https://github.com/gpizzorno/coverchecks}} The repository's Python package contains the methods, the measures, and the harness that ran the parameter sweeps. It also contains the code that writes every table and figure from the deposited results and reports any that no longer matches them. The deposit holds each sweep's manifest and per-run results, the covers retained from the scored runs, and the scheduler logs, whose accounting gives 172,197 core-hours in 47,801 allocations for the cluster jobs behind the two papers.\footnote{\url{https://doi.org/10.5281/zenodo.24541807}} Each planted graph is deposited with its planted cover, and the \corpus{wiki-topcats} subsamples can be rebuilt by the package from the published network, as Section~\ref{sec:wikitopcats} describes. The real networks are public and are not redistributed, and the package's loaders report how to obtain any that is missing.

\newpage
\appendix

\begin{table}[b!]
 \sffamily\footnotesize%
 \begin{tabularx}{\textwidth}{l>{\hsize=0.68\hsize\raggedright\arraybackslash}X>{\hsize=0.84\hsize\raggedright\arraybackslash}X>{\hsize=1.48\hsize\raggedright\arraybackslash}X}
  \toprule
  \scriptsize\textbf{Method} & \scriptsize\textbf{Code} & \scriptsize\textbf{Checked against} & \scriptsize\textbf{Departure from the publication} \\
  \midrule
  OSLOM & Authors' binary, version 2.5 & --- & None \\
  SLPA & Implementation & Score magnitudes of \emph{cdlib} 0.4.1 & Direction and edge weights, a fallback label, grouping without connected components, nested communities kept, and a size-shaping stage \\
  ego-splitting & Implementation & The published construction, and the undirected method on reciprocated graphs & Direction and edge weights \\
  CD-DAWN & Reimplementation & The authors' compiled binary & Follows the authors' code in three respects where it departs from their pseudocode \\
  CPMd & Implementation & A brute-force search, and \emph{NetworkX} on reciprocated graphs & None \\
  LinkCommunities & Reimplementation & \emph{linkcomm} 1.0-15 & The package's directed form, which keeps one edge of each reciprocated pair \\
  CoDA & Authors' library in \emph{SNAP}, with a driver & The authors' example binary & The authors' first-order membership threshold, a node joining a community only through both of its memberships there, and the fit on one thread \\
  Leiden & Package \emph{leidenalg}, version 0.12.0 & --- & None \\
  Infomap & Authors' package \emph{infomap}, version 2.15.1 & The authors' command-line binary & None \\
  DC-SBM & Library \emph{graph-tool}, version 3.9 & The library's own fit, run outside the wrapper & None \\
  WECAN & Authors' R package, version 0.0.0.9000, with a wrapper & --- & Covers read from the edge clusters, without the noise component \\
  \bottomrule
  \end{tabularx}
  \caption{How the code run for each method relates to its publication: the seven overlapping methods, the partition baseline, the two controls, Infomap and the DC-SBM, and WECAN, which was measured outside the main comparison, in the order of this appendix's subsections. \tabterm{Code} is the authors' own, a published library, a reimplementation validated against an existing binary or package, or an implementation validated by other means (Section~\ref{sec:implementation}). \tabterm{Checked against} names what the output was compared with, and the last column the departures from the published description that each subsection documents.}
  \label{tab:validation}  % chktex 24
\end{table}

\section{Implementations and Validation}
\label{app:implementations}

This appendix documents the code that was run for each method, any departures of that code from the method's published description, and any validation of its output. Table~\ref{tab:validation} summarizes all three.

\subsection{Order Statistics Local Optimization Method (OSLOM)}
\label{app:oslom}

OSLOM was run from the source code distributed by its authors, version 2.5, which was compiled without modification, and each binary was called as a subprocess. The directed binary was used on directed graphs and the undirected binary on undirected ones. The settings are those of Section~\ref{sec:settings}. Both binaries were run without their singleton option. A node found in no significant module was therefore assigned to a module that contained one of its neighbours or, where none of its neighbours belonged to a module, was returned as a community of one (Section~\ref{sec:fragmentation}).

\subsection{Speaker--listener Label Propagation Algorithm (SLPA)}
\label{app:slpa}

SLPA was implemented for this paper so that it could be extended to directed, weighted graphs and given a size-shaping stage. The extension was anticipated by \textcite[10]{xieOverlappingCommunityDetection2013}, who noted that the method \enquote{can also be adapted for weighted and directed networks by generalizing the interaction rules}. The implementation differs from the published algorithm in ways that bear on two results of this paper, SLPA's shortfall against the partition baseline on the planted suites (Section~\ref{sec:comparison-results}) and its lead over OSLOM on \corpus{wiki-topcats} (Section~\ref{sec:size-shaping}).

In speaker--listener label propagation as published, each node initially stores only its own label \autocite[345]{xieSLPAUncoveringOverlapping2011}. At each of \(T\) iterations, nodes are visited in random order. Each neighbour of the visited node speaks one label, sampled from that neighbour's memory in proportion to the label's frequency there. The listener appends the most frequent label amongst those heard to its memory \autocite[345]{xieSLPAUncoveringOverlapping2011}. After the final iteration, labels whose frequency in a node's memory falls below the threshold \(r\) are deleted. Let \(f_v(l)\) denote the frequency of label \(l\) in node \(v\)'s memory. The labels assigned to \(v\) are

\vspace{-1pt}
\begin{equation}\label{eq:slpa-cover}
  \mathcal{K}_v = \left\{ l : f_v(l) \geq r \right\}.
\end{equation}
\vspace{3pt}

\noindent The threshold \(r\) controls the amount of overlap in the cover, since lower values retain more labels per node. The carriers of each label are split into connected components, each of which forms a community. Communities nested within others are then removed, leaving only maximal communities \autocite[346]{xieSLPAUncoveringOverlapping2011}.

The implementation retains the published propagation procedure but adds three extensions, two deviations, and a size-shaping stage. The first extension is to direction and edge weights. A listener hears only from its in-neighbours, the nodes with edges pointing to it, and it accepts the label with the greatest total weight amongst those they speak,

\vspace{3pt}
\begin{equation}\label{eq:slpa-label}
  l^{\ast}_v = \operatorname*{arg\,max}_{l} \sum_{u \in \mathcal{N}^{\text{in}}(v)} w_{uv}\, \mathbb{1}\left[\text{label}_u = l\right].
\end{equation}
\vspace{5pt}

\noindent Here \(w_{uv}\) is the weight of the edge from \(u\) to \(v\), and ties are broken at random. On an unweighted graph, this reduces to the published rule. The second extension is an option that replaces the graph's own edge weights with direction-aware weights \autocite[733]{liDirectedLPAPropagating2019}. Under this option, \(w_{ij} = 1 - (k_i^{\text{out}} k_j^{\text{in}})/(k_i k_j)\), where \(k_i^{\text{out}}\) is the out-degree of \(i\), \(k_j^{\text{in}}\) the in-degree of \(j\), and \(k_i\) and \(k_j\) their total degrees. An edge that runs counter to its endpoints' dominant flow roles thus weighs more than one that follows them. These weights are computed once from the degree sequence before propagation. The third extension is a fallback. If no label reaches \(r\), a node retains its most frequent label, so that no node is left uncovered.

The first deviation concerns grouping. All nodes carrying the same label form a single community, whether or not they are connected. The second is that nested communities are retained. The combined effect of the two deviations was measured on \corpus{Advogato} and on the internal \corpus{Enron} graph. When SLPA was rerun on both graphs with the two published rules, at the same 20 seeds, its covers had fewer communities and less overlap, but one community still held most of the nodes \ponep[22, 41]{sec:stability-objective,sec:battery}{Sections~5.1 and 7.2}.

The size-shaping stage was added because, without further processing, the algorithm failed in two ways on the networks used in this paper. It returned communities of one or a few nodes, and a few communities that absorbed much of the graph. Both failures are visible in the unshaped covers of Table~\ref{tab:cover-shape}. The implementation therefore applies a size-shaping stage once, after propagation, thresholding, and grouping, with a lower size threshold \(s_{\min}\), an upper threshold \(s_{\max}\), and a split size \(s_{\text{split}}\). Communities below the lower threshold are merged into the neighbouring community with the highest score, where the score is the number of edges into the neighbour multiplied by its size, so a large neighbour can outrank a better-connected small one. Communities above the upper threshold are partitioned with Leiden on their induced subgraphs \autocite{traagLouvainLeidenGuaranteeing2019}. Any resulting community larger than the split size is then split in half repeatedly until none exceeds that size. The procedure places a node left without a community in a community of its out-neighbours that has room, and otherwise in the smallest community that has room. If several of a node's small communities are merged into the same community, it retains only one membership for them. The size-shaping stage therefore reduces overlap as well as imposing size limits. Its effect was measured by running SLPA without it, on the main suite (Section~\ref{sec:comparison-results}) and on the two real graphs over the same propagation settings (Section~\ref{sec:size-shaping}).

The implementation, without its size-shaping stage, was compared with that of \emph{cdlib} 0.4.1 \autocite[23]{rossettiCDLIBPythonLibrary2019}, which runs only on undirected graphs. The comparison was therefore made on the undirected projections of the first five \corpus{wiki-topcats} subsamples, at thresholds of 0.1, 0.2, and 0.3. It was a comparison of the two implementations' scores against the reference cover, not of the agreement between their covers. The scores were of similar magnitude. The mean \(F_1\) of this paper's implementation lay between 0.1516 and 0.1576 against \emph{cdlib}'s 0.1468 to 0.1559, and its mean \(\Omega\) between 0.1203 and 0.1315 against 0.0855 to 0.0951. The number of communities differed. This paper's implementation, which retains the nested communities that \emph{cdlib}'s removes, returned between 2.4 and 6.5 times as many.

\subsection{Ego-Splitting}
\label{app:ego-splitting}

Ego-splitting was implemented for this paper and extended to directed and weighted graphs. Its authors anticipated the extension, noting that their algorithm \enquote{could be conceivably adapted to directed and weighted graphs}, but did not pursue it \autocite[148]{epastoEgoSplittingFrameworkNonOverlapping2017}.

In the published method, the ego-network of a node, namely the subgraph induced on its neighbours without the node itself, is partitioned by a local step, and the node is given one \emph{persona} for each cluster. The personas are the nodes of a persona graph, in which each edge between two nodes \(u\) and \(v\) of the original graph joins the persona of \(u\) whose cluster contains \(v\) to the persona of \(v\) whose cluster contains \(u\). A global step partitions this persona graph, and a node belongs to the community of each of its personas \autocite[148]{epastoEgoSplittingFrameworkNonOverlapping2017}.

The extension keeps direction and weight at each step. A node's ego-network is induced on its in-neighbours and out-neighbours, with the direction of each edge preserved. An edge \(u \to v\) of the graph joins the same two personas as in the published method, and it keeps its direction and its weight in the persona graph. The persona graph is then partitioned by Leiden, maximizing the same directed modularity as the partition baseline. The local step was run with either of two algorithms (Section~\ref{sec:settings}). Splitting the ego-network into its connected components is the published one. The other, Leiden, was run at its default resolution, and at 50,000 nodes the matched protocol selected it on 54 of the 72 graphs.

No implementation of the method for directed graphs was available as a reference, so this paper's was validated by tests on small graphs. On constructed graphs, it recovered planted blocks exactly and placed a node that bridges two blocks in both communities. On 12 undirected random graphs of 40 nodes, its persona graph matched, edge for edge, one built for the test directly from the published definition, by code that shares nothing with the implementation. Each edge of those 12 graphs was then replaced by a reciprocated pair of directed edges, a case in which the directed extension must coincide with the published method, and the directed and the undirected runs returned identical covers.

\subsection{Community Detection in Directed and Weighted Networks (CD-DAWN)}
\label{app:cd-dawn}

CD-DAWN was reimplemented from its published description. Its authors' C++ source code is available without a licence, so it could not be redistributed with this paper's package. The binary compiled from that code served only as a reference against which the reimplementation's output was compared, and none of the code was copied.

The method grows communities from seeds and then merges them. Seeds are drawn from a pool that begins with every node, in descending order of a centrality score \autocite[{9, 13}]{kumarOverlappingCommunityDetection2025}. The seed's expansion set holds the nodes of its second neighbourhood whose proximity to it exceeds the proximity threshold \(\rho_0\), and those of them that have no community yet join the seed's and leave the pool \autocite[13--14]{kumarOverlappingCommunityDetection2025}. The proximity of two nodes has two terms, the share of the first node's out-strength that goes to the second or to their shared intermediaries, and the share of those intermediaries' out-strength that goes to the second \autocite[{12, Equation~4}]{kumarOverlappingCommunityDetection2025}. The communities so formed are merged in random order. A community is merged with each neighbouring community, one of equal or larger size that shares a node with it, when their overlap exceeds the overlap threshold \(\theta_0\), and a size condition adds the most overlapping neighbour for a community smaller than the average \autocite[14--16]{kumarOverlappingCommunityDetection2025}.

Comparison with the binary revealed three divergences between the published pseudocode and the authors' code. Each materially altered the output, and the reimplementation follows the binary in all three. First, the binary identifies neighbouring communities by edge adjacency, where the pseudocode identifies them by shared nodes. Second, its size condition replaces the overlap threshold, where the pseudocode's supplements it. Third, it removes every node in a seed's expansion set from the pool, whether or not the node joined the seed's community. The third divergence alone reduced the number of communities on one graph from 72 to 18. A fourth divergence, the binary's treatment of node pairs with no shared intermediary, is not followed by the reimplementation, and the validation below measures its effect.

The reimplementation and the binary both draw at random the order in which communities are merged, so the two were compared on the same sequence of draws. They returned identical covers on the worked example of \textcite[{10, Figure~2}]{kumarOverlappingCommunityDetection2025} and on planted blocks. On the 36 graphs of the main suite's first realization, at four settings and three sequences of draws, they returned identical covers in 136 of 432 comparisons, and in none of the 108 at the published default setting.

Two causes accounted for every comparison in which the covers differed. The first is the fourth divergence above. The proximity of two nodes is computed in each direction, from the first node to the second and from the second to the first, and the larger value is taken \autocite[{12, Equation~5}]{kumarOverlappingCommunityDetection2025}. In a direction with no shared intermediary, the second term of the published proximity is undefined \autocite[{12, Equation~4}]{kumarOverlappingCommunityDetection2025}. The reimplementation takes that term as zero, so a direct edge counts for half its share of the source node's out-strength. The binary treats such a direction in one of two ways. When neither direction has a shared intermediary, it counts a direct edge at its full share. When only one direction has one, it takes the proximity from that direction alone. The second cause is precision. The binary holds proximities and overlaps in single precision and the reimplementation in double precision, so the two can disagree on whether a value that lies at a threshold exceeds it. With both removed from the reimplementation, all 432 comparisons returned identical covers. Neither changed the scores much, and the reimplementation scored the higher. Over the 25 settings of the grid, at five sequences of draws, the binary's matched \(\Omega\) on those graphs was 0.2853, against the reimplementation's 0.2965, and 0.4183 against 0.4273 on the graphs with planted overlap at \(\mu \le 0.5\).

\subsection{Directed Clique Percolation Method (CPMd)}
\label{app:cpmd}

CPMd was implemented from its published definition. The authors' binary, \emph{CFinder}, could not serve as a reference, since it is closed source, its distribution site was offline, and its directed mode is documented only by a third party. \emph{CFinder} was also reported to fail to terminate on many large social networks \autocite[3]{xieOverlappingCommunityDetection2013}.

The original clique-percolation method was defined for undirected, unweighted networks \autocite[815]{pallaUncoveringOverlappingCommunity2005}. In the directed method, a complete subgraph of \(k\) nodes is a directed \(k\)-clique exactly when its one-way edges, those without a reverse edge, contain no directed cycle. A pair of nodes joined in both directions adds no constraint, since it is consistent with either ordering of the pair \autocite[6--7]{pallaDirectedNetworkModules2007}. The implementation first finds the maximal cliques with directions ignored, and then retains the maximal subsets of each whose one-way edges contain no cycle. It joins these directed cliques as the authors' definition requires. Under that definition, a module is the union of directed cliques \enquote{of size larger or equal to \(k\), which can be reached from each other through overlaps of size larger or equal to \(k - 1\)} \autocite[19]{pallaDirectedNetworkModules2007}. A node in no directed \(k\)-clique belongs to no community.

On random directed graphs, the implementation agreed in every case with a brute-force search based on the definition. That search tried every ordering of every complete subgraph of \(k\) nodes, for \(k\) from three to five. The implementation also agreed with the undirected clique-percolation implementation of \emph{NetworkX} 3.6.1 \autocite{hagbergExploringNetworkStructure2008} on graphs whose edges were all reciprocated, where the directed and the undirected method coincide.

\subsection{LinkCommunities}
\label{app:linkcommunities}

LinkCommunities was reimplemented for this paper in the directed form of the \emph{linkcomm} package, version 1.0-15 \autocite[2011]{kalinkaLinkcomm2011}. The package itself could not handle this paper's graphs of 10,000 nodes and more. In memory, it clusters edges with R's hierarchical routine, which accepts at most 65,536 objects, fewer than those graphs' edges. Its disk-based clustering, to which it switches above 10,000 edges by default, reads and rewrites the full dissimilarity file at every merge.

The method's similarity was defined for an undirected, unweighted network, and generalizations to weighted and multipartite graphs were given in the Supplementary Information \autocite[Methods]{ahnLinkCommunitiesReveal2010}. The form for directed graphs is not part of the published method and was introduced by the \emph{linkcomm} package. Because \emph{linkcomm} cannot compare two edges that join the same pair of nodes, it keeps, of each reciprocated pair, the edge that comes first in its edge list and drops the other. On the graphs used for the validation below, the one-edge-per-pair rule removed between one and ten percent of LFR edges, 14 to 21 percent of the \corpus{wiki-topcats} edges, and 36 percent of \corpus{email-Eu-core} edges. The package compares each pair of remaining edges that share a node, \(e_{iu}\) and \(e_{ju}\), using the similarity

\vspace{5pt}
\begin{equation}\label{eq:link-similarity}
  \sigma(e_{iu}, e_{ju}) = \frac{W_{ij}}{W_{ij} + |n_+(i) \setminus n_+(j)| + |n_+(j) \setminus n_+(i)|}, \qquad W_{ij} = \sum_{x \in n_+(i) \cap n_+(j)} \beta_x^2,
\end{equation}
\vspace{5pt}

\noindent where \(n_+(i)\) contains \(i\) and its neighbours in either direction. The weight \(\beta_x\) equals one when both \(i\) and \(j\) send an edge to \(x\), or when neither sends one, and equals \(\delta\) otherwise. The package sets \(\delta = 0.5\), its \enquote{user-defined weight below 1} for shared neighbours linked \enquote{in the opposite orientation} \autocite[2011]{kalinkaLinkcomm2011}. At \(\delta = 1\), this similarity is the Jaccard coefficient of \textcite[Methods]{ahnLinkCommunitiesReveal2010}.

The edges are merged into a dendrogram by single linkage, each pair at height \(h = 1 - \sigma\), and tied pairs are merged together. The package, whose default is average linkage, was run with single linkage, the method's own \autocite[Methods]{ahnLinkCommunitiesReveal2010}. The dendrogram is cut at the height that maximizes the partition density

\vspace{-5pt}
\begin{equation}\label{eq:partition-density}
  D = \frac{2}{M} \sum_{C} m_C \, \frac{m_C - (n_C - 1)}{(n_C - 2)(n_C - 1)},
\end{equation}
\vspace{3pt}

\noindent where \(M\) is the number of edges kept. A cluster \(C\) in the cut has \(m_C\) edges and \(n_C\) nodes, and contributes nothing when \(n_C = 2\) \autocite[Methods]{ahnLinkCommunitiesReveal2010}. The package uses this formula unchanged, so direction does not enter \(D\), and it enters the method only through the weights \(\beta_x\). In \emph{linkcomm}, \(D\) is evaluated after each group of merges whose heights agree to five decimal places, and the first maximum is selected. The relative cuts of Section~\ref{sec:settings} are rounded to the same five places. A community is a cluster of \enquote{more than two edges} \autocite[2012]{kalinkaLinkcomm2011}. A node belongs to every community that contains one of its edges.

The reimplementation builds the same dendrogram from a minimum spanning tree of the dissimilarities, since at any height the single-linkage clusters are the connected components formed by the pairs whose dissimilarity is below that height. Similarities are computed with the same arithmetic as in \emph{linkcomm}, which preserves its tie handling.

The reimplementation and the package were compared on 42 graphs: the 36 LFR graphs from the first realization at 1,000 nodes, \corpus{email-Eu-core}, and the first five \corpus{wiki-topcats} subsamples. On all 42 graphs, they kept the same edges and selected the same density cut. At that cut and at five fixed heights, they returned identical covers.

\subsection{Communities through Directed Affiliations (CoDA)}
\label{app:coda}

CoDA was run from its authors' C++ library in \emph{SNAP}, unmodified, through a driver written for this paper, which replaces the authors' example binary and nothing else.

The model gives each node \(u\) a nonnegative outgoing affiliation \(F_{uC}\) and a nonnegative incoming affiliation \(H_{uC}\) with each of \(K\) communities \(C\), and an edge from \(u\) to \(v\) occurs with probability

\vspace{2pt}
\begin{equation}\label{eq:coda}
  p(u, v) = 1 - \exp\Bigl(-\sum_{C} F_{uC} H_{vC}\Bigr).
\end{equation}
\vspace{2pt}

\noindent The affiliations are fitted by block coordinate ascent on the likelihood of the graph, each block by projected gradient ascent \autocite[326--327]{yangDetectingCohesive2mode2014}. A node holds an outgoing membership in \(C\) when \(F_{uC} \ge \delta\) and an incoming one when \(H_{uC} \ge \delta\). The authors set \(\delta = \sqrt{-\log(1 - 1/|V|)}\), so that every pair of members is joined with more than the background probability \(1/|V|\) \autocite[327]{yangDetectingCohesive2mode2014}.

The authors' code uses the first-order form of that threshold, \(\delta = \sqrt{1/|V|}\), and keeps only communities of at least three members. In this paper, a node was assigned to a community only when it held both memberships in it, because assigning it wherever it held either one placed nearly every node in several communities on the largest graphs. The fit was run on one thread, because on several threads the authors' code uses a different, parallel ascent.

The number of communities was selected only to find the method's default (Section~\ref{sec:settings}). The selection was made with the authors' binary, which departs from the published description in three respects. First, it sums the likelihood over three held-out sets of ten percent of the node pairs, where the publication describes one test set of 20 percent. Second, it never applies the separate criterion that the publication gives for graphs of fewer than 100 edges. Third, it runs the selection with a step of 0.3 in the line search, where the fit uses 0.05 \autocite[327]{yangDetectingCohesive2mode2014}.

On one thread at a fixed seed, the driver reproduced the output of the authors' example binary.

\subsection{Leiden}
\label{app:leiden}

Leiden, the partition baseline, was run from the \emph{leidenalg} package, version 0.12.0, with \emph{python-igraph} 1.0.0, unmodified. Each run maximized the directed modularity of Section~\ref{sec:roster}, with the null term scaled by the resolution, through the package's \texttt{\footnotesize{RBConfigurationVertexPartition}}. It was seeded like the other stochastic methods (Section~\ref{sec:settings}).

\subsection{Infomap}
\label{app:infomap}

Infomap, the first control of Section~\ref{sec:infomap}, was run from its authors' \emph{infomap} package, version 2.15.1, unmodified, through a wrapper around the package's Python interface.

Each run was two-level, so that it returned a partition without a hierarchy of modules. On a directed graph, the random walk followed the directions of the edges and, with probability 0.15, jumped to a node chosen at random anywhere in the graph, so that the walk was defined on any directed graph. The description length was computed for the walk together with its jumps, as in \textcite[1121]{rosvallMapsRandomWalks2008}, and the probability of 0.15 is theirs and the package's default. By default, the package jumps to a link and leaves the jump out of the description length. Its options \texttt{\footnotesize{to\_nodes}} and \texttt{\footnotesize{recorded\_teleportation}} were set to obtain the jump to a node and its inclusion in the description. Every node was given to the package before the edges, so a node without edges was placed in a module of its own. Section~\ref{sec:settings} explains the package's Markov time and its trials.

The wrapper was validated against the authors' command-line binary, which the package installs. The comparison used a directed random graph with an isolated node, an undirected graph, and a planted graph of 1,000 nodes, at Markov times from 0.5 to two and with one to ten trials, with the two options set and at their defaults. In every case, the wrapper and the binary returned the same partition, module for module.

\subsection{Degree-Corrected Stochastic Block Model (DC-SBM)}
\label{app:dcsbm}

The DC-SBM, the second control of Section~\ref{sec:infomap}, was fitted with the \emph{graph-tool} library, version 3.9 \autocite{peixotoGraphtoolPythonLibrary2014}, unmodified, through its Python interface in a separate process. The wrapper accepts only that version, because an earlier one returned different partitions at the same seed.

The flat form was fitted with the library's \texttt{\footnotesize{minimize\_blockmodel\_dl}} and the nested form with \texttt{\footnotesize{minimize\_nested\_blockmodel\_dl}}. Both fits were degree-corrected, were directed on a directed graph, and ran at the library's defaults on one thread. The nested form's partition is the lowest level of its hierarchy. Every node was given to the library before the edges, so a node without edges was placed in a block. Each fit's description length was recorded beside its cover, and the default reading (Section~\ref{sec:settings}) compares the two forms by that length averaged over the seeds. At a fixed seed, a fit also depends on the order in which nodes and edges reach the library, so the loader fixes that order.

The wrapper was validated against the library's own fit, run by code that does not use the wrapper. On a directed random graph with an isolated node, an undirected graph, and a planted graph of 1,000 nodes, the wrapper and the library's own fit returned the same partition and the same description length for both forms. A fit repeated at the same seed reproduced the first exactly.

\subsection{Weighted Edge Clustering Adjusting for Noise (WECAN)}
\label{app:wecan}

WECAN was measured on the weighted suite alone (Section~\ref{sec:weights}). It was run from its authors' R package, version 0.0.0.9000 \autocite{liModelbasedEdgeClustering2025}, through a wrapper written for this paper. The package was unmodified, apart from a version requirement on one of its dependencies that was relaxed at installation.

The method clusters edges, and a node was assigned to every community that held one of its edges. The edges that the model assigned to its noise component formed no community, so a node whose edges all lay there belonged to none. The model was fitted to the logarithm of the edge weights, with at most 20 clusters, a latent dimension of three, and one seed. The limit of 20 was not reached, since no cover held more than three communities. The wrapper rejects a graph whose weights do not vary, on which the fit fails.

\newpage
\printbibliography{}

\end{document}